\documentclass[letterpaper]{article} % DO NOT CHANGE THIS
\usepackage{aaai2027}  % DO NOT CHANGE THIS
\usepackage[hyphens]{url}  % DO NOT CHANGE THIS
\usepackage{graphicx} % DO NOT CHANGE THIS
\usepackage{natbib}  % DO NOT CHANGE THIS AND DO NOT ADD ANY OPTIONS TO IT
\usepackage{caption} % DO NOT CHANGE THIS AND DO NOT ADD ANY OPTIONS TO IT
\usepackage{algorithm}
\usepackage{algorithmic}

\usepackage{amsmath}
\usepackage{amssymb}
\usepackage{multirow}
\usepackage{subcaption}
\usepackage{colortbl}
\usepackage{xcolor}
\usepackage[safe]{tipa}

\definecolor{bestcolor}{RGB}{255, 243, 176}
\definecolor{secondcolor}{RGB}{199, 233, 192}
\newcommand{\best}[1]{\cellcolor{bestcolor}\textbf{#1}}

\usepackage{newfloat}
\usepackage{listings}
\DeclareCaptionStyle{ruled}{labelfont=normalfont,labelsep=colon,strut=off} % DO NOT CHANGE THIS
\floatstyle{ruled}
\newfloat{listing}{tb}{lst}{}
\floatname{listing}{Listing}

\usepackage{booktabs}

\title{MultiEmoTalk: Disentangling Articulation and Emotion for Multilingual Emotional 3D Talking Head Generation}

\author{
    Jiwon Lee,
    Mingyun Jeong,
    Donghyeon Cho\thanks{Corresponding author.}
}
\affiliations{
    Hanyang University\\
    \{jiwon1202, minkyun71, doncho\}@hanyang.ac.kr
}

\begin{document}
\raggedbottom

\maketitle

\begin{abstract}
Speech-driven 3D talking head generation has recently advanced toward multilingual and emotional facial animation.
However, jointly modeling language-dependent articulation and emotional facial expression remains challenging.
Speech simultaneously contains heterogeneous cues: segmental information governing phonetic articulation and suprasegmental information conveying prosody and emotion.
Modeling these heterogeneous speech cues with a unified representation often entangles articulation and emotion, limiting multilingual lip synchronization and emotional expressiveness.
To address this challenge, we propose MultiEmoTalk, a multilingual emotional 3D talking head framework that explicitly disentangles articulation and emotion.
Our framework comprises an articulation--emotion disentangled animator (AEDA), phoneme-aware articulation supervision (PAS), and emotion-discriminative supervision (EDS), which jointly improve multilingual articulation and emotional expressiveness.
To facilitate multilingual emotional talking head research, we further introduce MLED, a multilingual emotional dataset covering 20 languages and 8 emotion categories.
Extensive experiments on MLED and the real benchmarks RAVDESS and UTeMo demonstrate that MultiEmoTalk outperforms existing methods in lip synchronization, multilingual articulation, and emotional expressiveness.
\end{abstract}

\begin{links}
    \link{Project}{https://jiwon1202.github.io/MultiEmoTalk/}
    %\link{Extended version}{https://arxiv.org/abs/XXXX.XXXXX}
\end{links}

\section{Introduction}
3D talking head generation is a key technology for virtual humans and interactive systems. 
Deep learning-based approaches~\cite{aneja2024facetalk,cudeiro2019capture,richard2021meshtalk,fan2022faceformer,xing2023codetalker,stan2023facediffuser} have enabled speech-driven facial animation with realistic lip synchronization and facial dynamics. 
Global applications such as virtual assistants and digital avatars increasingly demand talking head models that generate expressive facial animation across multiple languages.
%
%3D talking head generation is a key technology for virtual humans and interactive systems.
%
%Deep learning-based models~\cite{aneja2024facetalk, cudeiro2019capture, richard2021meshtalk, fan2022faceformer, xing2023codetalker, stan2023facediffuser} have enabled 3D talking head models to synthesize facial animations from speech audio, achieving high-quality lip synchronization and visual fidelity.
%
%However, real-world applications such as global virtual assistants and expressive digital avatars require emotionally natural talking heads that adapt across diverse languages and emotional contexts.

Despite recent progress, most speech-driven 3D talking head generation methods do not explicitly account for the heterogeneous information encoded in speech, which simultaneously conveys two fundamentally different types of information: segmental cues that determine phonetic articulation and suprasegmental cues that govern prosody and emotion~\cite{pell2005nonverbal,cvejic2010prosody}. 
Therefore, they often struggle to jointly model segmental and suprasegmental information, making it difficult to achieve both accurate lip synchronization and expressive facial animation~\cite{danvevcek2023emotional}, particularly in multilingual settings where language-specific articulation patterns further increase the complexity of speech modeling.
This challenge is further compounded by the lack of suitable training data. 
Most existing datasets are English-centric~\cite{cudeiro2019capture,fanelli20103}, limiting the development and evaluation of multilingual talking head generation models. 
While recent studies have explored multilingual talking head generation~\cite{sungbin24_interspeech,fan2024unitalker}, they primarily focus on multilingual articulation with limited consideration for expressive emotional facial animation.
Conversely, studies on emotional facial animation~\cite{peng2023emotalk,danvevcek2023emotional,liu2024emoface,shen2024deitalk,wu2024probtalk3d,kim2025deeptalk} predominantly focus on monolingual speech. 
Consequently, jointly modeling multilingual articulation and emotional facial animation remains largely unexplored.
%
% Despite recent progress, existing methods typically encode speech into a single latent representation, overlooking that speech simultaneously conveys two fundamentally different types of information: segmental cues that determine phonetic articulation and suprasegmental cues that govern prosody and emotion~\cite{pell2005nonverbal, cvejic2010prosody}.
% %
% Entangling these heterogeneous speech characteristics makes it difficult to achieve accurate lip synchronization and expressive facial animation simultaneously~\cite{danvevcek2023emotional}, particularly in multilingual settings where phoneme-to-viseme mappings vary across languages.
% %
% This challenge is compounded at the data level: most models are trained on English-centric datasets~\cite{cudeiro2019capture,fanelli20103} that lack emotional expressions, causing monotonous upper-face motion that fails to reflect the expressive dynamics of natural human speech.
% %
% While recent works have begun to address either multilingual generation~\cite{sung2024multitalk, fan2024unitalker} or emotional expression~\cite{peng2023emotalk, danvevcek2023emotional, liu2024emoface, shen2024deitalk, wu2024probtalk3d, kim2025deeptalk} separately, the intersection of both remains largely unexplored.
%

To address this, we propose MultiEmoTalk, a multilingual emotional 3D talking head framework built upon an articulation--emotion disentangled animator (AEDA), which separates articulation and emotion into dedicated pathways.
The articulation pathway learns language-aware articulatory motion, while the emotion pathway learns suprasegmental expressive dynamics.
To improve these pathways, we introduce phoneme-aware articulation supervision (PAS) to enhance articulation accuracy and emotion-discriminative supervision (EDS) to promote distinctive emotional expressions.
Integrating AEDA, PAS, and EDS, MultiEmoTalk generates expressive facial animations across diverse languages while maintaining accurate lip synchronization.
%
% By integrating AEDA, PAS, and EDS within a unified architecture, MultiEmoTalk generates emotionally expressive facial animations across diverse languages while maintaining accurate lip synchronization.
%
Furthermore, we construct a multilingual emotional 3D talking head dataset (MLED) for training and evaluation.
%
% Furthermore, to facilitate the training and evaluation of multilingual emotion-aware talking head generation, we construct a multilingual emotional 3D talking head dataset (MLED).
%
Built upon MultiTalk~\cite{sungbin24_interspeech}, MLED spans 20 languages and 8 emotion categories via emotion-guided speech transformation and mesh deformation using RAVDESS~\cite{livingstone2018ryerson} and Florence 4D~\cite{principi2023florence}.
To our knowledge, MLED is the first large-scale 3D talking head dataset with both multilingual and emotional coverage.

\section{Related Works}
\subsection{Talking Head Generation}
\label{sec:related_model}
\noindent\textbf{Audio-Driven Talking Head Generation.}
Early approaches relied on rule-based phoneme-to-viseme mappings and statistical models~\cite{cohen1993modeling,taylor2012dynamic,edwards2016jali}.
VOCA~\cite{cudeiro2019capture} then pioneered end-to-end deep learning methods by directly regressing FLAME~\cite{li2017learning} parameters, and MeshTalk~\cite{richard2021meshtalk} further disentangled audio-correlated and uncorrelated motions.
Subsequent works improved generation quality along several directions: Transformer-based autoregressive modeling~\cite{fan2022faceformer}, VQ-VAE-based discrete motion priors~\cite{xing2023codetalker}, self-supervised lip-sync refinement~\cite{peng2023selftalk}, speaker-specific style adaptation~\cite{thambiraja2023imitator}, and diffusion-based probabilistic generation~\cite{stan2023facediffuser,aneja2024facetalk}.
However, these methods are predominantly trained on VOCASET~\cite{cudeiro2019capture} and BIWI~\cite{fanelli20103}, assuming single-language and neutral speech settings, limiting generalization to multilingual and emotional scenarios.

\noindent\textbf{Emotionally Expressive Talking Head Models.}
Emotionally expressive talking head generation extends beyond lip synchronization to upper-face regions, as emotionally flat animations risk falling into the uncanny valley.
%
% Recent works on emotionally expressive talking head generation extend beyond lip synchronization to upper-face regions such as eyebrows and eyes, as emotionally flat animations risk falling into the uncanny valley.
%
EmoTalk~\cite{peng2023emotalk} separately models articulation and emotion, and subsequent works explore various strategies:
emotion-conditioned parameter prediction~\cite{danvevcek2023emotional},
content-emotion disentanglement~\cite{liu2024emoface,xie2025ecoface},
dynamic intensity control~\cite{shen2024deitalk},
probabilistic modeling~\cite{wu2024probtalk3d},
joint audio-expression embedding~\cite{kim2025deeptalk},
and prosody-driven expression generation~\cite{li2025prosodytalker}.
%
% Despite these advances, most models are trained and evaluated exclusively on English data, leaving their applicability to other languages unexplored.

\noindent\textbf{Multilingual Talking Head Generation.}
Recent advances in self-supervised speech models such as XLSR-53~\cite{conneau2020unsupervised}, HuBERT~\cite{hsu2021hubert}, and Whisper~\cite{radford2023robust} have enabled language-agnostic phonetic representations, opening new possibilities for multilingual talking head generation.
UniTalker~\cite{fan2024unitalker} scales up training by assembling diverse datasets including multilingual audio, but primarily covers English and Chinese and focuses on unifying inconsistent annotations rather than explicitly modeling cross-lingual variation.
MultiTalk~\cite{sungbin24_interspeech} directly targets multilingual generation by training on 20 languages with language-specific embeddings.
However, both focus on articulatory accuracy across languages without incorporating emotional conditioning.
Existing methods therefore address multilingual generation and emotional expression largely in isolation, whereas MultiEmoTalk jointly models both factors, disentangling articulation and emotion through dedicated pathways with tailored supervision.

\subsection{Datasets for 3D Talking Head Generation}
\label{sec:related_dataset}
Existing talking head datasets differ in language coverage, emotion annotation, and 3D representation.
Most 2D emotional video datasets are English-centric~\cite{livingstone2018ryerson,wang2020mead,cao2014crema,busso2008iemocap,jackson2014surrey}, while non-English ones~\cite{li2018mec,cruzbarbosa2024utemo} remain limited in scale, and prior works obtain 3D supervision by fitting parametric representations to such videos~\cite{peng2023emotalk,liu2024emoface,yi2023generating,sungbin24_interspeech}, synthesizing from existing 3D data~\cite{nocentini2025emovoca}, or aggregating heterogeneous datasets~\cite{fan2024unitalker}.
Captured 3D datasets provide higher-quality geometry~\cite{fanelli20103,cudeiro2019capture,wuu2022multiface,pan2023renderme,wu2023mmface4d}, but are typically limited to neutral multilingual speech or emotional speech in a single language, leaving a trade-off between language coverage and emotional variation.
MLED fills this gap by providing both multilingual and emotional supervision; a detailed comparison with existing datasets is provided in Appendix~\ref{sec:dataset_comparison_details}.

\begin{figure*}[t]
    \centering
    \includegraphics[width=0.943\textwidth]{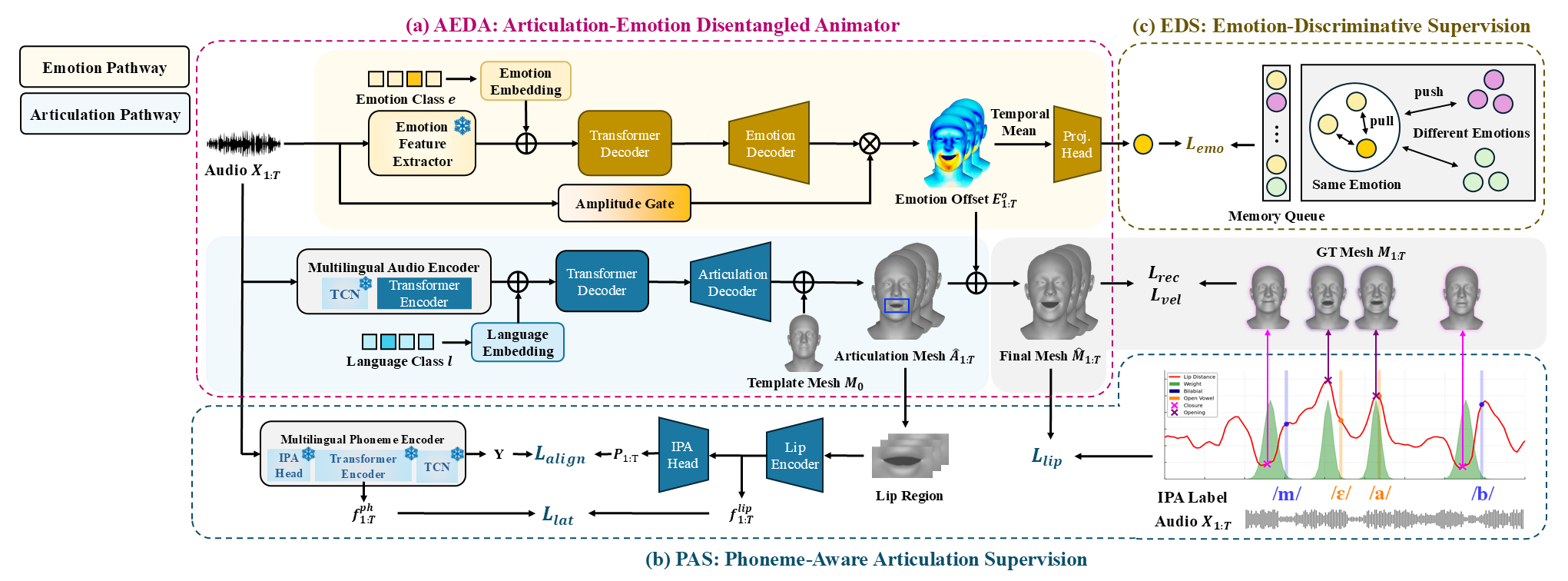}
    \caption{
    Overview of MultiEmoTalk.
    \textbf{(a) AEDA} predicts articulatory motion and the emotion offset through two dedicated pathways, modulated by the amplitude gate and combined by addition.
    \textbf{(b) PAS} supervises articulation via IPA phoneme prediction with $\mathcal{L}_{align}$ and $\mathcal{L}_{lat}$, and applies phoneme-aware lip weighting $\mathcal{L}_{lip}$ on the final mesh.
    \textbf{(c) EDS} applies supervised contrastive learning $\mathcal{L}_{emo}$ to the emotion offset via a momentum queue.
    }
    \label{fig:framework}
\end{figure*}

\section{Method}
%
% We propose MultiEmoTalk, a multilingual emotion-aware 3D talking head framework that explicitly disentangles articulation and emotion from speech.
%
As shown in Figure~\ref{fig:framework}, MultiEmoTalk comprises three components:
(1) \textbf{articulation--emotion disentangled animator (AEDA)}, which generates facial motion through separate articulation and emotion pathways,
(2) \textbf{phoneme-aware articulation supervision (PAS)}, which improves multilingual articulation without ground-truth transcripts, and
(3) \textbf{emotion-discriminative supervision (EDS)}, which learns discriminative emotion offsets via supervised contrastive learning.
%
% We propose MultiEmoTalk, a multilingual emotion-aware 3D talking head framework that explicitly disentangles articulation and emotion in speech-driven facial animation.
% %
% As illustrated in Figure~\ref{fig:framework}, our model consists of three key components:
% %
% (1) \textbf{Articulation--Emotion Disentangled Animator (AEDA)}, which generates facial motion from separated articulation and emotion pathways, modulated by an amplitude-driven emotion gate,
% %
% (2) \textbf{Phoneme-Aware Articulation Supervision (PAS)}, which enforces accurate lip articulation across languages via IPA phoneme prediction without relying on ground-truth transcripts, and
% %
% (3) \textbf{Emotion-Discriminative Supervision (EDS)}, which shapes the emotion offset space through supervised contrastive learning with a momentum queue.

\subsection{Articulation--Emotion Disentangled Animator}
\label{sec:AEDA}
Motivated by the observation that speech contains both segmental and suprasegmental information~\cite{pell2005nonverbal}, AEDA decomposes facial motion into an articulation component and an emotion component, predicted by two dedicated pathways and combined through addition, as illustrated in Figure~\ref{fig:framework}(a).
%
% Motivated by the segmental--suprasegmental dichotomy of speech~\cite{pell2005nonverbal}, AEDA decomposes facial motion into an articulation component and an emotion component, predicted by two dedicated pathways and combined through element-wise addition.
%
This separation allows articulation to be learned independently of emotion, reducing the entanglement that arises in a shared representation~\cite{danvevcek2023emotional}.

\noindent\textbf{Articulation Pathway.}
As shown in Figure~\ref{fig:framework}(a), given input speech $X_{1:T}$, the articulation pathway captures what is being spoken by predicting the base facial motion responsible for multilingual lip articulation.
%
%Given an input speech signal $X_{1:T}$, the articulation pathway predicts the base facial motion responsible for multilingual lip articulation.
%
We employ XLSR-53~\cite{conneau2020unsupervised}, a self-supervised speech model pre-trained on 53 languages, as the multilingual audio encoder to extract frame-wise audio features, which are then projected to the model dimension.
Although XLSR-53 provides multilingual speech representations, it does not explicitly encode the target language identity, which is important because identical or acoustically similar phonemes may correspond to different articulatory patterns across languages.
We therefore add a language token embedded from a one-hot label $l$ to the audio features.
The combined features are fed into a transformer decoder, and a linear head maps the decoded features to per-vertex offsets, yielding the articulation offset $A^{o}_{1:T} \in \mathbb{R}^{T \times V \times 3}$, where $V$ denotes the number of mesh vertices.
Adding this offset to the neutral face template mesh $M_0$ yields the articulation mesh $\hat{A}_{1:T} = A^{o}_{1:T} + M_0$, which serves as the base facial motion and is optimized with PAS.
This design encourages the articulation pathway to focus exclusively on language-dependent lip motion, while emotion-specific deformations are modeled by the emotion pathway.

% \noindent\textbf{Articulation Pathway.}
% %
% Given an input speech signal $X_{1:T}$, the articulation pathway predicts the base facial motion responsible for lip articulation.
% %
% We employ XLSR-53~\cite{conneau2020unsupervised}, a self-supervised speech model pre-trained on 53 languages, as the multilingual audio encoder to extract frame-wise audio features, which are then projected to the model dimension.
% %
% Since the mapping from phonemes to lip shapes varies across languages, we condition the pathway on the language identity: a one-hot language label $l$ is embedded into a language token and added to the audio features.
% %
% The combined features are fed into a Transformer decoder, and a linear head maps the decoded features to per-vertex offsets, yielding the articulation offset $A^{o}_{1:T} \in \mathbb{R}^{T \times V \times 3}$, where $V$ denotes the number of mesh vertices.
% %
% Adding this offset to the neutral template $M_0$ yields the articulation mesh $\hat{A}_{1:T} = A^{o}_{1:T} + M_0$, which represents the base facial motion and on which phoneme supervision is applied (Section~\ref{sec:PAS}).
% %
% As no emotion information enters this pathway, emotion-specific deformations are modeled exclusively by the emotion pathway.

\noindent\textbf{Emotion Pathway.}
While the articulation pathway captures what is being spoken, the emotion pathway in Figure~\ref{fig:framework}(a) models how it is expressed.
To extract emotional cues from speech, we employ emotion2vec~\cite{ma2024emotion2vec}, a self-supervised speech emotion representation model, which is further fine-tuned on the target dataset using an emotion classification objective.
%
% To extract emotional characteristics from speech, we employ emotion2vec~\cite{ma2024emotion2vec}, a self-supervised speech emotion representation model, which we further fine-tune on the target dataset with an emotion classification objective.
%
The frame-wise representations are projected to the model dimension and combined with an emotion token from a one-hot emotion label $e$.
A transformer decoder and a linear head then map these features to per-vertex offsets, producing the raw emotion offset $\tilde{E}^{o}_{1:T} \in \mathbb{R}^{T \times V \times 3}$.
This pathway receives no language information, encouraging language-invariant emotion modeling while leaving language-dependent lip motion to the articulation pathway.

Since emotional intensity naturally follows the loudness of speech, which the emotion pathway does not explicitly model, we modulate $\tilde{E}^{o}_{1:T}$ using a parameter-free amplitude gate computed from $X_{1:T}$.
%
% Although the emotion pathway predicts emotion-specific facial deformations, it does not explicitly model their intensity, which naturally follows the loudness of speech.
% %
% To capture this relationship, we modulate $\tilde{E}^{o}_{1:T}$ using a parameter-free amplitude gate computed directly from $X_{1:T}$.
%
The frame-wise RMS amplitude is computed from the speech, temporally smoothed, normalized, and linearly mapped to $[1.0, 3.0]$, producing a gate curve $g_{1:T}$.
The final emotion offset at frame $t$ is computed as
\begin{equation}
    E^{o}_t = g_t \cdot \tilde{E}^{o}_t,
\label{eq:emotion_offset}
\end{equation}
and the predicted mesh sequence is obtained by adding the emotion offset to the articulation mesh:
\begin{equation}
\hat{M}_{1:T} = \hat{A}_{1:T} + E^{o}_{1:T}.
\label{eq:final_mesh}
\end{equation}

% \noindent\textbf{Amplitude Gate.}
% %
% Emotional intensity naturally follows the loudness of speech: expressions become stronger during louder segments and subside during quiet intervals.
% %
% To incorporate this coupling, we modulate the raw emotion offset with a parameter-free gate computed directly from the audio.
% %
% The frame-wise RMS amplitude is normalized and linearly mapped to $[1.0, 3.0]$ with temporal smoothing, yielding a gate curve $g_{1:T}$.
% %
% The final emotion offset at frame $t$ is obtained as
% %
% \begin{equation}
%     E^{o}_t = g_t \cdot \tilde{E}^{o}_t,
% \label{eq:emotion_offset}
% \end{equation}
% %
% which amplifies the emotional deformation in proportion to the speech energy, determining \textit{when} and \textit{how strongly} the emotion appears.
% %
% The predicted mesh sequence is then obtained by adding the emotion offset onto the articulation mesh:
% %
% \begin{equation}
% \hat{M}_{1:T} = \hat{A}_{1:T} + E^{o}_{1:T}.
% \label{eq:final_mesh}
% \end{equation}

\subsection{Phoneme-Aware Articulation Supervision}
\label{sec:PAS}
Accurate lip articulation across 20 languages requires phonetic supervision, but ground-truth transcripts are rarely available for in-the-wild multilingual videos.
%
% Learning accurate lip articulation across 20 languages requires phonetic supervision, but ground-truth transcripts are rarely available for most in-the-wild multilingual videos.
%
To address this, PAS derives supervision from International Phonetic Alphabet (IPA) phonemes predicted from $X_{1:T}$, where identical pronunciations across languages map to the same symbol regardless of orthography.
%
% To address this limitation, PAS supervises the articulation mesh $\hat{A}_{1:T}$ using IPA phonemes automatically predicted from $X_{1:T}$, ensuring that pronunciation is learned exclusively by the articulation pathway.
%
As shown in Figure~\ref{fig:framework}(b), PAS comprises three losses with two roles: the phoneme alignment losses $\mathcal{L}_{align}$ and $\mathcal{L}_{lat}$ make the articulation mesh $\hat{A}_{1:T}$ phonetically faithful, ensuring articulation is learned exclusively by the articulation pathway, while the phoneme-aware lip loss $\mathcal{L}_{lip}$ preserves the learned lip shapes in $\hat{M}_{1:T}$, where the added emotion offset may deform them.
%
% As shown in Figure~\ref{fig:framework}(b), PAS comprises three losses with two roles: $\mathcal{L}_{align}$ and $\mathcal{L}_{lat}$ attribute pronunciation to the articulation mesh $\hat{A}_{1:T}$, ensuring articulation is learned exclusively by the articulation pathway, while $\mathcal{L}_{lip}$ emphasizes articulation-critical frames on the final mesh $\hat{M}_{1:T}$, so learned lip shapes remain in the output.
%
% PAS consists of two components: a lip-reading interpreter and a phoneme-aware lip loss.

% Accurate lip articulation across 20 languages cannot rely on ground-truth transcripts, which are unavailable for in-the-wild multilingual data.
% %
% PAS instead supervises articulation through IPA phonemes predicted directly from audio, and is applied to the articulation mesh $\hat{A}_{1:T}$ so that pronunciation is handled exclusively by the articulation pathway.
% %
% It consists of two components: a lip-reading interpreter and a phoneme-aware lip loss.

\noindent\textbf{Phoneme Alignment Losses.}
These losses make the articulation mesh phonetically faithful by aligning it with the phonemes spoken in $X_{1:T}$: the lip shapes of $\hat{A}_{1:T}$ should be readable as the spoken phonemes, which vertex reconstruction alone does not guarantee since it averages errors over all frames.
On the audio side, to obtain phoneme supervision without transcripts, we adopt a frozen XLSR-53 model fine-tuned for IPA phoneme recognition with a CTC head~\cite{xu2021simple} as the phoneme encoder, following SelfTalk~\cite{peng2023selftalk}.
It maps $X_{1:T}$ to per-frame states $f_t^{ph}$ and phoneme predictions, whose argmax with CTC collapsing yields a pseudo ground-truth sequence $Y$; audio features are interpolated to the mesh frame rate.
Instead of its 33-class English tokens, we use 392 IPA phonemes so that identical pronunciations across languages share the same target.
On the mesh side, since pronunciation appears around the mouth, a transformer encoder encodes only the FLAME-defined lip-region vertices of $\hat{A}_{1:T}$ into a lip feature $f_t^{lip}$.
A linear head projects it to an IPA phoneme distribution $P_t \in \mathbb{R}^{392}$.
The two losses align mesh and audio at different levels.
At the symbol level, $\mathcal{L}_{align}$ matches the mesh-predicted phoneme distribution $P_{1:T}$ with $Y$.
At the feature level, $\mathcal{L}_{lat}$ matches $f_t^{lip}$ to $f_t^{ph}$, providing a denser signal than symbols alone:
\begin{equation}
\mathcal{L}_{align} = \mathrm{CTC}(P_{1:T},\; Y), \quad
\mathcal{L}_{lat} = \frac{1}{T} \sum_{t=1}^{T} \| {f}_t^{lip} - f_t^{ph} \|_2^2.
\end{equation}
Since the phoneme encoder remains frozen, gradients from both losses flow back to the articulation pathway.

% \noindent\textbf{Lip-Reading Interpreter.}
% %
% Following SelfTalk~\cite{peng2023selftalk}, we adopt a self-supervised lip-reading framework, but replace its 33-class English token prediction with 392 IPA phonemes predicted directly from audio, providing a language-agnostic representation where identical pronunciations across languages map to the same symbol without requiring ground-truth transcripts.
% %
% As the multilingual phoneme encoder, we use a frozen XLSR-53 model fine-tuned for IPA phoneme recognition with a CTC head~\cite{xu2021simple}.
% %
% During training, lip-region vertices of the articulation mesh $\hat{A}_{1:T}$ are encoded into a lip feature $\mathbf{f}_t^{lip}$ via a transformer encoder, and a linear head projects it to an IPA phoneme distribution $P_t \in \mathbb{R}^{392}$.
% %
% Since the phoneme encoder is trained with a CTC objective, its argmax predictions preserve the temporal ordering of the spoken phonemes and serve as pseudo ground-truth sequences $Y$.
% %
% We train the interpreter with CTC loss~\cite{graves2006connectionist} and a latent consistency loss against the frozen encoder states $H_t^{ph}$:
% %
% \begin{equation}
% \mathcal{L}_{align} = \mathrm{CTC}(P_{1:T},\; Y), \quad
% \mathcal{L}_{lat} = \frac{1}{T} \sum_{t=1}^{T} \| \mathbf{f}_t^{lip} - H_t^{ph} \|_2^2.
% \end{equation}

\noindent\textbf{Phoneme-Aware Lip Loss.}
The two alignment losses shape the articulation mesh, but do not guarantee that the lip shapes survive in the final mesh, where the emotion offset may distort the mouth precisely when articulation matters most.
We therefore introduce the phoneme-aware lip loss $\mathcal{L}_{lip}$, applied to $\hat{M}_{1:T}$ rather than the articulation mesh, which emphasizes articulation-critical frames where the lip configuration is phonetically decisive, such as lip closures and openings:
\begin{equation}
\mathcal{L}_{lip} = \frac{1}{T} \sum_{t=1}^{T} w_t \cdot \| \hat{M}_t - M_t \|_2^2,
\end{equation}
where $M_t$ is the ground-truth mesh at frame $t$ and $w_t$ is a frame weight peaking at these frames, applied to the full mesh.
Prior work~\cite{thambiraja2023imitator} enforces lip closure for bilabials, but requires transcripts and language-specific forced alignment, neglecting lip opening dynamics.
In contrast, we leverage the CTC predictions of the frozen phoneme encoder to locate these frames without transcripts: among frames preceding each bilabial, we take the one with the smallest inner-lip distance as the closure point, and within each open vowel region, the largest as the opening point.
The weight $w_t$ combines Gaussian maps centered at the detected points:
\begin{equation}
\label{eq:gaussian_weight}
w_t = \max_{t^* \in \mathcal{C} \cup \mathcal{O}} \exp\left(-\frac{(t - t^*)^2}{2\sigma^2}\right),
\end{equation}
where $\mathcal{C}$ and $\mathcal{O}$ denote closure and opening frame indices, and $\sigma$ controls the temporal width.

\subsection{Emotion-Discriminative Supervision}
\label{sec:EDS}
While the emotion pathway is conditioned on emotion labels, reconstruction losses alone do not guarantee that its offsets are organized by emotion.
As shown in Figure~\ref{fig:framework}(c), EDS supervises the offset space: offsets of the same emotion are pulled together and those of different emotions pushed apart, using supervised contrastive learning~\cite{khosla2020supervised}.

\noindent\textbf{Emotion Contrastive Loss.}
%
% \noindent\textbf{Supervised Contrastive Objective.}
%
We apply the objective to the post-gate emotion offset $E^{o}_{1:T}$, so that the supervised representation matches what is added to the final mesh.
The offset is temporally averaged and passed through a projection head, yielding an $\ell_2$-normalized embedding $z$.
Following common practice in this task, we use a batch size of one to handle variable-length clips, so in-batch contrastive pairs are unavailable.
We therefore follow MoCo~\cite{he2020momentum} and maintain a queue of $N$ past embeddings produced by a momentum encoder, an exponential-moving-average copy of the emotion pathway and projection head.
Given the emotion label $e$ and the queue $\{(z_m, e_m)\}_{m=1}^{N}$, the loss is
%
% Given the emotion label $e$ and a memory queue $\{(z_m, e_m)\}_{m=1}^{N}$ of past embeddings, the loss is
%
\begin{equation}
\mathcal{L}_{emo} = -\frac{1}{|\mathcal{P}|} \sum_{m \in \mathcal{P}} \log \frac{\exp(z \cdot z_m / \tau)}{\sum_{n=1}^{N} \exp(z \cdot z_n / \tau)},
\label{eq:supcon}
\end{equation}
where $\mathcal{P} = \{m \mid e_m = e\}$ is the set of same-emotion entries in the queue and $\tau$ is a temperature parameter.
$\mathcal{L}_{emo}$ is activated once the queue is filled, and queue embeddings are detached from gradient computation.
%
% \noindent\textbf{Momentum Queue.}
% %
% Since our model is trained with a batch size of one, in-batch contrastive pairs are unavailable.
% %
% Following MoCo~\cite{he2020momentum}, we maintain a queue of $N$ past embeddings produced by a momentum encoder---an exponential-moving-average copy of the emotion pathway and projection head---so that queue entries remain consistent as the model evolves.
%
% The loss is activated after the queue is filled, and queue embeddings are detached from gradient computation.

\subsection{Training Objective}
\label{sec:objective}
The overall loss is
\begin{align}
\mathcal{L} = \; & \lambda_{rec}\mathcal{L}_{rec} + \lambda_{vel}\mathcal{L}_{vel} + \lambda_{lip}\mathcal{L}_{lip} \nonumber \\
& + \lambda_{align}\mathcal{L}_{align} + \lambda_{lat}\mathcal{L}_{lat} + \lambda_{emo}\mathcal{L}_{emo},
\end{align}
where $\mathcal{L}_{rec}$ is the per-frame reconstruction loss and $\mathcal{L}_{vel}$ is the velocity loss for temporal smoothness, both computed on the final mesh $\hat{M}_{1:T}$.
The weighting coefficients $\{\lambda_*\}$ are provided in Appendix~\ref{sec:training_details}.
%
% The loss weights $\lambda$ and further training details are provided in the supplementary material.

\begin{table*}[t]
\centering
\caption{
Quantitative comparison on three test sets: MLED (20 languages, 8 emotions), RAVDESS (English, 8 emotions), and UTeMo (Spanish, 7 emotions). 
\textbf{Bold}: best, \underline{underline}: second best.
}
\label{tab:quantitative_results}
\scriptsize
\setlength{\tabcolsep}{8pt}
\renewcommand{\arraystretch}{0.75}
\begin{tabular}{l|ccccc|ccc|ccc}
\toprule
\multirow{3}{*}{Method} & \multicolumn{5}{c|}{MLED} & \multicolumn{3}{c|}{RAVDESS} & \multicolumn{3}{c}{UTeMo} \\
\cmidrule(lr){2-6} \cmidrule(lr){7-9} \cmidrule(lr){10-12}
& LVE$\downarrow$ & EVE$\downarrow$ & FDD$\downarrow$ & \multirow{2}{*}{LSE-D$\downarrow$} & \multirow{2}{*}{LSE-C$\uparrow$} & LVE$\downarrow$ & EVE$\downarrow$ & FDD$\downarrow$ & LVE$\downarrow$ & EVE$\downarrow$ & FDD$\downarrow$ \\
& $\times 10^{-4}$ & $\times 10^{-5}$ & $\times 10^{-6}$ & & & $\times 10^{-5}$ & $\times 10^{-6}$ & $\times 10^{-7}$ & $\times 10^{-5}$ & $\times 10^{-6}$ & $\times 10^{-7}$ \\
\midrule
FaceFormer & 1.5206 & 0.8012 & 1.0922 & 12.7539 & 0.5959 & 4.8953 & 3.8190 & 3.3395 & 3.5083 & 2.6733 & 2.9962 \\
FaceDiffuser & 1.7122 & \underline{0.7943} & 0.7536 & 12.3705 & 0.7138 & \underline{4.1021} & 3.3193 & 2.7333 & \underline{2.6744} & \underline{2.2251} & 2.1717 \\
Imitator & \underline{1.4661} & 0.8533 & 1.3915 & 13.1527 & 0.5078 & 4.9003 & 4.0539 & 4.0125 & 4.4062 & 2.4054 & 3.5277 \\
SelfTalk & 1.4955 & 0.8529 & \underline{0.5635} & \underline{12.2059} & \underline{0.7389} & 5.1336 & \underline{3.0058} & \underline{1.6577} & 3.0766 & 2.3043 & \textbf{0.8633} \\
ProbTalk3D & 1.6904 & 2.1323 & 1.4839 & 12.3889 & 0.7136 & 10.0809 & 4.5368 & 4.8106 & 5.1316 & 3.1584 & 3.8209 \\
DEEPTalk & 2.2470 & 3.0330 & 6.3342 & 12.3551 & 0.6461 & 19.3849 & 9.5094 & 2.2391 & 18.6952 & 8.0939 & 2.1483 \\
\midrule
\textbf{Ours} & \textbf{1.4342} & \textbf{0.7787} & \textbf{0.5456} & \textbf{12.1641} & \textbf{0.7520} & \textbf{3.7479} & \textbf{2.9547} & \textbf{1.5388} & \textbf{2.6629} & \textbf{2.2220} & \underline{1.1145} \\
\bottomrule
\end{tabular}
\end{table*}

\begin{table}[t]
\centering
\caption{
Effect of MLED as a pre-training corpus.
FF: FaceFormer, FD: FaceDiffuser, IM: Imitator, ST: SelfTalk, PT: ProbTalk3D, DT: DEEPTalk.
\colorbox{bestcolor}{Highlighted} cells indicate improvement over the original pre-training dataset.
}
\label{tab:finetuning}
\scriptsize
\setlength{\tabcolsep}{3pt}
\renewcommand{\arraystretch}{0.71}
\begin{tabular*}{\columnwidth}{@{\extracolsep{\fill}}ll|ccc|ccc@{}}
\toprule
\multirow{3}{*}[-0.5ex]{Model} & \multirow{3}{1.25cm}[-0.5ex]{Dataset for Pre-Training} & \multicolumn{3}{c|}{RAVDESS} & \multicolumn{3}{c}{UTeMo} \\
\cmidrule(lr){3-5} \cmidrule(lr){6-8}
& & LVE$\downarrow$ & EVE$\downarrow$ & FDD$\downarrow$ & LVE$\downarrow$ & EVE$\downarrow$ & FDD$\downarrow$ \\
& & $\times 10^{-4}$ & $\times 10^{-5}$ & $\times 10^{-7}$ & $\times 10^{-4}$ & $\times 10^{-5}$ & $\times 10^{-7}$ \\
\midrule
\multirow{2}{*}{FF} & VOCASET & 1.1848 & 0.4860 & 3.7378 & 0.9976 & 0.3396 & 2.9780 \\
& MLED & \best{1.0461} & \best{0.4735} & 3.8227 & \best{0.7020} & \best{0.3307} & 3.4759 \\
\midrule
\multirow{2}{*}{FD} & VOCASET & 0.4369 & 0.3471 & 3.4869 & 0.4784 & 0.3581 & 3.7968 \\
& MLED & \best{0.4277} & \best{0.3393} & \best{3.4007} & \best{0.3546} & \best{0.2476} & \best{2.7546} \\
\midrule
\multirow{2}{*}{IM} & VOCASET & 0.8369 & 0.6217 & 6.0976 & 0.7188 & 0.4327 & 5.3186 \\
& MLED & \best{0.8336} & \best{0.5703} & 6.3101 & 0.7933 & \best{0.4007} & 5.8478 \\
\midrule
\multirow{2}{*}{ST} & VOCASET & 0.9101 & 0.4387 & 6.0071 & 0.7776 & 0.3698 & 4.7942 \\
& MLED & \best{0.8746} & 0.4969 & \best{5.8191} & \best{0.7662} & \best{0.3668} & 5.0797 \\
\midrule
\multirow{2}{*}{PT} & MEAD & 1.2025 & 0.5538 & 6.5001 & 0.7667 & 0.4407 & 5.4108 \\
& MLED & \best{1.1395} & \best{0.5414} & \best{6.4333} & \best{0.7422} & \best{0.4244} & 5.4454 \\
\midrule
\multirow{2}{*}{DT} & MEAD & 1.8526 & 2.1540 & 6.7617 & 1.8264 & 2.2261 & 8.2654 \\
& MLED & 1.9013 & \best{1.2857} & \best{2.1459} & \best{1.6536} & \best{1.4127} & \best{5.5264} \\
\bottomrule
\end{tabular*}
\end{table}

\section{MLED: Multilingual Emotional Dataset}
To capture diverse emotional expressions from multilingual speech, we construct a multilingual emotional dataset (MLED), spanning 20 languages and 8 emotion categories.
%
% To enable training of 3D talking head models that capture diverse emotional expressions from multilingual speech, we construct a multilingual emotional dataset (MLED), spanning 20 languages and 8 emotion categories.
%
Building upon MultiTalk~\cite{sungbin24_interspeech}, a multilingual 3D talking head dataset primarily consisting of neutral speech and facial expressions, our pipeline augments it with diverse emotional expressions while preserving the linguistic content through two modules: emotion-guided speech transformation and emotion-guided mesh deformation.
%
%Building upon MultiTalk~\cite{sung2024multitalk}, a multilingual 3D talking head dataset containing neutral speech and facial meshes, our pipeline enriches the neutral data with emotional expressiveness while preserving linguistic content, through two modules: emotion-guided speech transformation and emotion-guided mesh deformation.
%
Full construction details are provided in Appendix~\ref{sec:dataset_construction_details}.

\noindent\textbf{Emotion-Guided Speech Transformation.}
To generate emotional multilingual speech, we transfer emotional characteristics from English emotional utterances to neutral multilingual utterances while preserving the original linguistic content.
Specifically, we employ Seed-VC~\cite{liu2024zero}, a pre-trained zero-shot voice conversion model, using neutral speech from MultiTalk as the source and RAVDESS~\cite{livingstone2018ryerson} utterances from 8 emotion categories as emotional references.
To ensure quality, we apply a two-stage filtering procedure. 
We first verify content preservation with automatic speech recognition (ASR), measuring word and character error rates against the source transcripts, and then assess perceptual quality using DNSMOS~\cite{reddy2021dnsmos}.
%
% We first verify content preservation using ASR-based WER/CER, and then assess perceptual quality using DNSMOS~\cite{reddy2021dnsmos}.
%
Only samples passing both stages are retained.
The resulting dataset contains 20 hours of speech.
The converted speech preserves the spoken content, with an average WER/CER of 5.84\%/4.84\%, within the 5.57--18.98\% WER range reported by recent zero-shot voice conversion models on LibriTTS~\cite{zen2019libritts,du2024cosyvoice,qin2023openvoice,liu2024zero,sim2025qr}.
Its perceptual quality is also acceptable, with an average DNSMOS of 3.21, above the Fair threshold of 3.0~\cite{tp2003subjective}.
%
% The generated speech achieves an average WER/CER of 5.84\%/4.84\%, comparable to recent zero-shot voice conversion models reporting WERs of 5.57--18.98\% on LibriTTS~\cite{zen2019libritts,du2024cosyvoice,qin2023openvoice,liu2024zero,sim2025qr}.
% %
% In addition, it achieves an average MOS of 3.21, exceeding the Fair threshold (3.0)~\cite{tp2003subjective}.
% %
% Together, these results validate the quality of the generated emotional speech, demonstrating strong linguistic preservation and perceptual quality.
%
%We transfer emotional characteristics from English emotional speech to neutral multilingual utterances while preserving the linguistic content.
%
%Specifically, we employ the pre-trained Seed-VC~\cite{liu2024zero}, a zero-shot voice conversion model, using neutral audio tracks from MultiTalk as sources and RAVDESS~\cite{livingstone2018ryerson} utterances across eight emotion categories as emotional references.
%
%To ensure quality, we apply a two-stage filtering procedure that verifies content preservation via ASR-based WER/CER and perceptual quality via DNSMOS~\cite{reddy2021dnsmos}, retaining only samples that pass both criteria.
%
% The resulting dataset totals 20 hours across 20 languages, evenly distributed over 8 emotion categories, achieving an average WER of 5.84\% and CER of 4.84\%---comparable to recent zero-shot voice conversion models reporting WERs of 5.57--18.98\% on LibriTTS~\cite{zen2019libritts,du2024cosyvoice,qin2023openvoice,liu2024zero,sim2025qr}---and an average MOS of 3.21, above the Fair threshold (3.0)~\cite{tp2003subjective}.

\noindent\textbf{Emotion-Guided Mesh Deformation.}
In addition to emotional speech, MLED requires corresponding 3D facial meshes that retain the original articulation while conveying emotional expressions.
%
%Alongside emotional audio, MLED requires 3D facial meshes reflecting both articulation and emotional expression.
%
We adopt EmoVOCA~\cite{nocentini2025emovoca}, which composes talking motion and emotional expression through separate encoders and a joint decoder, and retrain its talking encoder on MultiTalk meshes to enable multilingual coverage.
Let $M_0$ denote the neutral template and $S = M - M_0$ the displacement of a mesh $M$, which serves as the encoder input.
The talking displacement $S_{\mathrm{tlk}}$ is reconstructed from its MultiTalk video with Spectre~\cite{filntisis2022visual}, carrying the articulation of the original speech, while the emotional displacement $S_{\mathrm{emo}}$ is taken from an expression sequence of the target emotion in Florence 4D~\cite{principi2023florence}, carrying emotional deformation without speech.
The two are encoded into $z_{\mathrm{tlk}} = \mathcal{E}_{\mathrm{tlk}}(S_{\mathrm{tlk}})$ and $z_{\mathrm{emo}} = \mathcal{E}_{\mathrm{emo}}(S_{\mathrm{emo}})$, and the decoder $\mathcal{D}$ reconstructs a displacement from the two weighted codes, yielding the emotional mesh
\begin{equation}
    M = \mathcal{D}(\alpha z_{\mathrm{tlk}}, \beta z_{\mathrm{emo}}) + M_0,
\label{eq:M}
\end{equation}
where $\alpha$ and $\beta$ control the contribution of talking motion and emotional expression, and are constant over time in the original EmoVOCA formulation.
%
% We extract neutral meshes from MultiTalk videos using Spectre~\cite{filntisis2022visual} and transfer emotional dynamics from Florence 4D~\cite{principi2023florence} by leveraging EmoVOCA~\cite{nocentini2025emovoca}, retrained with MultiTalk meshes for its talking encoder to enable multilingual capability.
% %
% Let $M$ denote a 3D facial mesh, $M_0$ its neutral template, and $S = M - M_0$ the displacement used as encoder input.
% %
% A source talking displacement $S_t$ and a reference emotional displacement $S_e$ are encoded by the talking encoder $\mathcal{E}_t$ and emotional encoder $\mathcal{E}_e$ into $z_t = \mathcal{E}_t(S_t)$ and $z_e = \mathcal{E}_e(S_e)$, and the final mesh is decoded from their weighted combination:
% %
% \begin{equation}
%     \hat{M} = \mathcal{D}(\alpha z_t, \beta z_e) + M_0,
% \label{eq:M}
% \end{equation}
% %
% where $\alpha$ and $\beta$ are fixed weights controlling the contribution of talking motion and emotional expression.
%
%\noindent\textbf{Dynamic Emotion Weighting.}
%
Facial motion intensity, however, should vary with the amplitude of the input speech, and the fixed weight $\beta$ in~\eqref{eq:M} cannot capture such temporal dynamics, leading to overly uniform upper-face motion.
%
% Facial motion intensity should vary with the amplitude of the input speech; however, the fixed weight $\beta$ in~\eqref{eq:M} cannot capture such temporal dynamics, leading to overly uniform upper-face motion.
%
We therefore replace $\beta$ with a frame-wise coefficient computed from the normalized amplitude $a_t$ at frame $t$:
\begin{equation}
\beta_t = \beta_{\min} + \frac{a_t - a_{\min}}{a_{\max} - a_{\min}} \left(\beta_{\max} - \beta_{\min}\right),
\end{equation}
where $a_{\min}$ and $a_{\max}$ denote the minimum and maximum amplitude within the sequence, and $\beta_{\min}=1.0$, $\beta_{\max}=3.0$ follow the range of EmoVOCA.
This modulates expression intensity in accordance with the audio energy: the amplitude-derived control exhibits a strong frame-level correlation with the resulting upper-face motion (macro Pearson $r=0.610$), whereas a fixed-weight counterpart with the same average intensity shows none ($r=-0.009$).
%
%\noindent\textbf{Dataset Validation.}
%
To verify the suitability of the resulting meshes, we evaluate them from three perspectives.
%
% To verify the suitability of the synthesized data for training, we evaluate MLED from three perspectives.
%
(1) Emotion distinctiveness: t-SNE on upper-face vertices shows that synthesized meshes form separated clusters by emotion, unlike the original neutral meshes.
(2) Lip synchronization: rendered synthesized meshes achieve an LSE-D of 11.573, statistically indistinguishable from the original neutral meshes (11.577; paired t-test, $p=0.608$), measured by SyncNet~\cite{chung2016out}.
(3) Motion statistics: compared with RAVDESS and UTeMo~\cite{cruzbarbosa2024utemo}, real emotional datasets fitted to the FLAME topology, MLED exhibits closely matching statistics on non-silent frames, with a median lip displacement of 0.0092 vs.\ 0.0098 and 0.0087, and its per-emotion lip-displacement profiles strongly correlate with both ($r=0.878$ and $0.911$).

\begin{figure*}[t]
    \centering
    \includegraphics[width=0.74\textwidth]{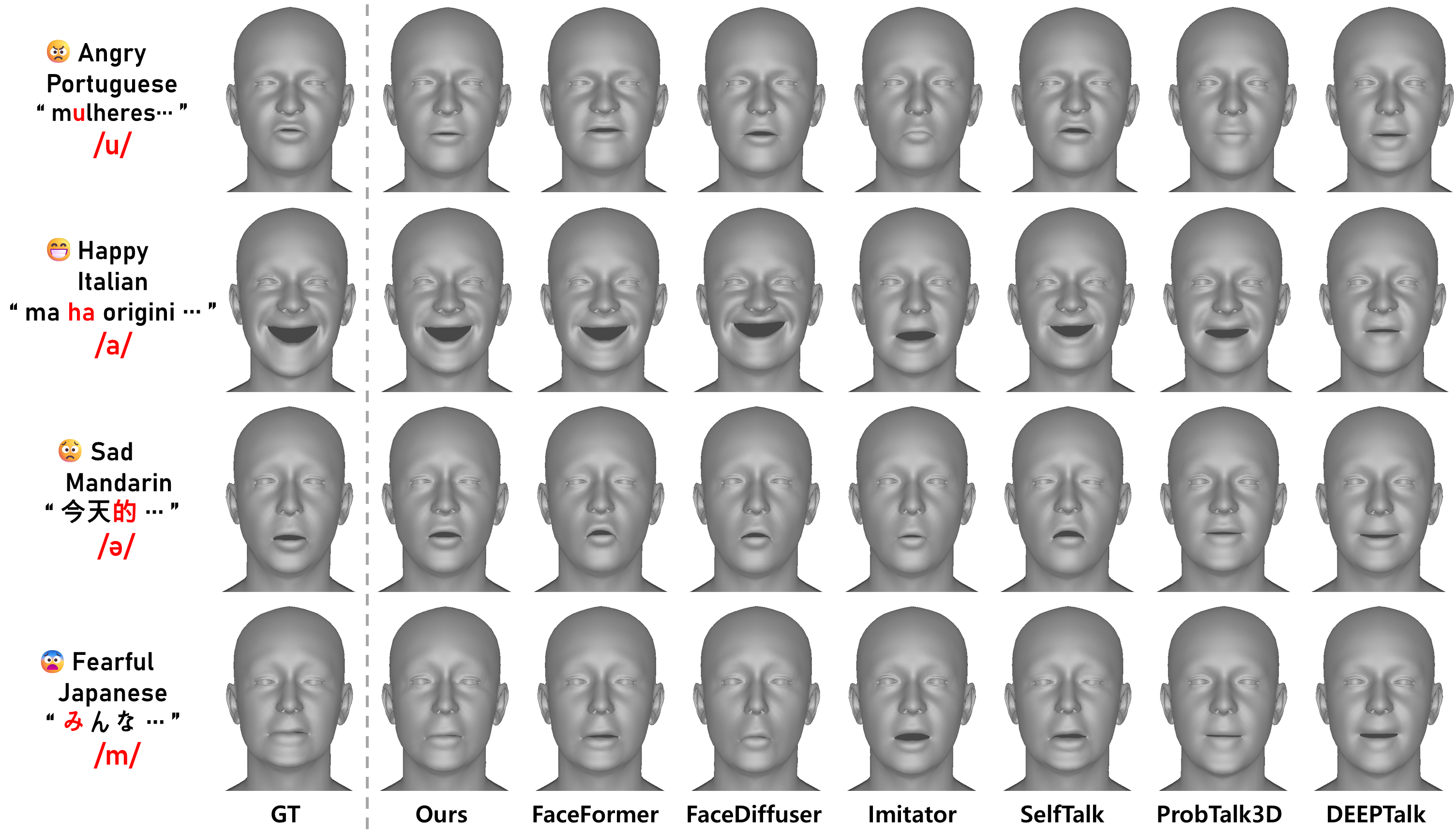}
    \caption{
    Qualitative comparison at articulation-critical frames on MLED, covering rounding, wide opening, narrow opening, and closure.
    Our model reproduces the ground-truth lip configuration, while baselines deviate in aperture or fail to close.
    }
    \label{fig:qualitative}
\end{figure*}

\section{Experiments}
\subsection{Experimental Setup}
\label{sec:ExperimentalSetup}
\noindent\textbf{Training Details.}
We use the Adam optimizer with a learning rate $10^{-4}$ and train for 20 epochs with batch size 1 on a single NVIDIA RTX 3090 GPU (${\sim}$7.5 hours on MLED); further details are provided in Appendix~\ref{sec:model_and_training_details}.
% 
% We use the Adam optimizer with a learning rate $10^{-4}$ and train for 20 epochs with batch size 1 on a single NVIDIA RTX 3090 GPU (${\sim}$7.5 hours on MLED).
% %
% For EDS, we use a queue of size 512 with momentum 0.999, temperature $\tau=0.07$, and a 128-dimensional projection head.
% %
% The lip-reading interpreter employs a transformer encoder with 1024 dimensions to encode lip features, followed by an IPA head.
% %
% Loss weights, per-dataset training schedules, and further architectural details are provided in the supplementary material.

\noindent\textbf{Datasets.}
We evaluate MultiEmoTalk on MLED and two real emotional datasets with meshes fitted to the FLAME topology, RAVDESS and UTeMo.
\textbf{MLED} contains 11,189 sequences balanced across languages and emotions, split by sequence (video, language, emotion) into 8,978/1,118/1,093 for train/val/test, so that no clip appears in more than one split.
\textbf{RAVDESS}~\cite{livingstone2018ryerson} contains English emotional videos from 24 speakers across 8 emotion categories, and \textbf{UTeMo}~\cite{cruzbarbosa2024utemo} features Spanish emotional videos from 14 speakers across 7 emotion categories; both are split with an 8:1:1 ratio.
Under stricter splits, Ours remains best on MLED test clips with unseen source videos (LVE 1.39 vs.\ 1.50) and on speaker-disjoint RAVDESS/UTeMo (1.19 vs.\ 1.33; 1.10 vs.\ 1.19).

\noindent\textbf{Baselines.}
We compare against six methods: FaceFormer~\cite{fan2022faceformer}, FaceDiffuser~\cite{stan2023facediffuser}, Imitator~\cite{thambiraja2023imitator}, SelfTalk~\cite{peng2023selftalk}, ProbTalk3D~\cite{wu2024probtalk3d}, and DEEPTalk~\cite{kim2025deeptalk}. 
For fair comparison, all baselines are retrained and evaluated under the same protocol as ours on each dataset.
%
% For evaluation on MLED, we retrain all baselines on our dataset, as shown in Table~\ref{tab:quantitative_results}. 
% %
% For cross-dataset evaluation, each model pre-trained on its original dataset or MLED is fine-tuned on the target dataset, as reported in Table~\ref{tab:finetuning}.
% %
% For further implementation details, refer to the supplementary material.

\subsection{Quantitative Results}
\label{sec:QuantitativeResults}
\noindent\textbf{Evaluation Metrics.} 
For vertex-based evaluation, we use \textbf{lip vertex error (LVE)} and \textbf{emotion vertex error (EVE)}, defined as the maximum squared $\ell_2$ error over lip and upper-face vertices per frame, respectively, and \textbf{face dynamics deviation (FDD)}, which measures the difference in motion standard deviation between predicted and ground-truth upper-face vertices.
For lip synchronization from rendered videos, we additionally report \textbf{LSE-D} and \textbf{LSE-C} using SyncNet~\cite{chung2016out}. 
LSE-D measures the minimum audio-visual feature distance, and LSE-C measures the synchronization confidence.

\noindent\textbf{Multilingual and Emotional Generation Quality.}
Each model is trained and evaluated separately on each dataset (Table~\ref{tab:quantitative_results}).
On MLED, MultiEmoTalk achieves the best scores on all five metrics, improving both lip synchronization (LVE, LSE-D/C) and emotional expressiveness (EVE, FDD) over all baselines.
This is attributed to the branch-factorized design of AEDA: phoneme supervision refines articulation on the articulation mesh without being disturbed by emotional deformation, while EDS organizes the emotion offsets without affecting lip accuracy.
Among the baselines, methods designed for neutral speech attain competitive LVE but substantially higher FDD, reflecting their limited upper-face dynamics on emotional speech.
The improvements carry over to RAVDESS and UTeMo, where our model achieves the best LVE and EVE on both real emotional benchmarks, demonstrating that the proposed disentanglement generalizes beyond the synthetic training distribution.
In particular, the amplitude gate remains effective on real recordings whose intensity was never synthetically controlled, indicating that the energy--expression coupling is a property of natural emotional speech.

% \noindent\textbf{Emotion Recognition Accuracy.}
% %
% While LVE, EVE, and FDD measure geometric deviation, they do not directly verify whether the generated motion conveys the intended emotion.
% %
% To address this, we adopt a cross-dataset emotion-recognition protocol on our generated meshes.
% %
% We train a 6-class upper-face emotion classifier on Florence 4D~\cite{principi2023florence}, an external captured emotional mesh dataset, and apply it to the meshes generated by our model on the MLED test set.
% %
% Since Florence 4D contains non-speaking expressions, we exclude the lip region to prevent articulation cues from affecting classification.
% %
% Under this protocol, the classifier achieves 73.19\% video-level accuracy, far above the 16.7\% chance level, despite never being trained on    MLED or on any generated data.
% %
% This indicates that our model produces upper-face motion carrying emotion-discriminative cues recognizable by an external classifier, providing direct evidence of emotional correctness beyond vertex-based metrics.

\noindent\textbf{Effectiveness of Pre-training with MLED.}
%ss
We further examine the value of MLED as a pre-training corpus: each model is pre-trained on either its original dataset or MLED, and then fine-tuned on RAVDESS or UTeMo.
%
% Beyond serving as the training corpus of our model, we further examine whether MLED itself benefits existing methods as a pretraining resource.
%
% We compare models pre-trained on their original datasets versus MLED, then fine-tuned on RAVDESS and UTeMo.
%
As shown in Table~\ref{tab:finetuning}, MLED pre-training generally improves LVE and EVE on both datasets.
Notably, DEEPTalk achieves EVE reductions of 40.3\% on RAVDESS and 36.5\% on UTeMo, confirming that MLED's multilingual coverage provides a stronger initialization for emotional fine-tuning.
FDD shows mixed results.
Across three seeds on MLED, our model remains best with LVE $1.428{\pm}0.015$ and EVE $0.772{\pm}0.009$.

\noindent\textbf{Emotion Recognition Accuracy.}
While LVE, EVE, and FDD measure geometric deviation, they do not directly verify whether the generated motion conveys the intended emotion.
To address this, we evaluate whether the intended emotion is recognizable by a classifier trained on Florence 4D~\cite{principi2023florence}, an external captured emotional mesh dataset, over the six emotion categories it shares with MLED, and applied to the meshes generated by our model on the MLED test set.
%
% To address this, we adopt a cross-dataset emotion-recognition protocol on our generated meshes.
% %
% We train a 6-class upper-face emotion classifier on Florence 4D~\cite{principi2023florence}, an external captured emotional mesh dataset, and apply it to the meshes generated by our model on the MLED test set.
%
Since Florence 4D contains non-speaking expressions, we exclude the lip region to prevent articulation cues from affecting classification.
Under this evaluation, the classifier achieves 73.19\% video-level accuracy, far above the 16.7\% chance level.
This indicates that our model produces upper-face motion carrying emotion-discriminative cues, providing supporting evidence of emotional correctness beyond vertex-based metrics.

\begin{figure}[t]
\centering
\begin{subfigure}{0.24\columnwidth}
    \includegraphics[width=\linewidth]{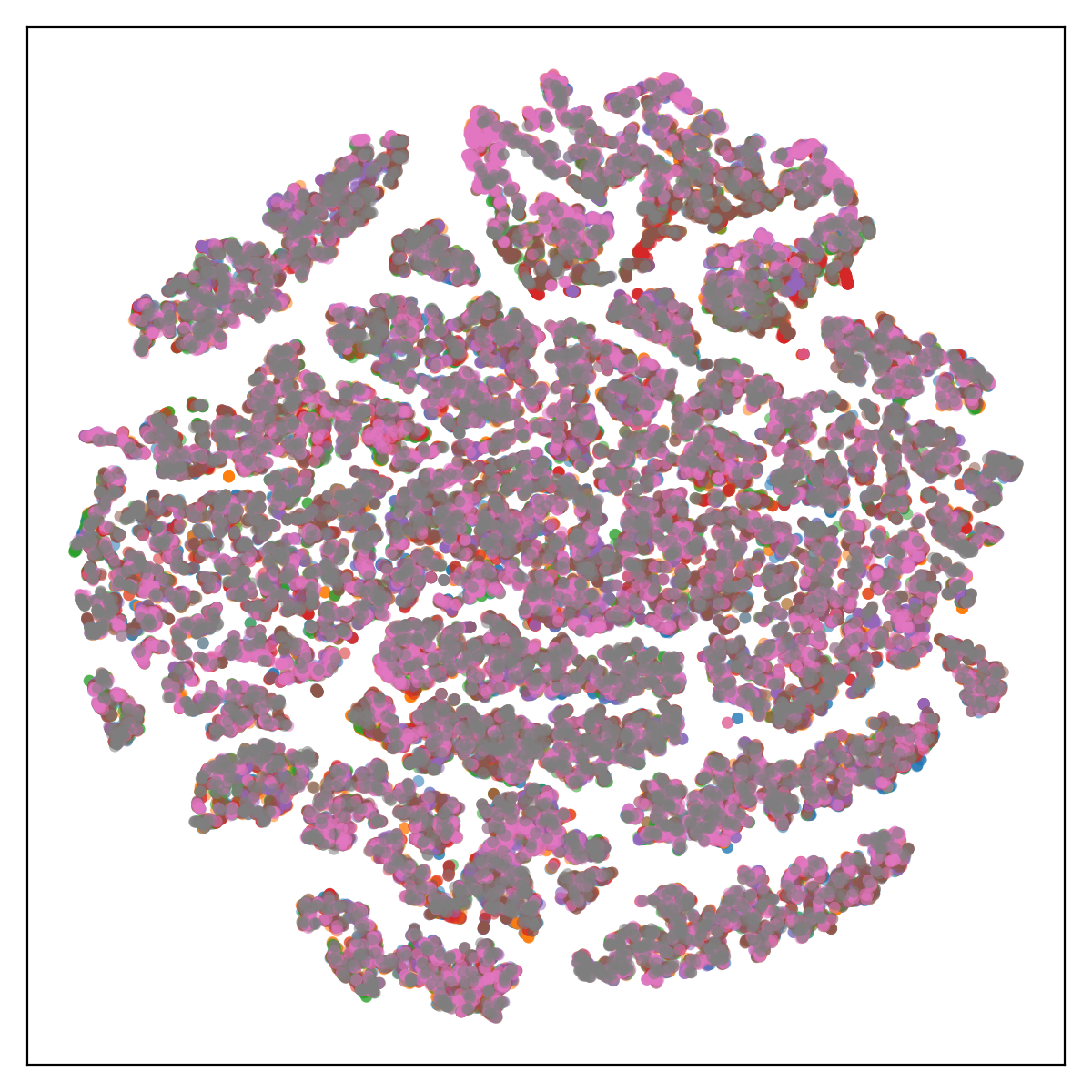}
    \caption{Artic.\ offset}
    \label{fig:tsne_artic}
\end{subfigure}
\hfill
\begin{subfigure}{0.24\columnwidth}
    \includegraphics[width=\linewidth]{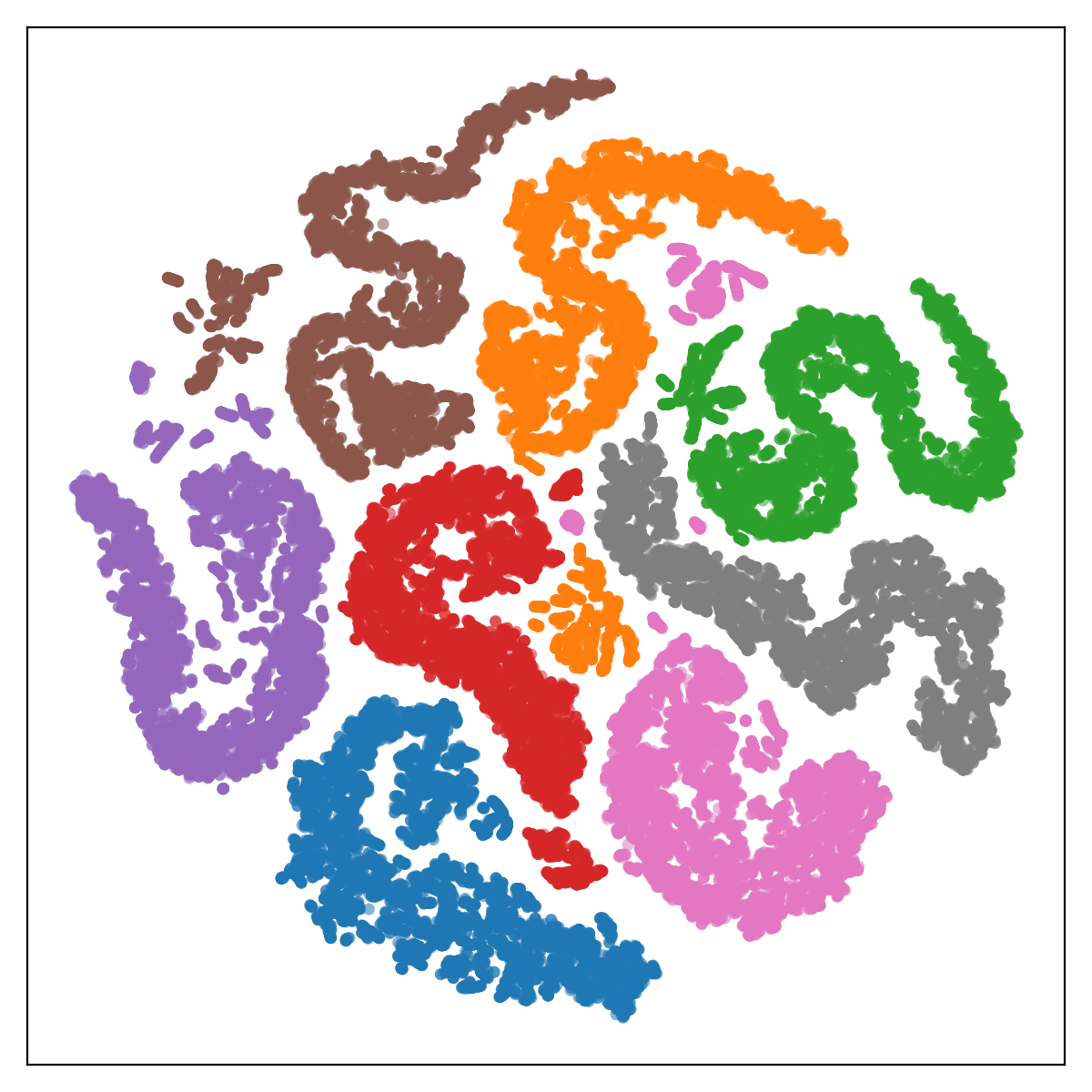}
    \caption{Emo.\ offset}
    \label{fig:tsne_full}
\end{subfigure}
\hfill
\begin{subfigure}{0.24\columnwidth}
    \includegraphics[width=\linewidth]{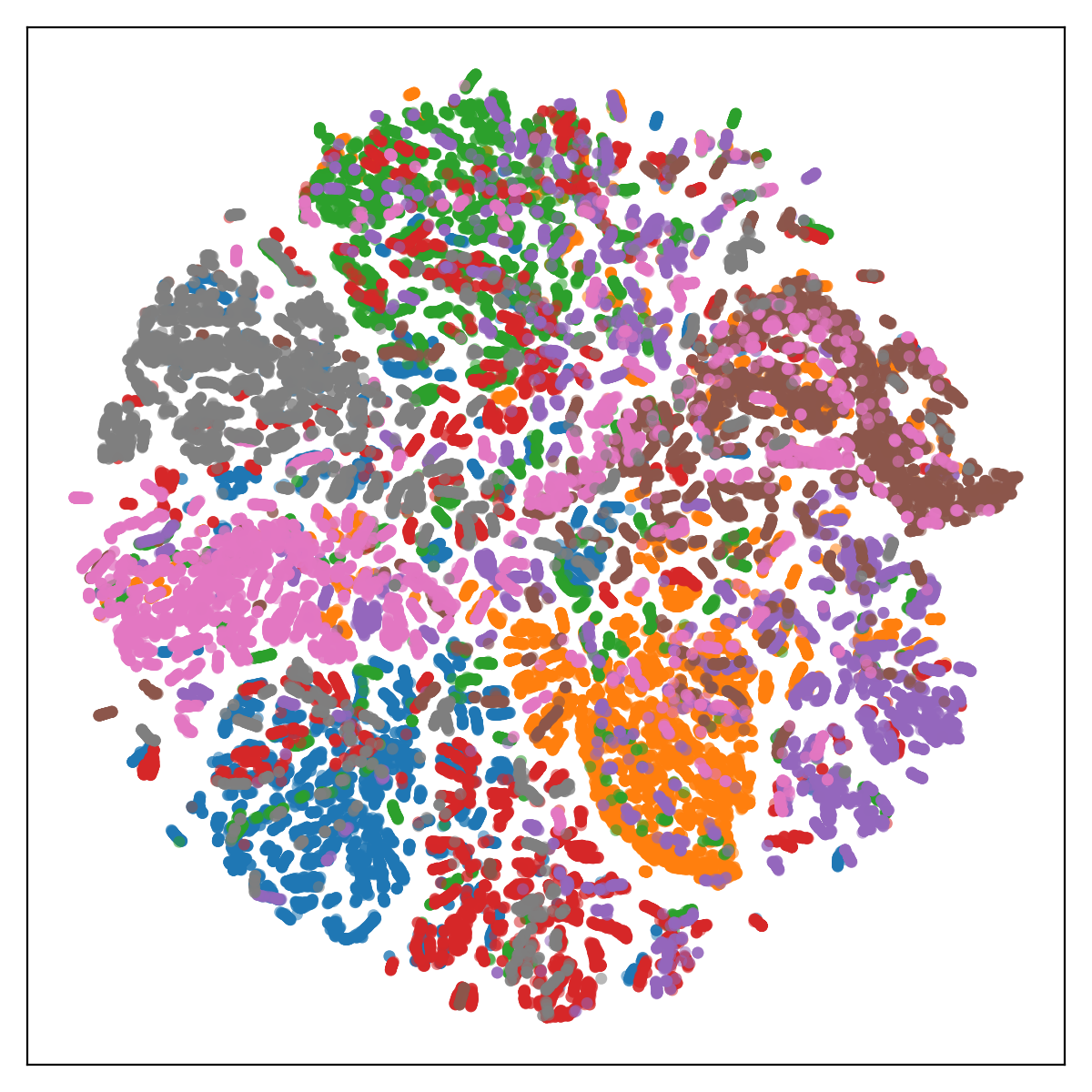}
    \caption{w/o E.\ token}
    \label{fig:tsne_wotoken}
\end{subfigure}
\hfill
\begin{subfigure}{0.24\columnwidth}
    \includegraphics[width=\linewidth]{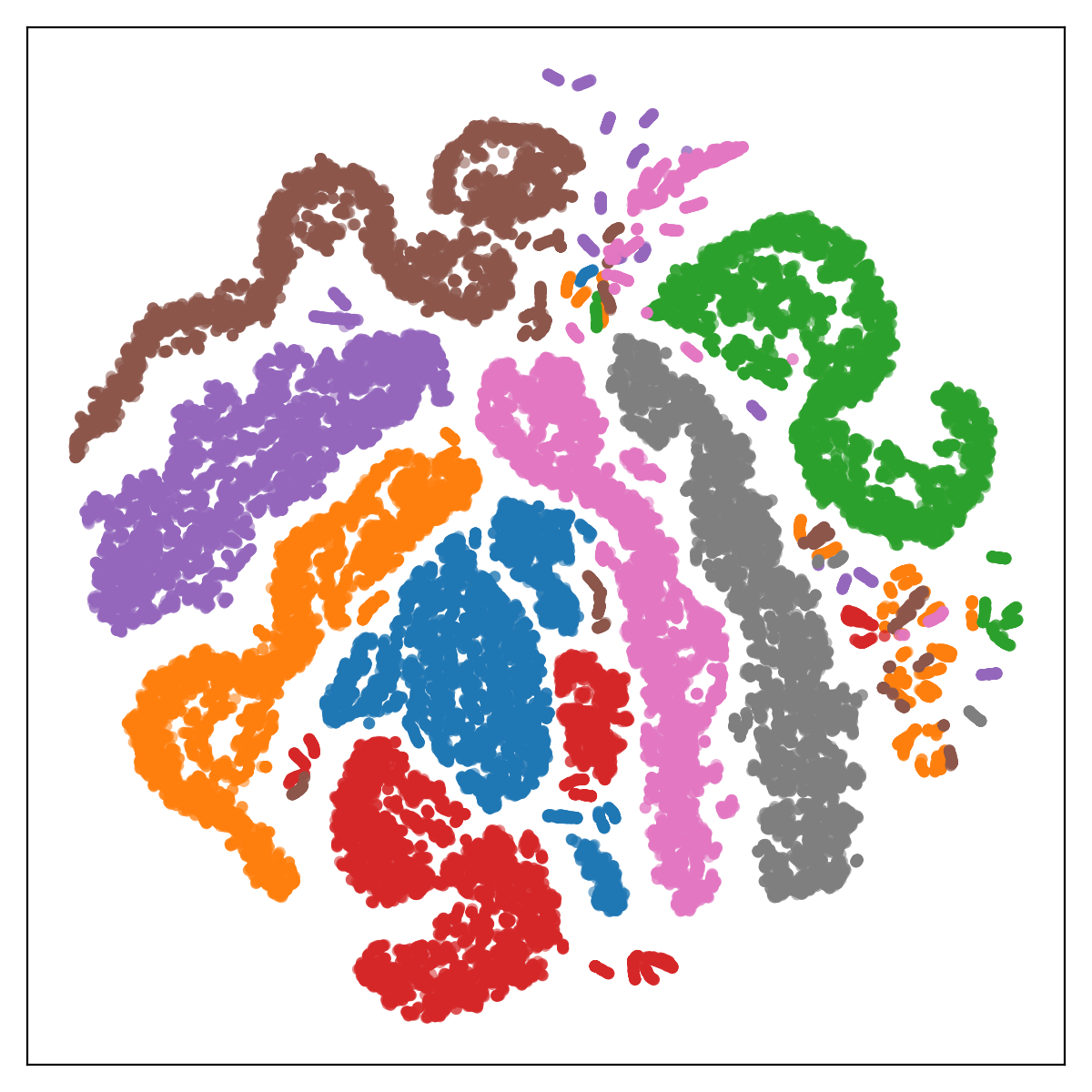}
    \caption{w/o $\mathcal{L}_{emo}$}
    \label{fig:tsne_wolemo}
\end{subfigure}
\caption{
t-SNE of pathway outputs on MLED: articulation offsets (a) show no emotional separation ($-0.10$), emotion offsets (b) form eight clusters ($0.92$), and removing the emotion token (c) or $\mathcal{L}_{emo}$ (d) degrades the structure ($0.10$, $0.78$).
}
\label{fig:tsne}
\end{figure}

% \begin{figure}[t]
% \centering
% \begin{subfigure}{0.46\columnwidth}
%     \includegraphics[width=\linewidth]{Figure/Main/Amplitude_Ravdess.png}
%     \caption{RAVDESS (surprised)}
%     \label{fig:gate_ravdess}
% \end{subfigure}
% \hfill
% \begin{subfigure}{0.46\columnwidth}
%     \includegraphics[width=\linewidth]{Figure/Main/Amplitude_Utemo.png}
%     \caption{UTeMo (calm)}
%     \label{fig:gate_utemo}
% \end{subfigure}
% \caption{
% %
% Effect of the amplitude gate on real benchmarks: the gate modulates expression intensity with speech, matching the ground truth, while removing it yields uniform intensity.
% %
% }
% \label{fig:gate_qual}
% \end{figure}

\subsection{Qualitative Results}
\label{sec:QualitativeResults}
\noindent\textbf{Comparison with Baselines.}
Figure~\ref{fig:qualitative} compares generated meshes at articulation-critical frames across four combinations of language and emotion, each demanding a distinct lip configuration.
Our model closely matches the ground truth in all cases: the rounded /u/, the wide opening of /a/, the narrow opening of /\textipa{@}/, and the bilabial closure of /m/.
In contrast, the baselines deviate in aperture: FaceFormer and FaceDiffuser over-open for /u/, ProbTalk3D and DEEPTalk barely open for /a/, and Imitator fails to close the lips for /m/.
These results visually confirm the quantitative gains: PAS enforces correct lip configurations at phonetically decisive moments, while the emotion pathway leaves them undisturbed.

\noindent\textbf{Pathway Disentanglement.}
Figure~\ref{fig:tsne} visualizes the offset spaces of both pathways via t-SNE.
The articulation offsets show no separation by emotion (silhouette $-0.10$), whereas the emotion offsets of the full model form eight distinct clusters ($0.92$).
Linear probes confirm this: emotion is predicted from articulation offsets at 14.1\% (chance 12.5\%), rising to 40.1\% without the emotion pathway, while phonemes are predicted from emotion offsets at only 16.0\%; see Appendix~\ref{sec:linear_probes}.
The intermediate variants reveal how this structure forms: label conditioning creates the emotional structure ($0.10$ without the emotion token) and EDS sharpens it into a discriminative one ($0.78$ without $\mathcal{L}_{emo}$).
%
% The intermediate variants further reveal how this structure is formed: without the emotion token the offsets remain unorganized ($0.10$), and without $\mathcal{L}_{emo}$ the clusters emerge but with looser boundaries ($0.78$)---indicating that label conditioning creates the emotional structure and EDS sharpens it into a discriminative one.

\begin{table}[t]
\centering
\caption{
Ablation study on MLED, removing each architectural and supervision component of MultiEmoTalk.
\textbf{Bold}: best, \underline{underline}: second best.
}
\label{tab:ablation}
\scriptsize
\setlength{\tabcolsep}{11pt}
\renewcommand{\arraystretch}{0.72}
\begin{tabular}{l|ccc}
\toprule
\multirow{2}{*}{Variant} & LVE$\downarrow$ & EVE$\downarrow$ & FDD$\downarrow$ \\
& $\times 10^{-4}$ & $\times 10^{-5}$ & $\times 10^{-6}$ \\
\midrule
\multicolumn{4}{l}{\textit{Architecture}} \\
w/o articulation pathway       & 1.6889 & 0.9696 & 0.6220 \\
w/o emotion pathway            & 1.5855 & 1.5813 & 1.2958 \\
w/o emotion token              & 1.6109 & 1.7182 & 0.8345 \\
w/o language token             & 1.4972 & 0.9565 & 0.8001 \\
w/o amplitude gate             & 1.4446 & 0.7962 & 1.3636 \\
w/o emotion2vec fine-tuning    & \textbf{1.4250} & 0.8333 & 0.8072 \\
\midrule
\multicolumn{4}{l}{\textit{Supervision}} \\
w/o $\mathcal{L}_{align}$      & 1.4426 & 0.8385 & 0.9399 \\
w/o $\mathcal{L}_{lat}$        & 1.4361 & 0.8259 & 0.7144 \\
w/o $\mathcal{L}_{lip}$        & 1.4486 & 0.8237 & 0.7334 \\
w/o $\mathcal{L}_{emo}$        & 1.4352 & 0.8035 & \underline{0.5551} \\
w/o $\mathcal{L}_{vel}$        & 1.4792 & \underline{0.7889} & 0.7968 \\
\midrule
\textbf{Full model}            & \underline{1.4342} & \textbf{0.7787} & \textbf{0.5456} \\
\bottomrule
\end{tabular}
\end{table}

\subsection{Ablation Study}
\label{sec:AblationStudy}
Table~\ref{tab:ablation} reports the results of removing each component of MultiEmoTalk on MLED.

\noindent\textbf{Pathway Decomposition and Conditioning.}
Removing either pathway causes severe degradation with mirrored failure modes: without the articulation pathway, lip accuracy collapses (LVE $1.43 \rightarrow 1.69$) while upper-face metrics remain relatively stable, whereas without the emotion pathway, expressiveness collapses (EVE $0.78 \rightarrow 1.58$) and articulation is also contaminated.
Removing the conditioning tokens is similarly harmful (EVE $1.72$ without the emotion token; LVE/EVE $1.50$/$0.96$ without the language token), confirming that each pathway requires its respective condition.
%
% Removing the conditioning tokens is similarly harmful: without the emotion token all metrics degrade sharply (EVE $1.72$), and without the language token both LVE and EVE worsen ($1.50$/$0.96$), confirming that each pathway requires its respective condition.

\noindent\textbf{Expressiveness Components.}
The amplitude gate and emotion2vec fine-tuning largely preserve LVE while governing expressiveness.
Notably, removing the gate leaves LVE and EVE nearly unchanged but worsens FDD by $2.5\times$ ($0.55 \rightarrow 1.36$), isolating its contribution to the temporal dynamics of upper-face intensity.
Without fine-tuning, emotion2vec attains a marginally better LVE at the cost of EVE and FDD, showing that fine-tuning trades slight lip accuracy for emotional expressiveness.

\noindent\textbf{Phoneme-Aware Articulation Supervision.}
Removing $\mathcal{L}_{align}$, $\mathcal{L}_{lat}$, or $\mathcal{L}_{lip}$ degrades LVE only marginally, as $\mathcal{L}_{rec}$ anchors the average lip accuracy; instead, FDD worsens markedly ($0.55 \rightarrow 0.71$--$0.94$).
Since PAS attributes articulation to the articulation mesh, removing them lets the emotion offset absorb articulatory residuals, disturbing upper-face dynamics; PAS thus acts as a routing mechanism maintaining the division of labor between the pathways.
We further verify $\mathcal{L}_{lip}$ at articulation-critical moments: training without it increases the mean lip-vertex error at CTC-detected closures (6.374 $\rightarrow$ 6.479\,mm) and openings (7.067 $\rightarrow$ 7.213\,mm) on the MLED test set.
%
% We further verify $\mathcal{L}_{lip}$ at articulation-critical moments: measuring the mean lip-vertex error at every CTC-detected event on the MLED test set, training without $\mathcal{L}_{lip}$ increases the error at both closures (6.374 $\rightarrow$ 6.479\,mm) and openings (7.067 $\rightarrow$ 7.213\,mm); detailed protocols are provided in the supplementary material.
%
% Removing $\mathcal{L}_{vel}$ degrades LVE (1.48) and FDD (0.80), confirming its role in temporal smoothness.

\begin{table}[t]
\centering
\caption{
Component ablation on real benchmarks.
\textbf{Bold}: best.
}
\label{tab:ablation_real}
\scriptsize
\setlength{\tabcolsep}{3pt}
\renewcommand{\arraystretch}{0.72}
\begin{tabular}{l|ccc|ccc}
\toprule
\multirow{3}{*}{Variant} & \multicolumn{3}{c|}{RAVDESS} & \multicolumn{3}{c}{UTeMo} \\
\cmidrule(lr){2-4} \cmidrule(lr){5-7}
& LVE$\downarrow$ & EVE$\downarrow$ & FDD$\downarrow$ & LVE$\downarrow$ & EVE$\downarrow$ & FDD$\downarrow$ \\
& $\times 10^{-5}$ & $\times 10^{-6}$ & $\times 10^{-7}$ & $\times 10^{-5}$ & $\times 10^{-6}$ & $\times 10^{-7}$ \\
\midrule
w/o emo. pathway       & 4.0471 & 3.1521 & 2.1024 & 2.8487 & 2.2914 & 1.4371 \\
w/o amp. gate        & 3.9092 & 3.0126 & 1.9866 & 2.7651 & 2.3360 & 1.2585 \\
w/o $\mathcal{L}_{emo}$   & 3.8769 & 3.1457 & 1.9430 & 2.6652 & 2.2249 & 1.2158 \\
\midrule
\textbf{Full model}       & \textbf{3.7479} & \textbf{2.9547} & \textbf{1.5388} & \textbf{2.6629} & \textbf{2.2220} & \textbf{1.1145} \\
\bottomrule
\end{tabular}
\end{table}

\noindent\textbf{Emotion-Discriminative Supervision.}
Removing $\mathcal{L}_{emo}$ barely changes mesh metrics, since vertex-based measures cannot capture the structure of the emotion offset space.
In Figure~\ref{fig:tsne}, however, the silhouette score drops from 0.92 to 0.78, an expressiveness loss invisible to geometric metrics.
%
% As shown in Figure~\ref{fig:tsne}, however, the emotion clusters become markedly less separated without it, dropping the silhouette score from 0.92 to 0.78---an expressiveness loss that geometric metrics alone fail to expose.

\noindent\textbf{Real-Benchmark Consistency.}
As shown in Table~\ref{tab:ablation_real}, removing each component from models trained on RAVDESS and UTeMo degrades performance as well, confirming that the disentangled design is not specific to synthetic data.

\section{Conclusion}
We propose MultiEmoTalk, which disentangles articulation and emotion through AEDA, with PAS enforcing phonetically faithful lip motion and EDS organizing discriminative emotion offsets.
We also construct MLED, to our knowledge the first large-scale 3D talking head dataset combining 20 languages with 8 emotion categories.
MultiEmoTalk achieves state-of-the-art results on MLED, RAVDESS, and UTeMo, and MLED serves as an effective pre-training corpus.
Our main limitation is the absence of natural multilingual emotional capture: MLED is synthesized, and real-data validation covers only English and Spanish, which we leave for future work.
We hope MultiEmoTalk and MLED lay a foundation for expressive multilingual talking head generation.

\section{Acknowledgments}
This work was partly supported by Institute of Information \& communications Technology Planning \& Evaluation (IITP) grant funded by the Korea government(MSIT) (No.RS-2025-25422680, Metacognitive AGI Framework and its Applications, 25 \%), Institute of Information \& communications Technology Planning \& Evaluation (IITP) grant funded by the Korea government(MSIT) (No.RS-2020-II201373, Artificial Intelligence Graduate School Program(Hanyang University), 25 \%), Institute of Information \& communications Technology Planning \& Evaluation (IITP) under the Leading Generative AI Human Resources Development grant funded by the Korea government (MSIT) (No. IITP-2026-RS-2026-25544647, 25\%) and the National Research Foundation of Korea(NRF) grant funded by the Korea government(MSIT) (RS-2025-00521432, 25 \%).

\bibliography{aaai2027}

\clearpage
\appendix
\setcounter{secnumdepth}{2}
\renewcommand{\thesection}{\Alph{section}}

\section*{Appendix}
This appendix provides additional details and results that complement the main text:
\begin{itemize}
    \item \textbf{Appendix~\ref{sec:dataset_construction_details}} provides dataset construction details, covering a comparison with existing datasets, the construction pipeline, voice conversion model selection, audio quality filtering, mesh deformation, and quality assessment of the synthesized meshes.
    \item \textbf{Appendix~\ref{sec:additional_experiments}} presents additional experiments, including full ablations on RAVDESS and UTeMo, strengthened baselines, PAS ablations, label-swap analysis, qualitative analyses of disentanglement and the amplitude gate, linear probes, and generalization results.
    \item \textbf{Appendix~\ref{sec:model_and_training_details}} describes the architecture and training configuration, along with implementation details of the phoneme-aware lip loss.
    \item \textbf{Appendix~\ref{sec:baseline_details}} details the baseline configurations for within-dataset evaluation and MLED pre-training, including the mesh-to-parameter conversion network and strengthened baselines.
    \item \textbf{Appendix~\ref{sec:additional_qualitative_results}} presents qualitative results, including MLED samples across language--emotion combinations and comparisons of all methods under within-dataset evaluation and MLED pre-training.
\end{itemize}

\section{Dataset Construction Details}
\label{sec:dataset_construction_details}

\subsection{Comparison with Existing Datasets}
\label{sec:dataset_comparison_details}
Table~\ref{tab:dataset_comparison} compares MLED with existing datasets for talking head generation, expanding the discussion in the main text.
2D emotional video datasets provide emotion labels but no 3D supervision, and most cover only English, with CHEAVD 2.0 (Mandarin) and UTeMo (Spanish) as non-English exceptions.
3D pseudo datasets obtain meshes by fitting parametric models to videos or by synthesis, yet each covers only one axis: MultiTalk offers broad multilingual coverage without emotion labels, while 3D-ETF, 3D-RAVDESS, and EmoVOCAv2 provide emotional variation only in English.
3D captured datasets offer high-quality scanned or reconstructed geometry, but are similarly restricted to neutral speech or to emotional speech in a single language.
MLED is the only dataset that combines multilingual coverage (20 languages) with emotional variation (8 categories) in a unified FLAME mesh representation, filling the gap between the two axes.

\begin{table}[t]
\centering
\caption{
Comparison of existing datasets for talking head generation. 
BSC: Blendshape Coefficients, BFM: Basel Face Model, FL: FLAME, Fit: Fitting, Syn: Synthesis, Scan: 4D Scanning, Recon: 3D Reconstruction.
}
\label{tab:dataset_comparison}
\scriptsize
\setlength{\tabcolsep}{3pt}
\renewcommand{\arraystretch}{0.8}
\begin{tabular*}{\columnwidth}{@{\extracolsep{\fill}}lccccc@{}}
\toprule
\textbf{Dataset} & \textbf{Type} & \textbf{Method} & \textbf{Lang.} & \textbf{\#Emo.} & \textbf{Dur.} \\
\midrule
\multicolumn{6}{c}{\textit{2D Datasets}} \\
\midrule
IEMOCAP & Video & -- & EN & 9 & 12h \\
SAVEE & Video & -- & EN & 7 & 0.5h \\
CREMA-D & Video & -- & EN & 6 & 5.26h \\
RAVDESS & Video & -- & EN & 8 & 1.48h \\
MEAD & Video & -- & EN & 8 & 40h \\
CHEAVD 2.0 & Video & -- & ZH & 8 & 7.9h \\
UTeMo & Video & -- & ES & 7 & 1.75h \\
\midrule
\multicolumn{6}{c}{\textit{3D Pseudo Datasets}} \\
\midrule
3D-ETF\textsubscript{H}\textsuperscript{$\dagger$} & BSC/FL Mesh & Fit & EN & -- & 5.49h \\
3D-ETF\textsubscript{R}\textsuperscript{$\dagger$} & BSC/FL Mesh & Fit & EN & 8 & 1.48h \\
3D-RAVDESS & FL Mesh & Fit & EN & 8 & 1.48h \\
SHOW & FL Param & Fit & EN & -- & 26.9h \\
MultiTalk & FL Mesh & Fit & Multi. & -- & 420h \\
EmoVOCAv2 & FL Mesh & Syn & EN & 11 & 18.6h \\
A2F-Bench & Mixed & Mixed & Multi. & -- & 18.53h \\
\midrule
\multicolumn{6}{c}{\textit{3D Captured Datasets}} \\
\midrule
BIWI & Mesh\textsuperscript{$\ddagger$} & Scan & EN & -- & 0.33h \\
VOCASET & FL Mesh & Scan & EN & -- & 0.5h \\
Multiface & Mesh\textsuperscript{$\ddagger$} & Scan & EN & -- & 0.67h \\
RenderMe-360 & FL Param & Recon$\rightarrow$Fit & EN, ZH & -- & -- \\
MMFace4D & BFM & Recon$\rightarrow$Fit & ZH & 7 & 36h \\
\midrule
\textbf{MLED (Ours)} & \textbf{FL Mesh} & \textbf{Fit$\rightarrow$Syn} & \textbf{Multi.} & \textbf{8} & \textbf{20h} \\
\bottomrule
\end{tabular*}
{\raggedright \textsuperscript{$\dagger$}\scriptsize 3D-ETF\textsubscript{H}: built from HDTF, 3D-ETF\textsubscript{R}: built from RAVDESS.\par}
{\raggedright \textsuperscript{$\ddagger$}\scriptsize Custom mesh topology (BIWI: 23,370 vertices; Multiface: 6,172 vertices).\par}
\end{table}

\begin{figure*}[t]
    \centering
    \includegraphics[width=\textwidth]{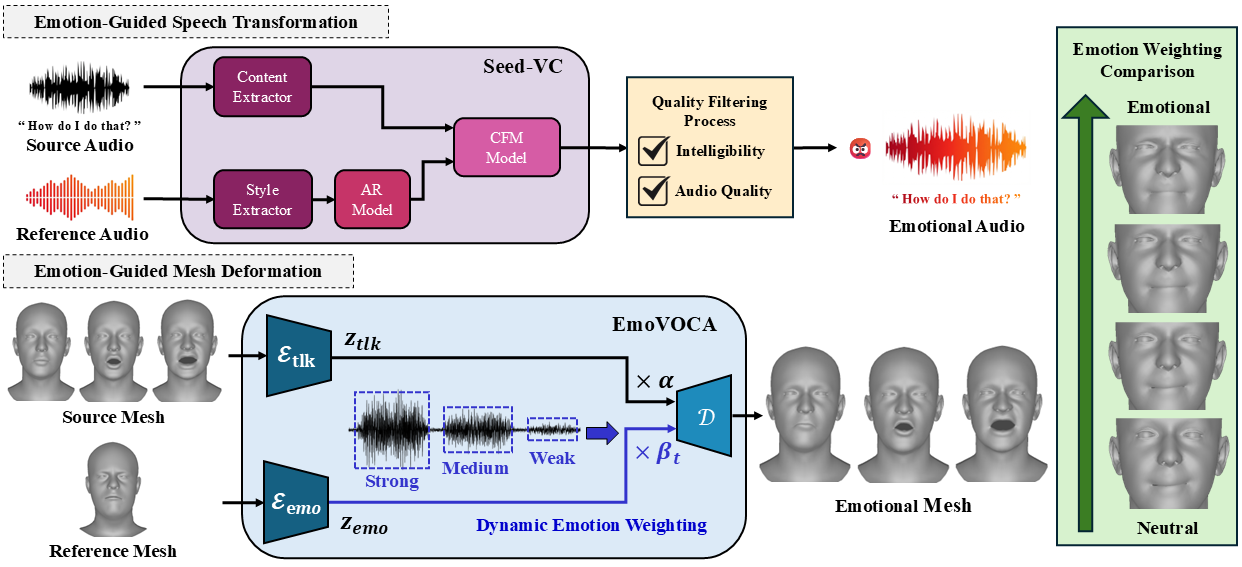}
    \caption{
    Overview of the MLED construction pipeline.
    For emotion-guided speech transformation (top), Seed-VC extracts linguistic content from the source audio and emotional style from the reference audio, then generates emotional speech through autoregressive (AR) modeling and conditional flow matching (CFM), followed by quality filtering.
    For emotion-guided mesh deformation (bottom), a retrained EmoVOCA combines talking motion encoding with dynamically weighted emotional encoding to synthesize expressive 3D facial meshes.
    }
    \label{fig:mled_pipeline}
\end{figure*}

\begin{table}[t]
    \centering
    \caption{
    Comparison of zero-shot voice conversion models for emotion-guided speech transformation.
    \textbf{Bold}: best.
    }
    \label{tab:vc_comparison}
    \small
    \setlength{\tabcolsep}{4pt}
    \renewcommand{\arraystretch}{0.9}
    \begin{tabular*}{\columnwidth}{@{\extracolsep{\fill}}lcccc@{}}
    \toprule
    \textbf{Model} & \textbf{Target} & \textbf{WER (\%) $\downarrow$} & \textbf{CER (\%) $\downarrow$} & \textbf{DNSMOS$\uparrow$} \\
    \midrule
    KNNVC   & Timbre  & 121.51 & 131.45 & 1.95 \\
    FreeVC  & Timbre  & \textbf{4.60} & 7.52 & 3.21 \\
    Vevo    & Style   & 41.91 & 47.40 & 3.02 \\
    \midrule
    Seed-VC & Style   & 5.74 & \textbf{4.64} & \textbf{3.30} \\
    \bottomrule
    \end{tabular*}
\end{table}

\subsection{MLED Construction Pipeline}
\label{sec:mled_pipeline}
Figure~\ref{fig:mled_pipeline} illustrates the overall MLED construction pipeline, expanding the overview in the main text.
We build MLED upon MultiTalk~\cite{sungbin24_interspeech}, a multilingual 3D talking head dataset that provides neutral speech and FLAME meshes across 20 languages, and enrich its neutral data with emotional expressiveness while preserving the underlying linguistic content.
The pipeline comprises two modules operating on the audio and mesh modalities.
Emotion-guided speech transformation converts neutral multilingual utterances into emotional speech by transferring the emotional style of English reference recordings through a zero-shot voice conversion model, followed by two-stage quality filtering (Sections~\ref{sec:vc_model_selection} and~\ref{sec:audio_quality_filtering_details}).
Emotion-guided mesh deformation synthesizes expressive facial meshes by combining talking motion with dynamically weighted emotional expression through a retrained EmoVOCA model (Appendix~\ref{sec:emotion_guided_mesh_deformation_details}).
The synthesized speech and meshes are then paired and validated to form the final dataset (Appendix~\ref{sec:synthesized_mesh_quality_assessment}).

\subsection{Voice Conversion Model Selection}
\label{sec:vc_model_selection}
To select an appropriate voice conversion model for the emotion-guided speech transformation described in the main text, we compare four representative zero-shot voice conversion models: KNNVC~\cite{baas2023voice}, FreeVC~\cite{li2023freevc}, Vevo~\cite{zhang2025vevo}, and Seed-VC~\cite{liu2024zero}.
The models are selected based on three criteria: (1) availability of official pretrained weights, (2) capability of speech-to-speech conversion without text transcripts, and (3) coverage of distinct architectural paradigms.
These include timbre-focused approaches that transfer speaker identity (KNNVC, FreeVC), and style-aware approaches that can capture broader acoustic characteristics from reference speech, such as prosodic patterns and speaking style (Vevo, Seed-VC).

We sample source utterances from MultiTalk~\cite{sungbin24_interspeech} and pair each with a RAVDESS~\cite{livingstone2018ryerson} emotional reference of the corresponding emotion category. 
All four models are evaluated on the same source-reference pairs under identical conditions.
For each utterance, we run the conversion five times and report the result with the lowest error rate as the representative output.

As shown in Table~\ref{tab:vc_comparison}, FreeVC achieves the lowest WER (4.60\%) by transferring only the timbre of the reference.
However, our goal of emotion-guided speech transformation requires a model that transfers the style of the reference to faithfully reflect its emotional characteristics.
Among the style-aware models, Seed-VC achieves a comparably low WER of 5.74\% and the lowest CER of 4.64\%, substantially outperforming Vevo (41.91\% WER, 47.40\% CER).
We attribute this gap to the training data composition: while KNNVC, FreeVC, and Vevo are primarily trained on English-centric corpora, Seed-VC is trained on the multilingual Emilia~\cite{he2024emilia} dataset spanning six languages, enabling more robust handling of multilingual inputs.
Although Emilia does not cover all 20 languages in MLED, this broader linguistic coverage allows Seed-VC to achieve the lowest error rate among style-aware models on our multilingual data.
Seed-VC also achieves the highest DNSMOS, indicating superior audio quality.
Based on these results, we adopt Seed-VC for constructing MLED, as it provides the best balance between style transfer, content preservation, and audio quality.

\begin{table}[t]
    \centering
    \caption{Per-language quality metrics of MLED. Audio quality is evaluated using DNSMOS~\cite{reddy2021dnsmos}. Error rate is measured by WER, except for languages marked with *, which use CER. Overall averages: WER 5.84\%, CER 4.84\%, DNSMOS 3.21.}
    \label{tab:per_language_quality}
    \resizebox{\columnwidth}{!}{%
    \begin{tabular}{lcc|lcc|lcc}
    \toprule
    \textbf{Language} & \textbf{Err.} & \textbf{DNSMOS} & \textbf{Language} & \textbf{Err.} & \textbf{DNSMOS} & \textbf{Language} & \textbf{Err.} & \textbf{DNSMOS} \\
    \midrule
    Catalan    & 5.33 & 3.20 & German     & 5.24 & 3.21 & Polish     & 5.82 & 3.22 \\
    Croatian   & 6.11 & 3.24 & Greek      & 5.87 & 3.18 & Portuguese & 6.23 & 3.22 \\
    Czech      & 6.34 & 3.23 & Hindi      & 7.02 & 3.19 & Russian    & 4.96 & 3.23 \\
    Dutch      & 6.09 & 3.20 & Italian    & 4.87 & 3.19 & Spanish    & 4.84 & 3.21 \\
    English    & 6.03 & 3.20 & Japanese*  & 4.82 & 3.17 & Turkish    & 6.02 & 3.18 \\
    French     & 5.67 & 3.18 & Mandarin*  & 4.93 & 3.21 & Ukrainian  & 5.99 & 3.24 \\
    \bottomrule
    \end{tabular}%
    }
\end{table}

\subsection{Audio Quality Filtering Details}
\label{sec:audio_quality_filtering_details}
Here we detail the two-stage filtering procedure summarized in the main text.
(1) Intelligibility check: We transcribe both the source and transformed audio using automatic speech recognition (ASR) models and compute the word error rate (WER) for alphabetic languages and the character error rate (CER) for logographic languages (Japanese and Mandarin).
We retain only samples with WER below 10\% or CER below 8\%.
(2) Perceptual quality check: We employ DNSMOS~\cite{reddy2021dnsmos}, a neural model that predicts the mean opinion score (MOS) a human listener would assign, and retain only samples with a predicted score above 3.0, following~\cite{he2024emilia}.
As reported in Table~\ref{tab:per_language_quality}, which covers the 18 languages produced by voice conversion, all retained languages satisfy the filtering criteria with consistently low error rates (4.82--7.02\%) and stable perceptual quality (DNSMOS 3.17--3.24, all above the Fair threshold), showing no language-specific degradation or bias toward the reference language.
For Arabic and Thai, the converted samples are of notably low quality, presumably because these languages are phonetically distant from the training coverage of the conversion model.
We therefore additionally collect real emotional speech from public sources such as YouTube and TikTok, including drama and interview clips, and report no conversion metrics for them. 
As an independent check of emotional validity, six public speech emotion recognition models achieve 23--41\% accuracy on MLED (28.6\% on average), well above chance. The two models trained on RAVDESS score lowest (22.9\% vs.\ 31.4\% for the other four), indicating that MLED does not simply copy its English references.

\subsection{Emotion-Guided Mesh Deformation Details}
\label{sec:emotion_guided_mesh_deformation_details}
\noindent\textbf{EmoVOCA Training.}
To enable multilingual mesh deformation, we retrain EmoVOCA~\cite{nocentini2025emovoca} with MultiTalk~\cite{sungbin24_interspeech} meshes.
The original EmoVOCA employs a double-encoder/shared-decoder (DE-SD) architecture, where the talking encoder $\mathcal{E}_{\mathrm{tlk}}$ is trained on VOCASET~\cite{cudeiro2019capture} and the emotional encoder $\mathcal{E}_{\mathrm{emo}}$ on Florence 4D~\cite{principi2023florence}.
Since VOCASET contains only English speech, we replace it with MultiTalk meshes for the talking encoder to support multilingual talking motion.
For the emotional encoder, we use Florence 4D meshes following the original setting.
We follow the original training procedure, including the SpiralNet-based architecture~\cite{bouritsas2019neural}, the weighted L2 loss, and the feature duplication strategy.
The model is trained for 100 epochs using the Adam optimizer with a learning rate of $10^{-4}$ and a batch size of 64.
The talking weight $\alpha$ is fixed at 2.0 for all emotions.

\begin{figure}[t]
    \centering
    \includegraphics[width=\columnwidth]{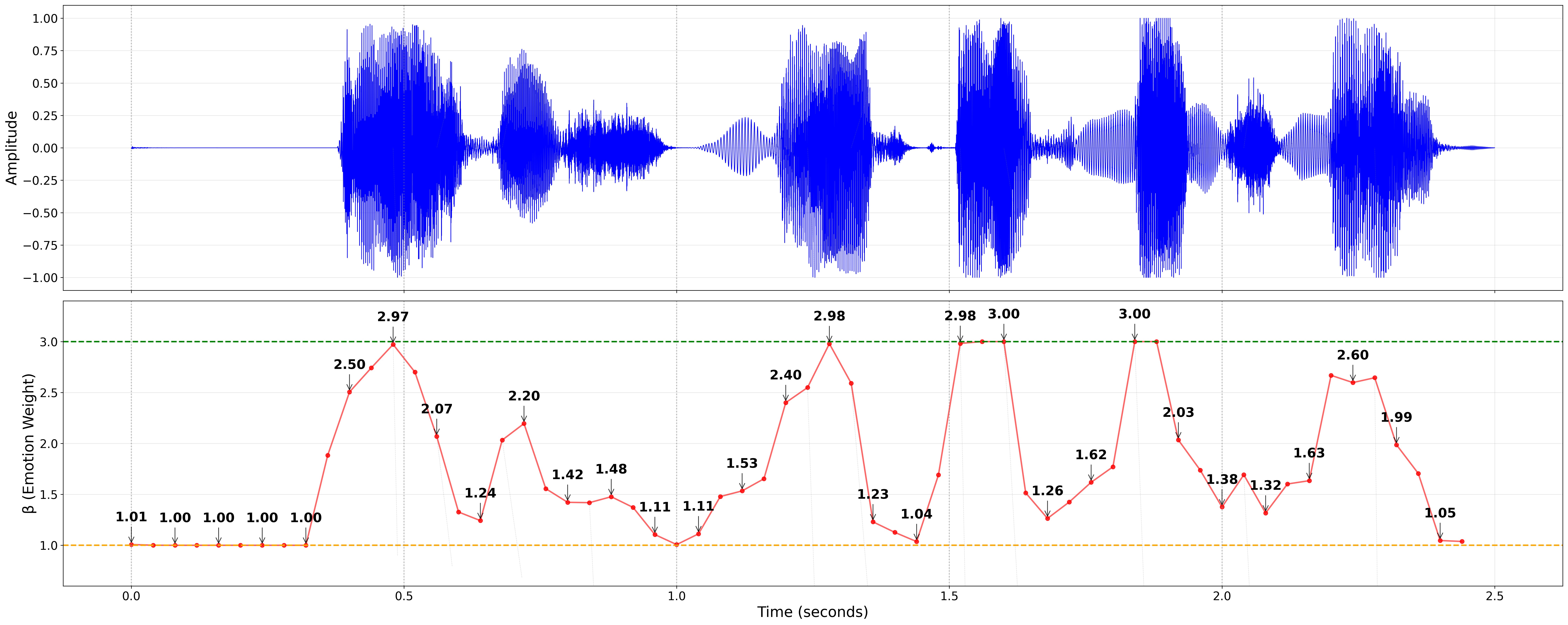}
    \caption{
    Visualization of dynamic emotion weighting on a sample utterance.
    (Top) Audio waveform showing amplitude variation over time.
    (Bottom) The per-frame dynamic weight \textcolor{red}{$\beta_t$}, with annotated values and dashed lines indicating $\beta_{\max}=3.0$ and $\beta_{\min}=1.0$.
    $\beta_t$ closely tracks the amplitude envelope, rising toward $\beta_{\max}$ during louder segments and falling toward $\beta_{\min}$ during silent or quiet intervals.
    }
    \label{fig:dynamic_weighting_vis}
\end{figure}

\begin{figure}[t]
    \centering
    \includegraphics[width=\columnwidth]{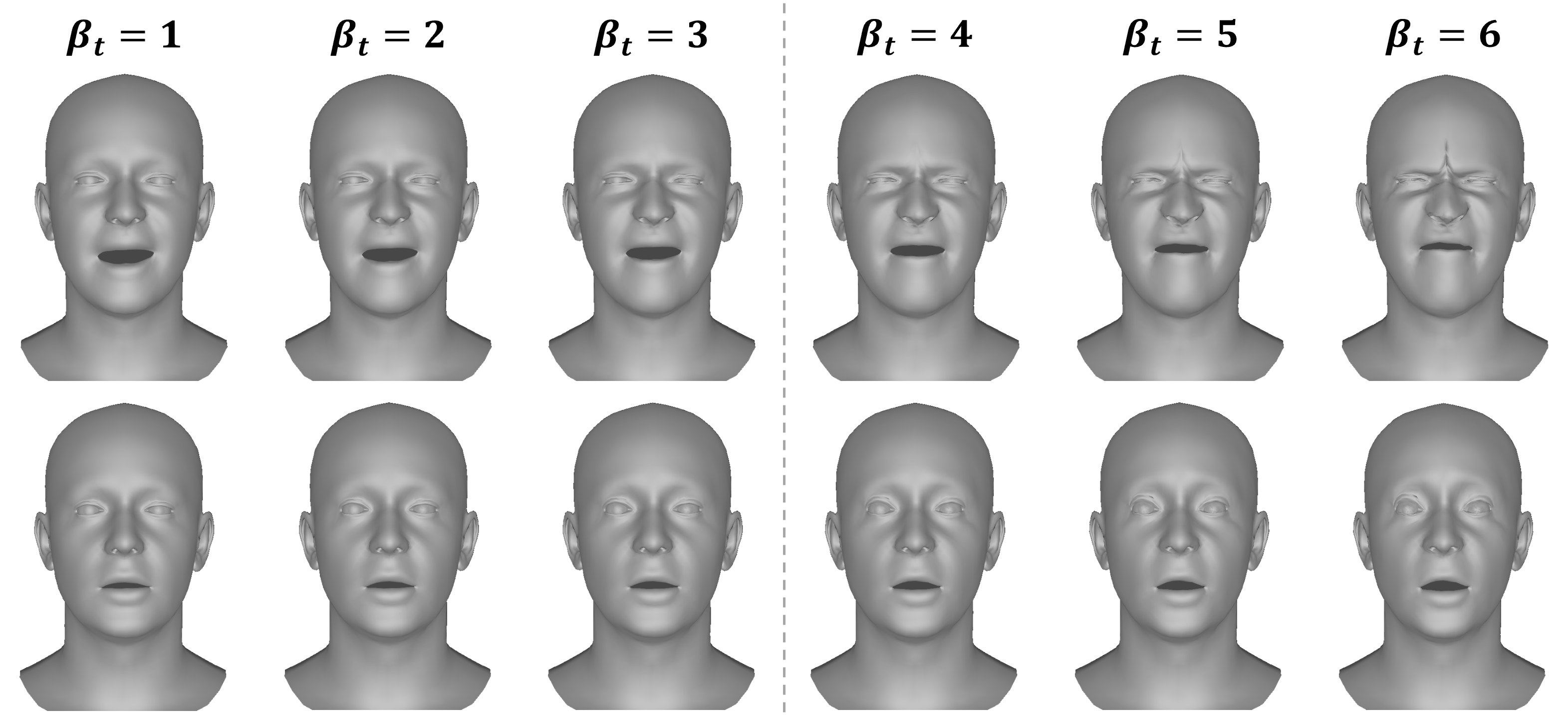}
    \caption{
    Effect of emotion weight $\beta$ on synthesized meshes.
    Each row shows a different emotion (Top: Angry, Bottom: Surprised) with $\beta$ values from 1 to 6.
    The dashed line separates our chosen range $\beta \in [1.0, 3.0]$ (left) from values beyond 3.0 (right).
    Within this range, meshes exhibit emotionally expressive yet natural-looking deformation, while values beyond 3.0 become increasingly exaggerated.
    }
    \label{fig:emotion_weight_range}
\end{figure}

\begin{figure*}[t] 
    \centering
    \begin{subfigure}[t]{0.255\textwidth}
        \centering
        \includegraphics[width=\textwidth]{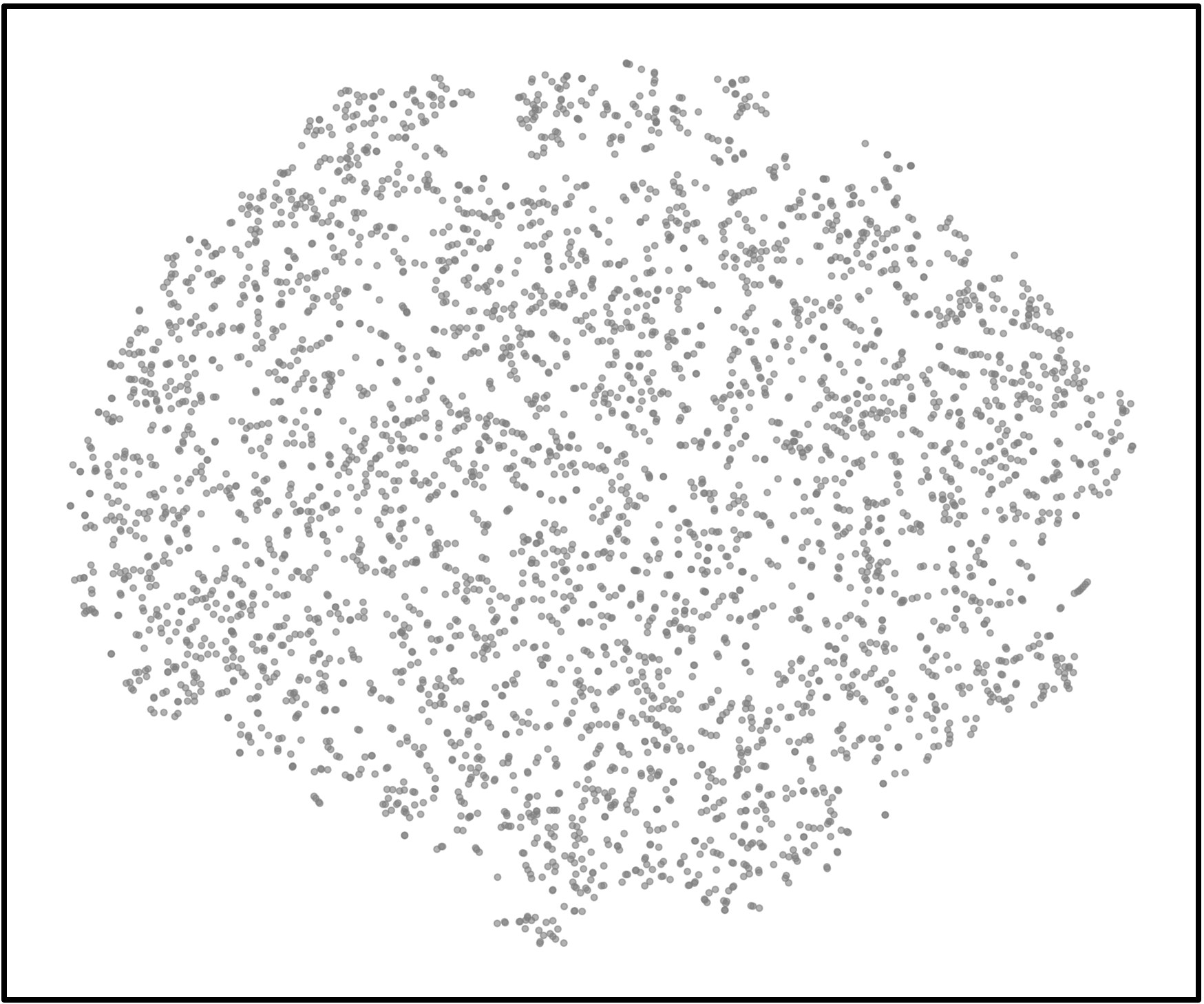}
        \caption{\footnotesize Original Mesh Feature}
        \label{fig:original_feature_vis}
    \end{subfigure}
    \hfill
    \begin{subfigure}[t]{0.255\textwidth}
        \centering
        \includegraphics[width=\textwidth]{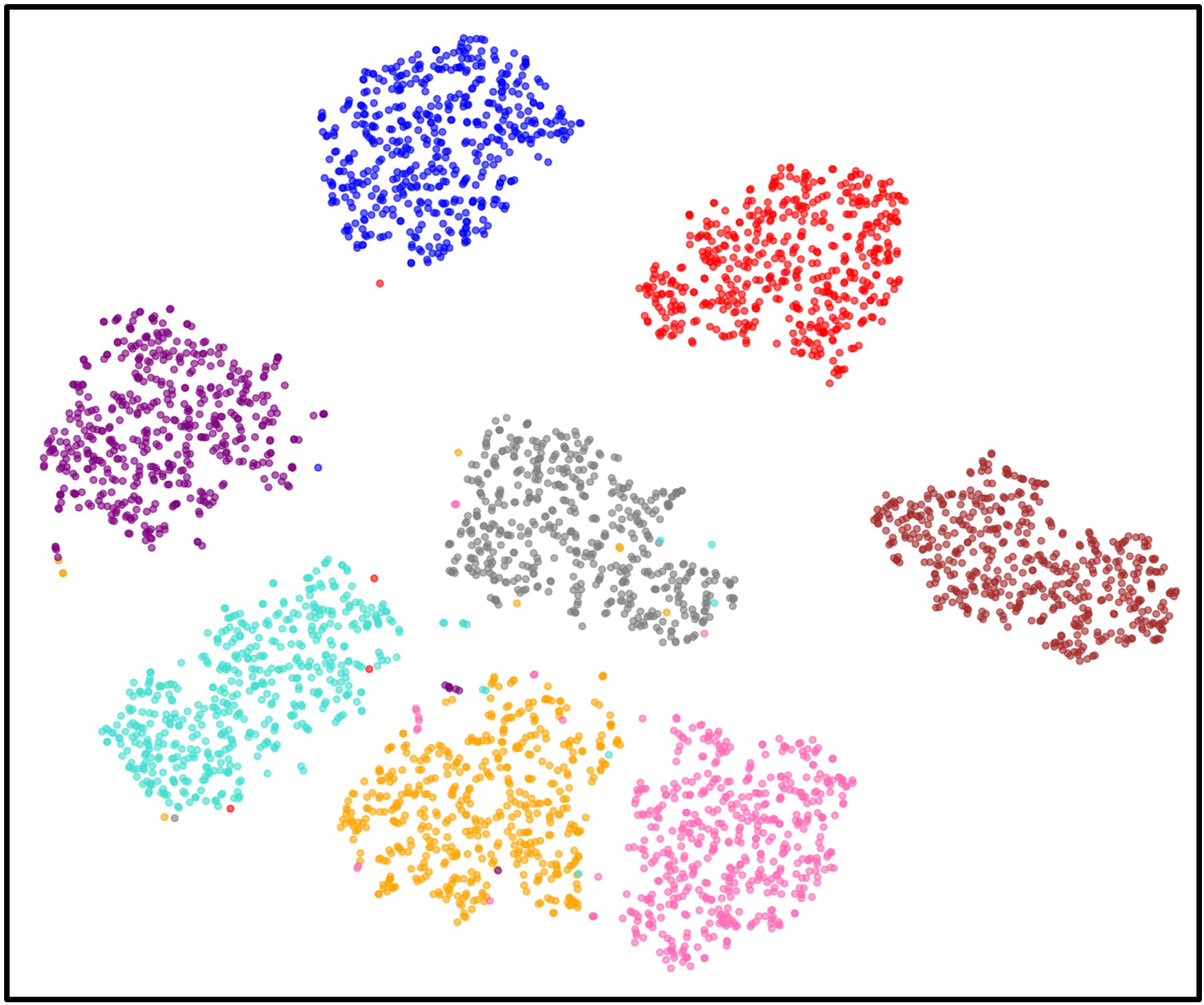}
        \caption{\footnotesize Synthesized Mesh Feature}
        \label{fig:emotional_feature_vis}
    \end{subfigure}
    \hfill
    \begin{subfigure}[t]{0.383\textwidth}
        \centering
        \includegraphics[width=\textwidth]{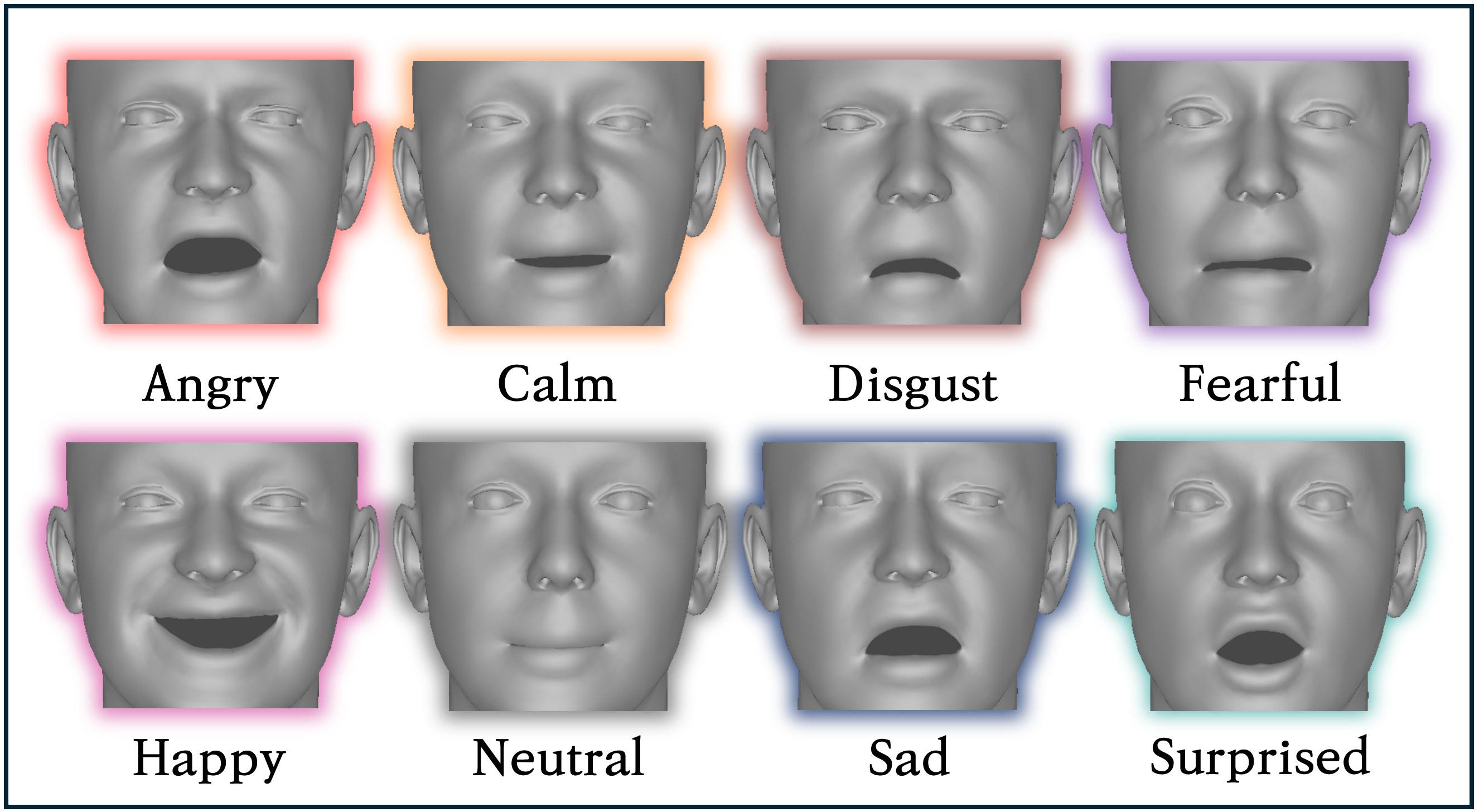}
        \caption{\footnotesize Synthesized Mesh Visualization}
        \label{fig:emotional_mesh_vis}
    \end{subfigure}
    \caption{
    Visualization of emotion-guided mesh deformation.
    (a) t-SNE of original neutral upper-face features.
    (b) t-SNE of synthesized upper-face features, where each emotion forms a clearly separated cluster.
    (c) Emotion-synthesized meshes across 8 categories (e.g., raised mouth corners for Happy, widened eyes for Surprised).
    }
    \label{fig:emotion_distinctiveness}
\end{figure*}

\begin{figure*}[t]
    \centering
    \begin{subfigure}[t]{0.32\textwidth}
        \centering
        \includegraphics[width=\textwidth]{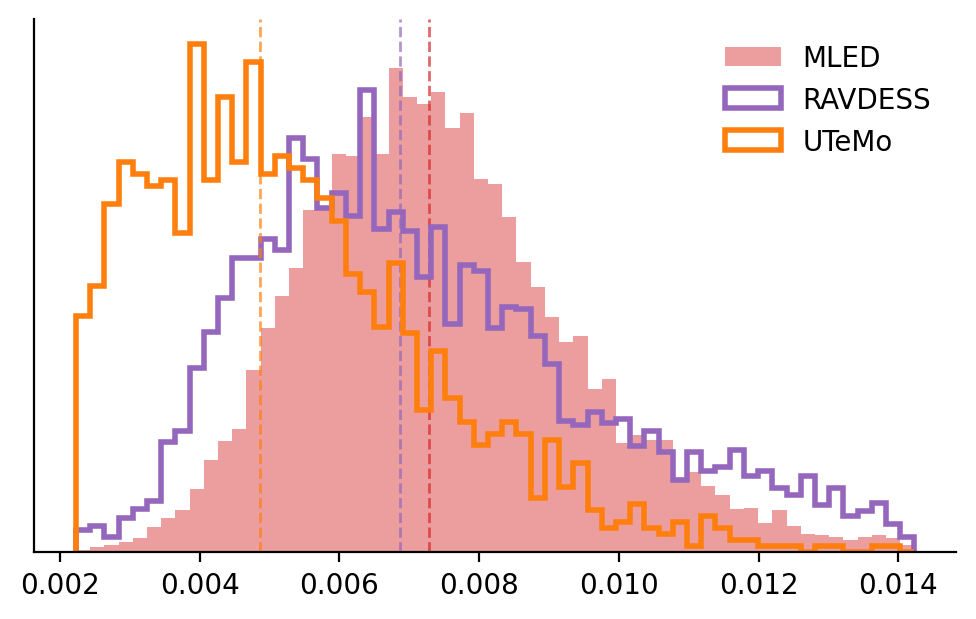}
        \caption{\footnotesize Mean velocity [units/s]}
        \label{fig:hist_velocity}
    \end{subfigure}
    \hfill
    \begin{subfigure}[t]{0.32\textwidth}
        \centering
        \includegraphics[width=\textwidth]{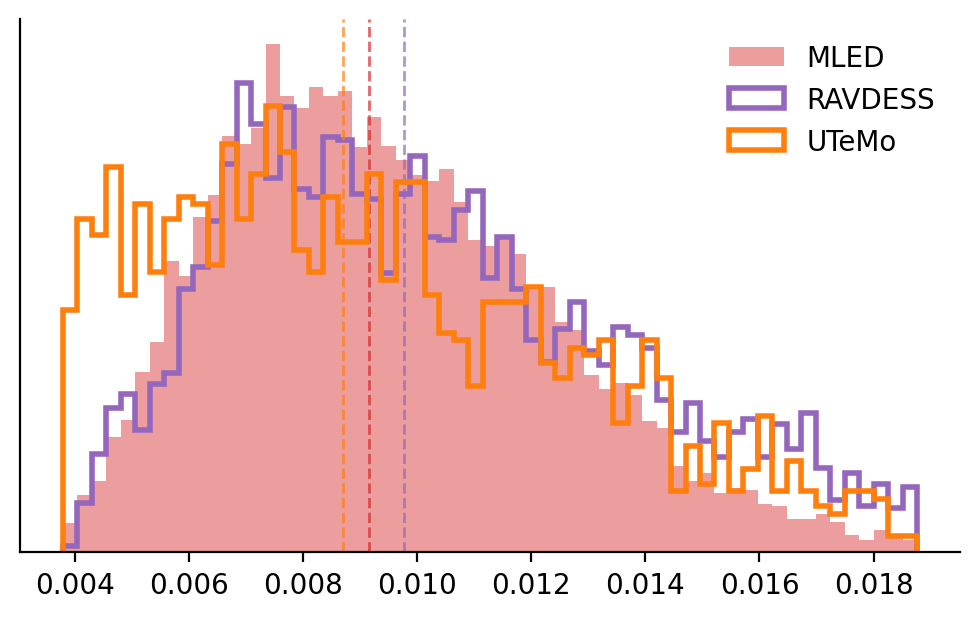}
        \caption{\footnotesize Lip displacement [units]}
        \label{fig:hist_lip}
    \end{subfigure}
    \hfill
    \begin{subfigure}[t]{0.32\textwidth}
        \centering
        \includegraphics[width=\textwidth]{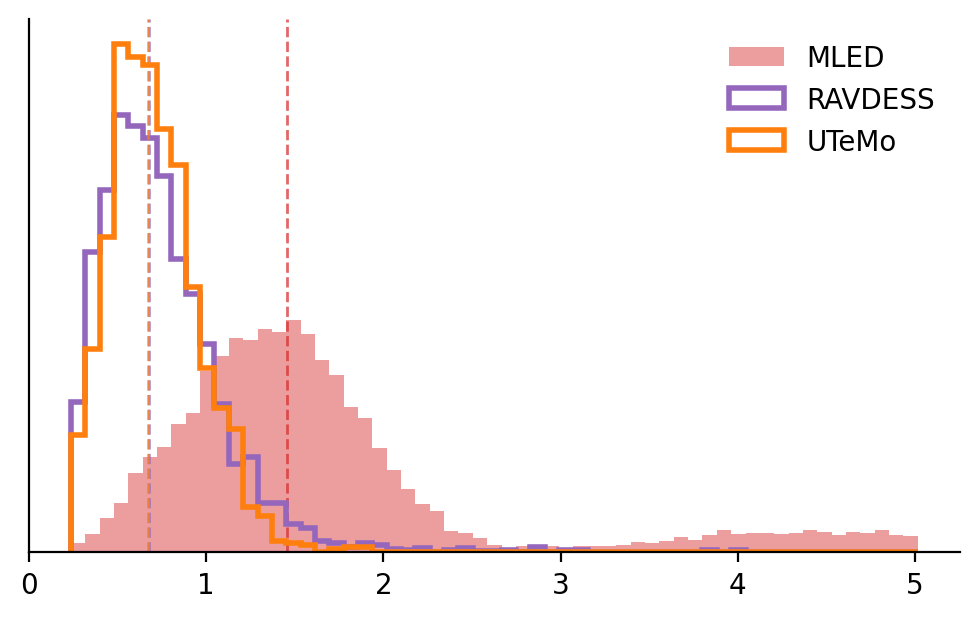}
        \caption{\footnotesize Upper-face dynamics [units$^2$]}
        \label{fig:hist_upper}
    \end{subfigure}
    \caption{
    Per-sequence distributions of motion statistics for MLED (red, filled), RAVDESS (purple), and UTeMo (orange).
    Vertical dashed lines mark the median of each dataset.
    (a) Mean velocity: MLED closely overlaps with RAVDESS.
    (b) Lip displacement: MLED lies between the two references.
    (c) Upper-face dynamics: MLED exhibits more dynamic upper-face motion, making its emotional expressions more explicit than the real datasets.
    }
    \label{fig:motion_hist}
\end{figure*}

\noindent\textbf{Dynamic Emotion Weighting.}
The speech amplitude used to compute $\beta_t$ is the root mean square (RMS) of audio samples within each frame, normalized to $[0, 1]$.
To prevent abrupt weight transitions between adjacent frames, we apply temporal smoothing to $\beta_t$ using a moving average filter with a window size of 3.
Figure~\ref{fig:dynamic_weighting_vis} visualizes how $\beta_t$ tracks the amplitude envelope on a sample utterance, producing natural upper-face dynamics that align with speech energy.
To validate the range $\beta \in [1.0, 3.0]$ chosen in the main text, we visualize synthesized meshes for Angry and Surprised with $\beta$ values ranging from 1 to 6 in Figure~\ref{fig:emotion_weight_range}.
Meshes within $[1.0, 3.0]$ appear emotionally expressive yet natural, while values beyond 3.0 introduce increasingly exaggerated deformation around the eyebrows, nose, and mouth.

\noindent\textbf{Verification of Speech--Motion Coupling.}
To verify that the dynamic weighting establishes instance-level coupling between speech and motion (reported as $r=0.610$ in the main text), we compare the dynamic $\beta_t$ against a fixed-weight counterpart that uses the mean of $\beta_t$ within each sequence, i.e., a control with the same average intensity but no temporal modulation.
For each sequence, we compute the Pearson correlation between the frame-wise amplitude-derived control and the resulting upper-face motion magnitude, and report the macro average over all sequences.
The dynamic weighting yields a strong correlation ($r=0.610$), whereas the fixed-weight counterpart shows almost none ($r=-0.009$), confirming that the emotional intensity is aligned with speech dynamics at the frame level rather than only at the label level.
The same coupling holds in real data: on ground-truth meshes, the Pearson correlation between per-frame RMS and upper-face displacement is 0.15 on RAVDESS and 0.29 on UTeMo, and vanishes when the frames are shuffled.

\subsection{Synthesized Mesh Quality Assessment}
\label{sec:synthesized_mesh_quality_assessment}
To verify the suitability of the synthesized meshes as training data, we assess them from three complementary perspectives: emotion distinctiveness, lip synchronization preservation, and motion statistics compared with real emotional datasets.

\noindent\textbf{Emotion Distinctiveness.}
We extract vertices from the upper-face region (e.g., eyes and forehead) of both the original and emotion-synthesized meshes, and apply PCA followed by t-SNE for visualization.
As shown in Figure~\ref{fig:emotion_distinctiveness}(a), the original neutral meshes exhibit no clear structure in the feature space, as the source meshes from MultiTalk~\cite{sungbin24_interspeech} capture diverse in-the-wild expressions without explicit emotion categories.
In contrast, Figure~\ref{fig:emotion_distinctiveness}(b) shows that the emotion-synthesized meshes form well-separated clusters corresponding to each emotion category, and Figure~\ref{fig:emotion_distinctiveness}(c) illustrates example synthesized meshes for each of the 8 emotions with visually distinguishable expressions (e.g., raised mouth corners for Happy, widened eyes for Surprised).
Together, these results indicate that our deformation pipeline injects distinguishable emotional characteristics into the upper face while preserving the talking motion.

\noindent\textbf{Lip Synchronization Preservation.}
The synthesized meshes preserve lip synchronization: as reported in the main text, their rendered LSE-D is statistically indistinguishable from that of the original neutral meshes (11.573 vs.\ 11.577; paired t-test $p=0.608$), confirming that emotion-guided deformation does not disturb articulation.

\begin{table*}[t]
\centering
\caption{
Full ablation on RAVDESS \& UTeMo, removing each architectural and supervision component.
\textbf{Bold}: best, \underline{underline}: second best.
}
\label{tab:full_ablation_real}
\small
\setlength{\tabcolsep}{12pt}
\renewcommand{\arraystretch}{1.1}
\begin{tabular}{l|ccc|ccc}
\toprule
\multirow{3}{*}{Variant} & \multicolumn{3}{c|}{RAVDESS} & \multicolumn{3}{c}{UTeMo} \\
& LVE$\downarrow$ & EVE$\downarrow$ & FDD$\downarrow$ & LVE$\downarrow$ & EVE$\downarrow$ & FDD$\downarrow$ \\
& $\times 10^{-5}$ & $\times 10^{-6}$ & $\times 10^{-7}$ & $\times 10^{-5}$ & $\times 10^{-6}$ & $\times 10^{-7}$ \\
\midrule
\multicolumn{7}{l}{\textit{Architecture}} \\
w/o articulation pathway    & 8.6155 & 9.2846 & \underline{1.5771} & 9.3931 & 9.2928 & \textbf{0.2888} \\
w/o emotion pathway         & 4.0471 & 3.1521 & 2.1024 & 2.8487 & 2.2914 & 1.4371 \\
w/o emotion token           & 4.0890 & 7.4703 & 1.7987 & 3.5104 & 2.4268 & 1.7135 \\
w/o amplitude gate          & 3.9092 & 3.0126 & 1.9866 & 2.7651 & 2.3360 & 1.2585 \\
w/o emotion2vec fine-tuning & 3.8398 & \underline{2.9934} & 2.2229 & 2.7752 & 2.3575 & 1.2666 \\
\midrule
\multicolumn{7}{l}{\textit{Supervision}} \\
w/o $\mathcal{L}_{align}$   & 3.7658 & 3.3809 & 1.8039 & 2.7485 & 2.3166 & 1.3688 \\
w/o $\mathcal{L}_{lat}$     & \textbf{3.7427} & 3.3541 & 1.6825 & 2.7483 & 2.3328 & \underline{0.8630} \\
w/o $\mathcal{L}_{lip}$     & 3.8429 & 3.4806 & 2.2348 & 2.8030 & 2.4388 & 1.0785 \\
w/o $\mathcal{L}_{emo}$     & 3.8769 & 3.1457 & 1.9430 & \underline{2.6652} & \underline{2.2249} & 1.2158 \\
w/o $\mathcal{L}_{vel}$     & 4.1666 & 3.1047 & 1.6491 & 2.9179 & 2.4367 & 1.1726 \\
\midrule
\textbf{Full model}         & \underline{3.7479} & \textbf{2.9547} & \textbf{1.5388} & \textbf{2.6629} & \textbf{2.2220} & 1.1145 \\
\bottomrule
\end{tabular}
\end{table*}

\noindent\textbf{Motion Statistics Comparison with Real Datasets.}
Since MLED is a synthesized dataset, we further compare its motion statistics against real emotional datasets of the same speech-plus-emotion nature, RAVDESS~\cite{livingstone2018ryerson} and UTeMo~\cite{cruzbarbosa2024utemo}, both fitted to the FLAME topology (5{,}023 vertices) at 25\,fps with the same neutral template as MLED.
Because RAVDESS and UTeMo contain considerable silent portions that would otherwise dilute the statistics, we exclude these silent frames from all datasets before computing the statistics.

\noindent\textit{Per-sequence statistics.}
For each sequence, we compute three scalar statistics:
(1) \textit{mean velocity} [units/s]: the mean inter-frame displacement norm over all vertices, multiplied by fps;
(2) \textit{mean lip displacement} [units]: the mean displacement norm of the 250 lip vertices relative to the neutral template;
(3) \textit{upper-face dynamics} [units$^2$]: following the FDD formulation, the temporal standard deviation of the squared displacement norm (relative to the neutral template) at each of the 827 upper-face vertices, averaged over vertices.
The lip and upper-face vertex sets are identical to those used by the LVE and FDD metrics, respectively.

\noindent\textit{Results.}
Figure~\ref{fig:motion_hist} shows the per-sequence distributions of the three statistics.
The mean velocity of MLED (0.0073) closely matches RAVDESS (0.0069), with UTeMo slightly lower (0.0049), and the median lip displacement of MLED (0.0092) lies between those of RAVDESS (0.0098) and UTeMo (0.0087), indicating that the synthesized motion is neither exaggerated nor distorted.
The upper-face dynamics of MLED ($1.46\times10^{-6}$) are markedly higher than those of the references ($6.77\times10^{-7}$ and $6.74\times10^{-7}$), indicating that MLED provides richer upper-face motion than the real datasets, which is a desirable property for training emotional models that require expressive upper-face supervision.
Beyond the marginals, the per-emotion lip-displacement profiles of MLED strongly correlate with both references (Pearson $r=0.878$ with RAVDESS and $r=0.911$ with UTeMo); for example, happy exhibits the largest lip displacement in all three datasets, while neutral remains among the lowest, indicating that MLED reproduces not only the overall magnitude but also the emotion-dependent structure of real motion.

\section{Additional Experiments}
\label{sec:additional_experiments}

\subsection{Full Ablation on Real Benchmarks}
\label{sec:full_ablation_real}
Table~\ref{tab:full_ablation_real} repeats the complete ablation of the main text on RAVDESS and UTeMo, verifying that the disentangled design is not an artifact of the synthetic construction of MLED.
The language token is omitted since each benchmark contains a single language.

\noindent\textbf{Architecture.}
Removing the articulation pathway causes the most severe degradation on both benchmarks (LVE $3.75 \rightarrow 8.62$ on RAVDESS, $2.66 \rightarrow 9.39$ on UTeMo); a dedicated articulation pathway is essential for accurate lip motion on real emotional speech.
Removing the emotion pathway or the emotion token degrades expressiveness on both benchmarks.
The amplitude gate remains effective on real data, worsening FDD without it ($1.54 \rightarrow 1.99$ and $1.11 \rightarrow 1.26$), confirming that the speech--motion coupling it exploits is a property of natural emotional speech rather than of our data construction.

\begin{table}[t]
\centering
\caption{
Comparison with strengthened baselines augmented with a multilingual encoder or language/emotion conditioning.
\textbf{Bold}: best.
}
\label{tab:strengthened_baselines}
\scriptsize
\setlength{\tabcolsep}{7pt}
\renewcommand{\arraystretch}{0.9}
\begin{tabular}{l|ccc}
\toprule
\multirow{2}{*}{Variant} & LVE$\downarrow$ & EVE$\downarrow$ & FDD$\downarrow$ \\
& $\times 10^{-4}$ & $\times 10^{-5}$ & $\times 10^{-6}$ \\
\midrule
DEEPTalk + multilingual encoder           & 2.1740  & 2.7441  & 1.3146  \\
ProbTalk3D + multilingual encoder         & 1.6754  & 2.0991  & 1.4789  \\
MultiTalk (original lang.\ condition)  & 2.8109  & 3.8976  & 7.1548  \\
MultiTalk (lang.\ + emo.\ condition)   & 11.1678 & 28.4950 & 43.0062 \\
\midrule
\textbf{Ours}                             & \textbf{1.4342} & \textbf{0.7787} & \textbf{0.5456} \\
\bottomrule
\end{tabular}
\end{table}

\noindent\textbf{Supervision.}
The supervision losses behave consistently with the routing analysis of the main text: removing the phoneme alignment losses leaves LVE nearly intact, as $\mathcal{L}_{rec}$ anchors the average lip accuracy, while the articulatory residuals absorbed by the emotion offset instead degrade EVE on both benchmarks (without $\mathcal{L}_{lat}$: $2.95 \rightarrow 3.35$ and $2.22 \rightarrow 2.33$).
Removing $\mathcal{L}_{emo}$ barely changes the vertex-based metrics, as its contribution lies in structuring the emotion offset space rather than reducing geometric error.
Regarding FDD, the low value of the w/o articulation variant on UTeMo reflects collapsed, nearly static motion rather than better dynamics, as its degraded LVE and EVE indicate.
Overall, the full model is the only configuration that remains at or near the best on every metric on both benchmarks.

\subsection{Strengthened Baselines}
\label{sec:strengthened_baselines}
A natural question is whether the multilingual--emotional setting can be handled by simply augmenting existing models: attaching a multilingual encoder to an emotional model, or adding emotion conditioning to a multilingual model.
We evaluate both directions on MLED, with configurations detailed in Appendix~\ref{sec:strengthened_baseline_details}.
As shown in Table~\ref{tab:strengthened_baselines}, all strengthened variants underperform our model by large margins.
Adding a multilingual encoder improves cross-lingual coverage but leaves emotional motion unsupervised.
Conditioning MultiTalk on both language and emotion labels fails catastrophically (LVE $11.17$), likely due to its vector-quantized prior over vertex motion: when the conditioning signal shifts the decoder features by less than the codebook spacing, quantization snaps them to the same discrete code, silently discarding the condition rather than attenuating it gradually, and the error accumulates through autoregressive generation.
These results show that neither augmentation provides what the setting requires: articulation must remain explicitly supervised across languages while emotion is modeled as a separate, conditioned component, which is precisely the division of labor that our disentangled design provides.
We also retrain EmoTalk~\cite{peng2023emotalk} and EMOTE~\cite{danvevcek2023emotional} on MLED and build a single-decoder baseline with the same encoders, conditioning, and losses as ours (LVE/EVE/FDD of 1.44/0.99/1.29, 1.69/2.74/0.82, and 1.47/0.90/1.09, respectively, vs.\ 1.43/0.78/0.55 for ours); all three underperform our model, indicating that the gain comes from the dual-pathway design rather than the pretrained encoders.

\begin{table}[t]
\centering
\caption{
Lip encoder input ablation. Our design encodes the lip region of the articulation mesh $\hat{A}_{1:T}$ in absolute coordinates.
\textbf{Bold}: best.
}
\label{tab:lip_input_ablation}
\scriptsize
\setlength{\tabcolsep}{7pt}
\renewcommand{\arraystretch}{0.9}
\begin{tabular}{l|ccc}
\toprule
\multirow{2}{*}{Lip Encoder Input} & LVE$\downarrow$ & EVE$\downarrow$ & FDD$\downarrow$ \\
& $\times 10^{-4}$ & $\times 10^{-5}$ & $\times 10^{-6}$ \\
\midrule
Final mesh $\hat{M}$, lip region             & 1.4990 & 0.8703 & 0.7279 \\
Articulation mesh $\hat{A}$, full face       & 1.4684 & 1.0654 & 0.7611 \\
Articulation offset $A^{o}$, lip region      & \textbf{1.4322} & 1.0505 & 0.5888 \\
\midrule
\textbf{Articulation mesh $\hat{A}$, lip region (Ours)} & 1.4342 & \textbf{0.7787} & \textbf{0.5456} \\
\bottomrule
\end{tabular}
\end{table}

\begin{table}[t]
\centering
\caption{
Comparison of weight generation strategies for $\mathcal{L}_{lip}$.
\textbf{Bold}: best.
}
\label{tab:weight_strategy_ablation}
\scriptsize
\setlength{\tabcolsep}{13pt}
\renewcommand{\arraystretch}{0.9}
\begin{tabular}{l|ccc}
\toprule
\multirow{2}{*}{Weight Strategy} & LVE$\downarrow$ & EVE$\downarrow$ & FDD$\downarrow$ \\
& $\times 10^{-4}$ & $\times 10^{-5}$ & $\times 10^{-6}$ \\
\midrule
Learnable MLP            & 1.4511 & 0.8802 & 0.7628 \\
Learnable Transformer    & 1.4431 & 0.8281 & 0.9182 \\
\midrule
\textbf{Gaussian (Ours)} & \textbf{1.4342} & \textbf{0.7787} & \textbf{0.5456} \\
\bottomrule
\end{tabular}
\end{table}

\subsection{PAS Ablations}
\label{sec:pas_ablations}
\noindent\textbf{Lip Encoder Input.}
Our lip encoder takes the lip region of the articulation mesh $\hat{A}_{1:T}$ in absolute coordinates.
Table~\ref{tab:lip_input_ablation} compares this design against three alternatives: the final mesh $\hat{M}$ with the lip region, the articulation mesh with the full face, and the articulation offset $A^{o}$ with the lip region.
Encoding the final mesh degrades all metrics, since the emotion offset entangled in $\hat{M}$ contaminates the phoneme alignment target.
Providing the full face instead of the lip region sharply degrades EVE ($0.78 \rightarrow 1.07$), indicating that the encoder is distracted by facial variations uncorrelated with articulation.
The offset input attains a marginally better LVE but degrades EVE ($1.05$), reflecting the vertex-accuracy trade-off observed in the main text; our design achieves the best EVE and FDD with a nearly identical LVE.

\noindent\textbf{Weight Generation for $\mathcal{L}_{lip}$.}
The Gaussian weights of $\mathcal{L}_{lip}$ are precomputed offline from the frozen phoneme encoder predictions, requiring no trainable parameters, with the weight peaking at each detected closure or opening and decaying smoothly over neighboring frames.
Table~\ref{tab:weight_strategy_ablation} compares them against two learnable alternatives, an MLP and a Transformer encoder, both receiving the same information used to construct the Gaussian weights, so the comparison isolates the effect of an explicit prior versus learned weighting.
The Gaussian weights achieve the best performance on all metrics.
During training, the predicted weights of both learnable modules collapse toward zero on most frames: since the weights only scale the loss rather than contribute to mesh prediction, suppressing them is an easy shortcut to reduce $\mathcal{L}_{lip}$, whereas the fixed Gaussian weights keep the supervision active exactly at articulation-critical moments.

\begin{table}[t]
\centering
\caption{
Label-swap analysis. Providing incorrect emotion or language labels degrades all metrics, confirming that both conditioning signals are used by the model.
\textbf{Bold}: best.
}
\label{tab:label_swap}
\scriptsize
\setlength{\tabcolsep}{13pt}
\renewcommand{\arraystretch}{0.9}
\begin{tabular}{l|ccc}
\toprule
\multirow{2}{*}{Variant} & LVE$\downarrow$ & EVE$\downarrow$ & FDD$\downarrow$ \\
& $\times 10^{-4}$ & $\times 10^{-5}$ & $\times 10^{-6}$ \\
\midrule
Wrong emotion label           & 1.8998 & 4.0826 & 1.0857 \\
Wrong language label          & 1.6373 & 0.9851 & 0.5622 \\
\midrule
\textbf{Ours (correct labels)} & \textbf{1.4342} & \textbf{0.7787} & \textbf{0.5456} \\
\bottomrule
\end{tabular}
\end{table}

\subsection{Label-Swap Analysis}
\label{sec:label_swap_analysis}
To verify that the model actually uses both conditioning signals rather than ignoring them, we evaluate the trained model with deliberately incorrect labels at inference time: for each test sample, we run inference with every incorrect label (all 7 wrong emotions or all 19 wrong languages) and report the average over these swapped conditions.
As shown in Table~\ref{tab:label_swap}, swapping either label degrades all metrics, confirming that both signals actively shape the generated motion.
The two swaps fail in different ways: a wrong emotion label sharply degrades EVE ($0.78 \rightarrow 4.08$) and also worsens LVE ($1.90$), since emotional expressions themselves deform the mouth region, such as raised lip corners for happy or pressed lips for angry, so an incorrect emotion offset displaces the lip vertices as well; a wrong language label instead perturbs the articulation pathway with a much milder impact on EVE ($0.99$), as the emotion offset remains conditioned correctly.
This asymmetry follows from the structure of the two pathways: the emotion offset spans the entire face including the mouth, whereas articulation is concentrated on the lip region, so swapping the emotion label propagates more broadly than swapping the language label.
Moreover, feeding the same audio with all 8 emotion labels yields a bit-identical articulation offset; only the emotion pathway changes the mesh.

\begin{figure}[t]
    \centering
    \includegraphics[width=\columnwidth]{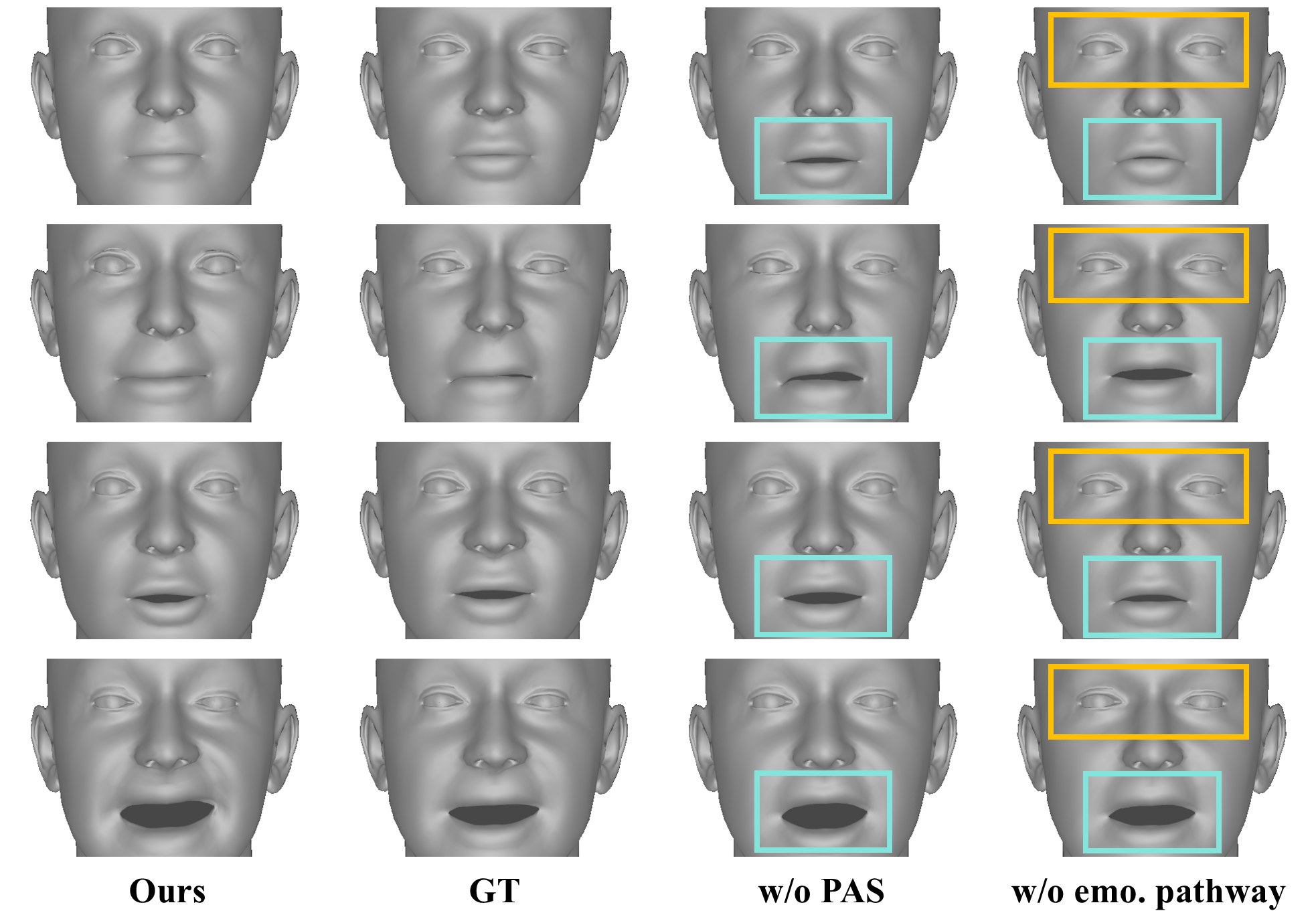}
    \caption{
    Effect of disentanglement on articulation.
    Ours preserves lip configurations close to the ground truth, whereas the ablated variants fail to maintain accurate articulation (blue) and emotional expression (orange).
    }
    \label{fig:disentanglement_articulation}
\end{figure}

\begin{figure}[t]
    \centering
    \includegraphics[width=\columnwidth]{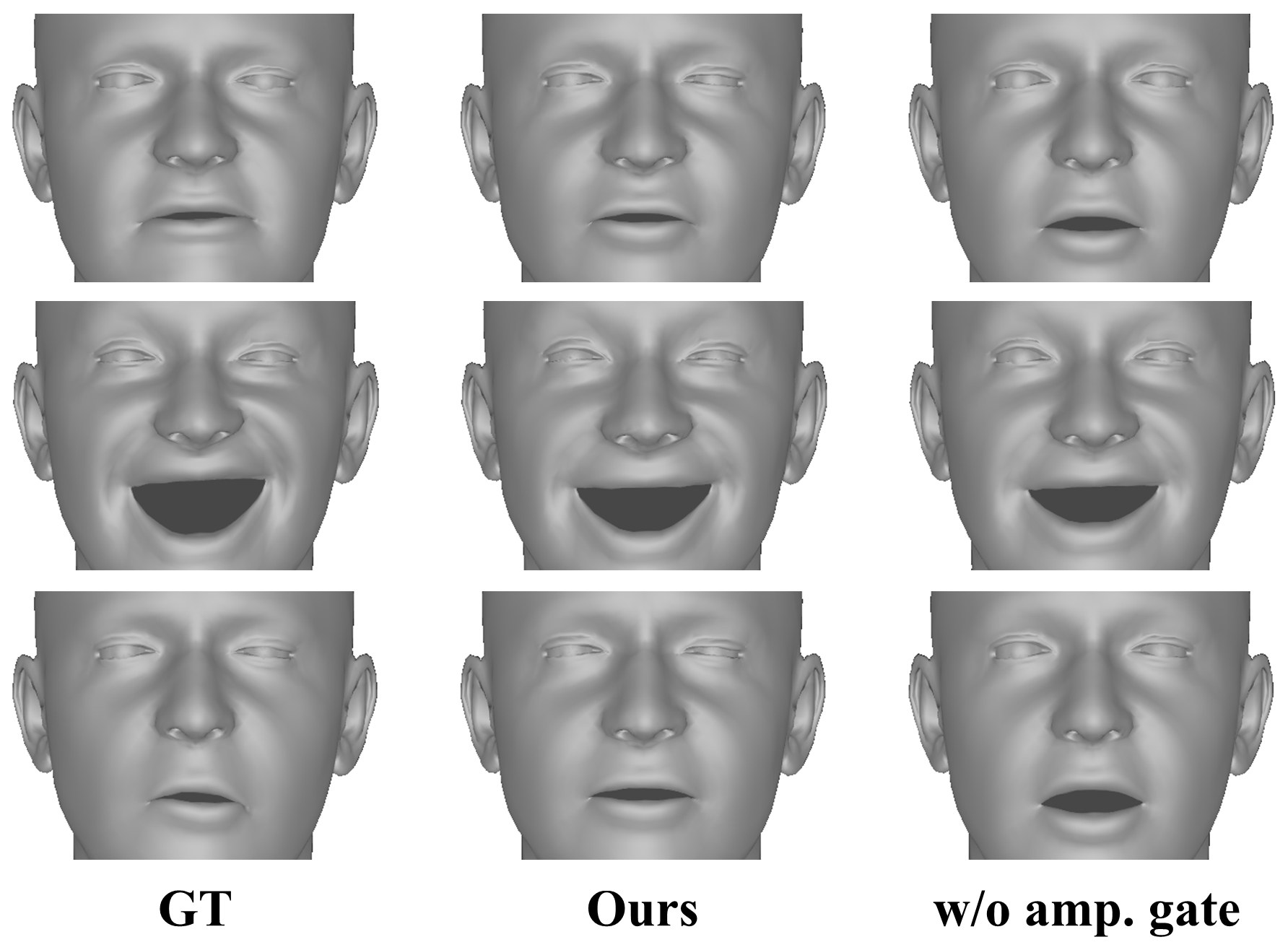}
    \caption{
    Effect of the amplitude gate.
    Ours stays closer to the ground truth than w/o amp. gate, especially in upper-face expression under stronger emotions.
    }
    \label{fig:gate_comparison}
\end{figure}

\subsection{Effect of Disentanglement on Articulation}
\label{sec:disentanglement_articulation}
Figure~\ref{fig:disentanglement_articulation} visualizes how removing the disentangling components alters the generated motion, comparing the ground truth, our full model, the model without the phoneme alignment losses (w/o PAS), and the model without the emotion pathway (w/o emo.\ pathway) at phonetically decisive moments.
Our full model produces lip shapes nearly identical to the ground truth at both closures and openings.
Without PAS, the articulation is no longer explicitly supervised, and the lips fail to reach correct configurations, remaining open where the ground truth closes and deviating in the degree of opening.
Without the emotion pathway, a single pathway must absorb both articulation and emotion, so lip articulation is contaminated in the same way, and the upper-face expression is additionally distorted.
These results visually confirm the role of each component: PAS anchors articulation to phonetic content, while the separate emotion pathway keeps emotional deformation from interfering with it.

\subsection{Amplitude Gate Visualization}
\label{sec:gate_visualization}
To visualize the effect of the amplitude gate, Figure~\ref{fig:gate_comparison} compares the ground truth, our full model, and the model without the amplitude gate across several emotions.
Since the gate modulates the intensity of emotional expression from speech energy, our full model reproduces the ground truth more faithfully in both the upper face, such as brow and eye-corner deformation, and the mouth, such as the degree of opening.
This gap becomes more pronounced under stronger emotions, where the expression is more intense.
Removing the gate noticeably weakens this activation, producing flatter and less expressive motion overall.
The visual difference is consistent with the FDD degradation observed in the ablation, confirming that the amplitude gate governs the temporal intensity of emotional motion rather than merely reproducing a synthesized rule.

\subsection{Linear Probes on Pathway Outputs}
\label{sec:linear_probes}
To quantify information leakage between the pathways, we train linear probes on their outputs.
Emotion is predicted from the articulation pathway at 14.1\% (chance 12.5\%), rising to 40.1\% for the model without the emotion pathway, indicating that the emotion pathway absorbs emotional information that would otherwise leak into articulation.
Phonemes are predicted at 47.5\% from the articulation pathway but only 16.0\% from the emotion pathway, and language is predicted from the emotion pathway at 15.2\%.

\subsection{Additional Generalization Results}
\label{sec:generalization}
\noindent\textbf{Zero-shot transfer.}
Models trained only on MLED are evaluated without fine-tuning on RAVDESS and UTeMo, where ours ranks first in LVE.
On EmotionTalk~\cite{sun2026emotiontalk}, whose FLAME-fitted Mandarin recordings are unseen during training, ours achieves an LVE of 1.29 against 1.53 for the best baseline.

\noindent\textbf{Per-language results.}
On MLED, ours ranks first in LVE on 16 of the 20 languages and second on 2.

\noindent\textbf{Perceptual metrics.}
With the perception-based metrics MTM and PLRS~\cite{chae2025perceptually}, ours is best in MTM on RAVDESS and UTeMo (42 and 63\,ms vs.\ 43 and 74\,ms for the best baseline) and in PLRS on RAVDESS (0.31 vs.\ 0.30).

\section{Model and Training Details}
\label{sec:model_and_training_details}

\subsection{Architecture}
\label{sec:architecture_details}
AEDA consists of two parallel pathways that share the same decoder configuration, with a model dimension of $512$ throughout.
On the articulation pathway, a phoneme-level XLSR-53 (\texttt{wav2vec2-xlsr-53-espeak-cv-ft}) produces frame-wise audio features that are projected to the model dimension and combined with a language embedding, obtained by embedding a $20$-way language one-hot to the model dimension, then decoded by a single-layer transformer decoder ($4$ heads, feed-forward dimension $1024$).
This phoneme model is fine-tuned on multilingual CommonVoice with IPA targets, so its supervision is not English-specific.
On the emotion pathway, emotion2vec produces $768$-dimensional features that are projected to the model dimension and added to an emotion token, obtained by embedding an $8$-way emotion one-hot to the model dimension, broadcast over time, followed by a transformer decoder of the same configuration.
The emotion2vec encoder is fine-tuned in advance with an emotion classification objective and kept frozen during the main training.
Each pathway maps the decoded features to per-vertex offsets over $V=5023$ FLAME vertices through a linear head.
Both the articulation encoder and the phoneme-alignment encoder are initialized from the same phoneme-level XLSR-53: the articulation pathway uses only the backbone (no CTC head, with the feature extractor frozen and the encoder fine-tuned), while the phoneme-alignment branch keeps the full CTC model frozen as a fixed target.
The lip encoder shared by the phoneme alignment losses is a separate standard transformer ($d_{\text{model}}=1024$); its output is aligned with the frozen phoneme features for $\mathcal{L}_{lat}$ and passed through an IPA CTC head for $\mathcal{L}_{align}$.
For EDS, the emotion offset is pooled and projected by a $128$-dimensional projection head, and supervised contrastive learning is applied with a momentum encoder (momentum $0.999$), a memory queue of size $512$, and temperature $\tau=0.07$.

\subsection{Training}
\label{sec:training_details}
All models are implemented in PyTorch 1.12.1 (CUDA 11.3, cuDNN 8.3, Python 3.8) on Ubuntu 22.04, and trained on a single NVIDIA RTX 3090 GPU (24GB) with the Adam optimizer at a fixed learning rate of $10^{-4}$ without a scheduler and a batch size of $1$.
The loss weights are $\lambda_{rec}=\lambda_{vel}=1000$, $\lambda_{lat}=10^{-3}$, and $\lambda_{align}=\lambda_{emo}=10^{-4}$, shared across all datasets, with $\lambda_{emo}$ linearly ramped up over the first 2000 steps.
The phoneme-aware lip loss weight $\lambda_{lip}$ is the only dataset-specific weight, set to $500$ for MLED, $200$ for RAVDESS, and $100$ for UTeMo according to validation performance, with smaller values for the smaller real datasets.
We train on MLED for 20 epochs, which suffices given its large scale of over 11k sequences, while the smaller RAVDESS and UTeMo are each trained for 200 epochs.
Unless otherwise noted, reported results are from a single training run; for the main MLED comparison we additionally train with three random seeds and report the mean and standard deviation in the main text.

\subsection{Phoneme-Aware Lip Loss}
\label{sec:pas_lip_loss_details}
\begin{figure}[t]
    \centering
    \includegraphics[width=\columnwidth]{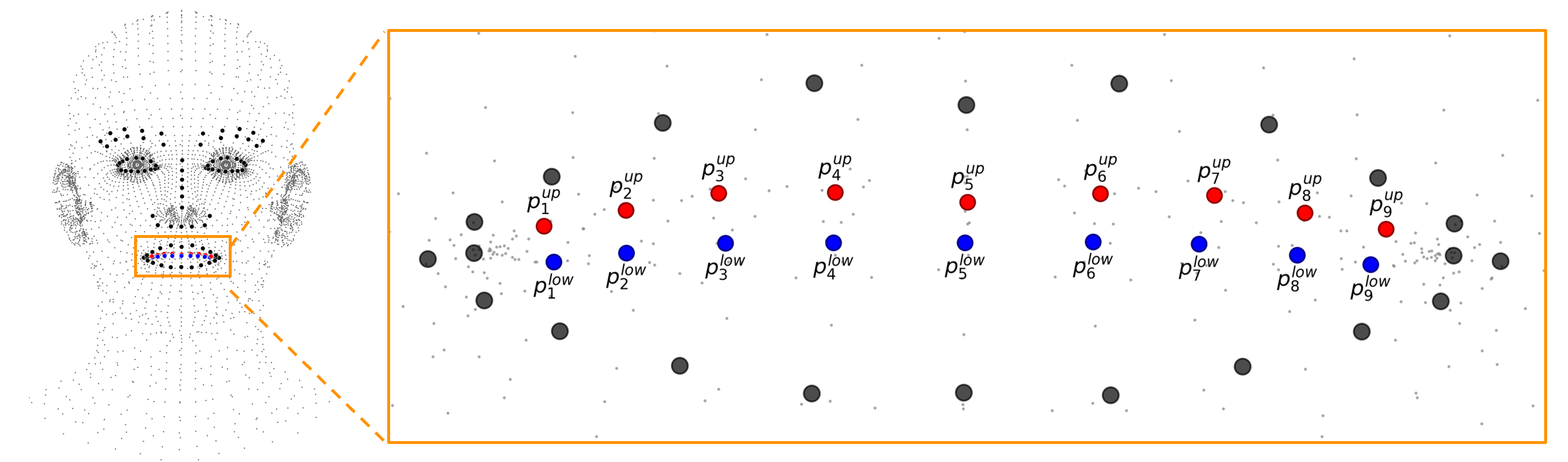}
    \caption{
    Inner lip landmarks on the FLAME mesh. We use 9 upper (red) and 9 lower (blue) landmark pairs, obtained from the MediaPipe embedding, to compute the lip distance $r_t$.
    }
    \label{fig:lip_landmarks}
\end{figure}

\begin{figure}[t]
    \centering
    \includegraphics[width=\columnwidth]{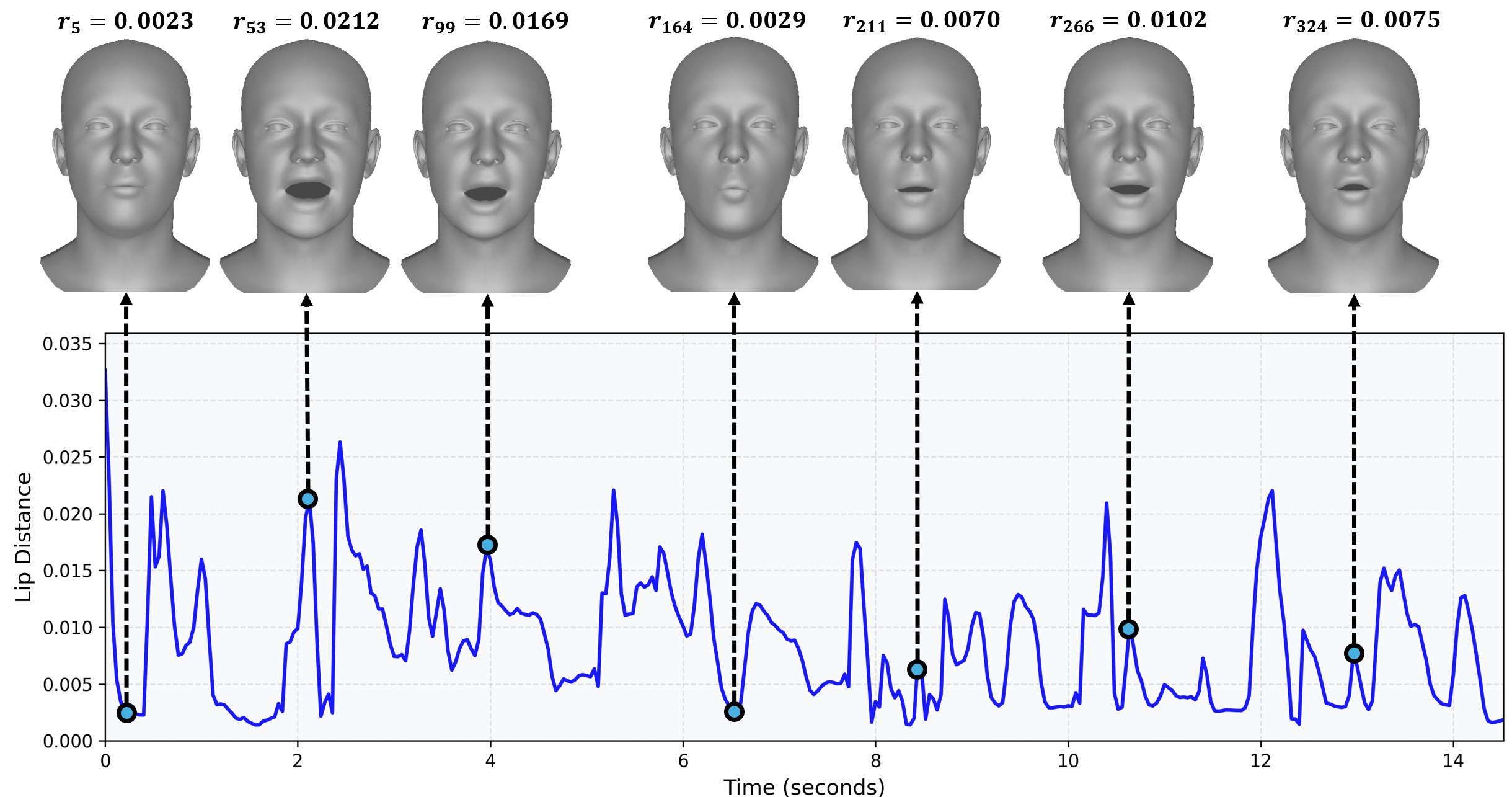}
    \caption{
    Lip distance $r_t$ over a sample utterance, with 3D mesh snapshots above selected frames. Local minima correspond to lip closures and local maxima to lip openings.
    }
    \label{fig:lip_distance}
\end{figure}

\noindent\textbf{Lip Distance.}
We define the lip distance $r_t$ as the average Euclidean distance between the upper and lower inner lip vertices at frame $t$.
Since the FLAME~\cite{li2017learning} mesh does not provide explicit inner lip vertices, we leverage the MediaPipe~\cite{lugaresi2019mediapipe} landmark embedding officially provided by FLAME, which defines the barycentric coordinates of the MediaPipe landmarks on the FLAME surface.
From this embedding, we select 9 upper and 9 lower inner lip landmarks and compute their 3D positions via barycentric interpolation on the corresponding FLAME faces (Figure~\ref{fig:lip_landmarks}).
Figure~\ref{fig:lip_distance} shows $r_t$ over a sample utterance, where local minima correspond to lip closures and local maxima to lip openings, confirming that $r_t$ reliably reflects articulatory events and provides a geometric cue for anchor localization.

\noindent\textbf{Phoneme-to-Mesh Mapping.}
We detail the pipeline from audio to the Gaussian weight $w_t$ of the phoneme-aware lip loss.
The frozen phoneme encoder produces a per-frame IPA distribution over the audio, and phoneme labels are obtained by frame-wise argmax over the 392 IPA classes, without any transcript or forced alignment.
From these labels, we identify bilabial frames (11 IPA symbols including /m/, /b/, /p/ and their variants) and open vowel frames (64 IPA symbols including /a/ and its variants).
Since frame-wise CTC predictions can be noisy, consecutive predictions are grouped into regions with a small gap tolerance, and each anchor is localized by an extremum of the inner-lip distance $r_t$: for a bilabial region, the minimum of $r_t$ within the $5$ frames preceding the region as the closure point, and for an open vowel region, the maximum of $r_t$ over the region and its preceding $5$ frames as the opening point.
In this way, the phoneme prediction only needs to indicate the approximate region, while the precise timing is determined by the mesh geometry.
Gaussian maps of width $\sigma=1$ centered at these anchors are combined by element-wise maximum to form $w_t$, as defined in Eq.~5 of the main text.
This process requires no ground-truth transcripts or language-specific forced alignment, making it applicable to all 20 languages in MLED.
The implementation is provided in Figure~\ref{lst:lip_weight}, with comments referencing the corresponding equation in the main text.

\begin{figure*}[t]
\begin{lstlisting}
def compute_lip_weight(ipa_pred, r_t, T, sigma, W):
    # w_t: Gaussian lip weight (Eq. 5 in the main text).
    # ipa_pred: per-frame IPA labels from the frozen phoneme
    #   encoder (frame-wise argmax; no transcript required).
    # r_t: per-frame inner-lip distance.
    anchors = []
    # Closure: per bilabial region, min r_t in the W frames
    #   before the region.
    for a, b in group_regions(np.isin(ipa_pred, BILABIAL_IDS), gap=2):
        s = max(0, a - W)
        anchors.append(s + np.argmin(r_t[s:a]))
    # Opening: per open-vowel region, max r_t over
    #   [region_start - W, region_end].
    for a, b in group_regions(np.isin(ipa_pred, OPEN_VOWEL_IDS), gap=6):
        s = max(0, a - W)
        anchors.append(s + np.argmax(r_t[s:b + 1]))
    # Combine per-anchor Gaussians by element-wise maximum.
    w = np.zeros(T)
    for t_star in anchors:
        w = np.maximum(w, np.exp(-((np.arange(T) - t_star) ** 2) / (2 * sigma ** 2)))
    return w
\end{lstlisting} 
\caption{Gaussian lip weight $w_t$ computation.}
\label{lst:lip_weight}
\end{figure*}

\section{Baseline Details}
\label{sec:baseline_details}
For all baselines, we follow the original training configurations in their papers and official implementations, with several modifications to support emotion conditioning and to ensure compatibility with our datasets, as detailed below.

\subsection{Within-Dataset Evaluation}
\label{sec:within_dataset_evaluation}
For the within-dataset evaluation in the main text, we provide all six baselines (FaceFormer~\cite{fan2022faceformer}, FaceDiffuser~\cite{stan2023facediffuser}, Imitator~\cite{thambiraja2023imitator}, SelfTalk~\cite{peng2023selftalk}, DEEPTalk~\cite{kim2025deeptalk}, ProbTalk3D~\cite{wu2024probtalk3d}) with a style vector encoding language and emotion, so that all methods receive the same conditioning information: (i) 20-dim language + 8-dim emotion for MLED, (ii) 24-dim identity + 8-dim emotion for RAVDESS, and (iii) 14-dim identity + 7-dim emotion for UTeMo.
For Imitator, we additionally train only its style-agnostic pre-training stage and omit the per-subject style adaptation, as our datasets do not provide speaker identity annotations and our objective is language--emotion conditioning rather than per-speaker adaptation.
Since ground-truth transcripts are unavailable, its lip contact loss is computed using bilabial frames obtained from our IPA-based phoneme predictions, rather than from transcript alignment.

\subsection{Effect of MLED Pre-training}
\label{sec:cross_dataset_finetuning}
For the pre-training experiments in the main text, each baseline is pre-trained on its original dataset and then adapted to the target dataset.
Since the pre-training and target datasets use different style conditioning schemes, the style conditioning layer is reinitialized to match the target format.
The reinitialized layer is trained with each baseline's original learning rate to adapt to the new conditioning format from scratch, while the remaining trainable parameters are updated with one-tenth of that rate.
We adapt all baselines for 30 epochs, leaving the originally frozen modules such as the audio feature extractor unchanged.

\subsection{Mesh-to-Parameter Conversion}
\label{sec:mesh_to_param_conversion}
Since ProbTalk3D~\cite{wu2024probtalk3d} and DEEPTalk~\cite{kim2025deeptalk} operate on FLAME~\cite{li2017learning} parameters rather than mesh vertices, we train a mesh-to-parameter conversion network in a self-supervised manner for all experiments involving these two baselines.
The network is an MLP with hidden dimensions $[1024, 512, 256, 128]$, mapping a 15069-dim mesh to 53-dim FLAME parameters.
To ensure balanced coverage across emotion categories, we randomly sample training meshes from MLED with equal proportions per emotion.
During training, the predicted parameters are passed through the frozen FLAME mesh decoder from SPECTRE~\cite{filntisis2022visual} to reconstruct the input mesh, and the network is optimized to minimize the mesh reconstruction loss.
The network achieves a mean mouth region error of $1.4 \times 10^{-6}$ and a mean eye region error of $2.7 \times 10^{-7}$, both negligible compared to the errors of ProbTalk3D and DEEPTalk in the main text.

\subsection{Strengthened Baselines}
\label{sec:strengthened_baseline_details}
For the strengthened comparison in Table~\ref{tab:strengthened_baselines}, we augment selected baselines to match the multilingual and emotional setting of our model.
For DEEPTalk and ProbTalk3D, we replace their original audio encoder with the phoneme-level XLSR-53 encoder (\texttt{wav2vec2-xlsr-53-espeak-cv-ft}), keeping the rest of each architecture unchanged.
For MultiTalk, we retain its original language conditioning and additionally inject an emotion embedding of the same dimension as the language embedding.

\section{Additional Qualitative Results}
\label{sec:additional_qualitative_results}
\begin{figure*}[p]
    \centering
    \includegraphics[width=0.93\textwidth]{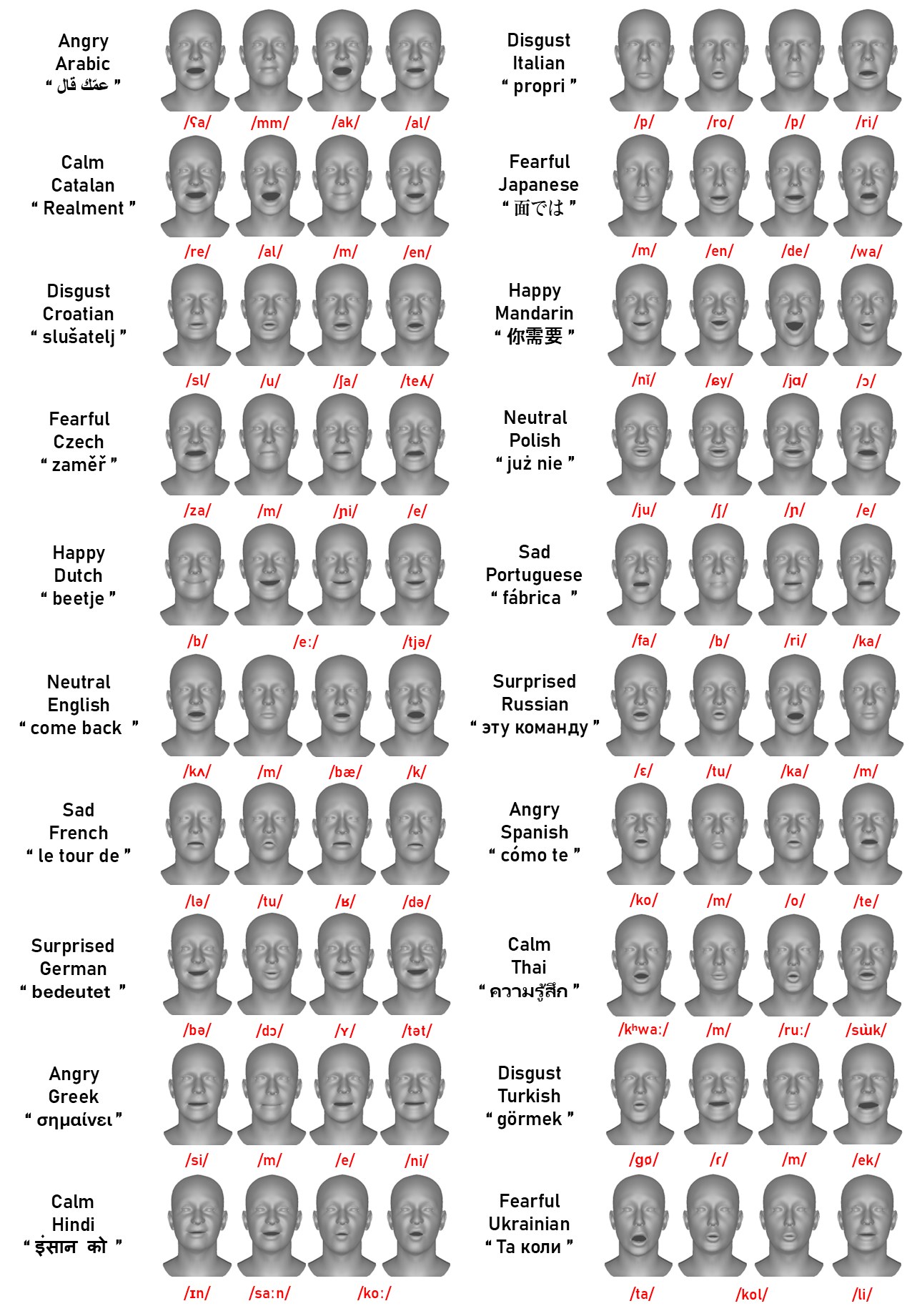}
    \caption{
    Examples of 3D facial meshes from MLED, showing diverse language--emotion combinations.
    }
    \label{fig:mled_samples}
\end{figure*}

\begin{figure*}[p]
    \centering
    \includegraphics[width=\textwidth]{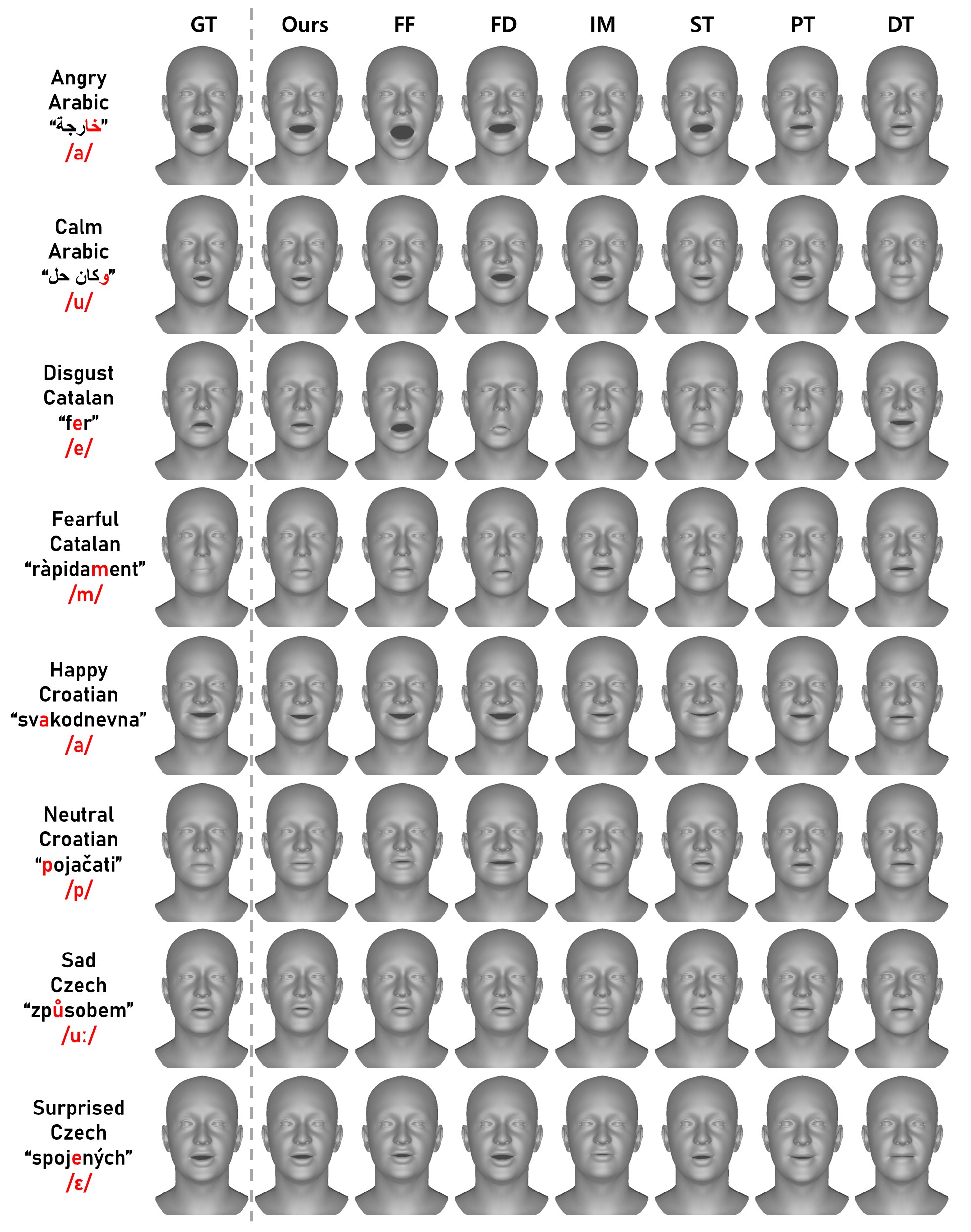}
    \caption{
    Qualitative comparison on MLED.
    Each row highlights a target phoneme, shown with its grapheme and IPA symbol on the left.
    Columns show the ground truth (GT), our method (Ours), and six baselines: FaceFormer (FF)~\cite{fan2022faceformer}, FaceDiffuser (FD)~\cite{stan2023facediffuser}, Imitator (IM)~\cite{thambiraja2023imitator}, SelfTalk (ST)~\cite{peng2023selftalk}, ProbTalk3D (PT)~\cite{wu2024probtalk3d}, and DEEPTalk (DT)~\cite{kim2025deeptalk}.
    }
    \label{fig:mled_qualitative_1}
\end{figure*}

\begin{figure*}[p]
    \centering
    \includegraphics[width=\textwidth]{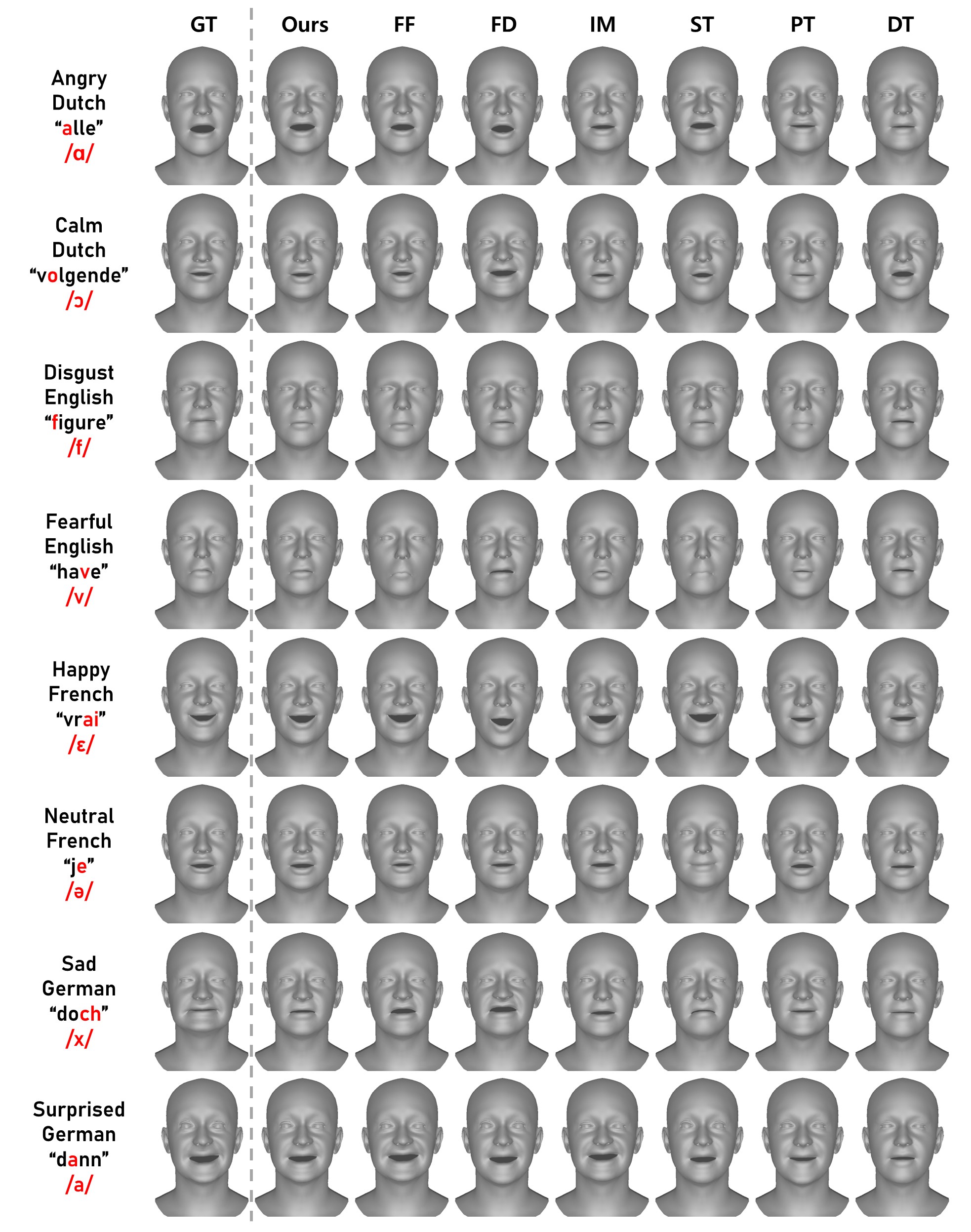}
    \caption{
    Qualitative comparison on MLED.
    }
    \label{fig:mled_qualitative_2}
\end{figure*}

\begin{figure*}[p]
    \centering
    \includegraphics[width=\textwidth]{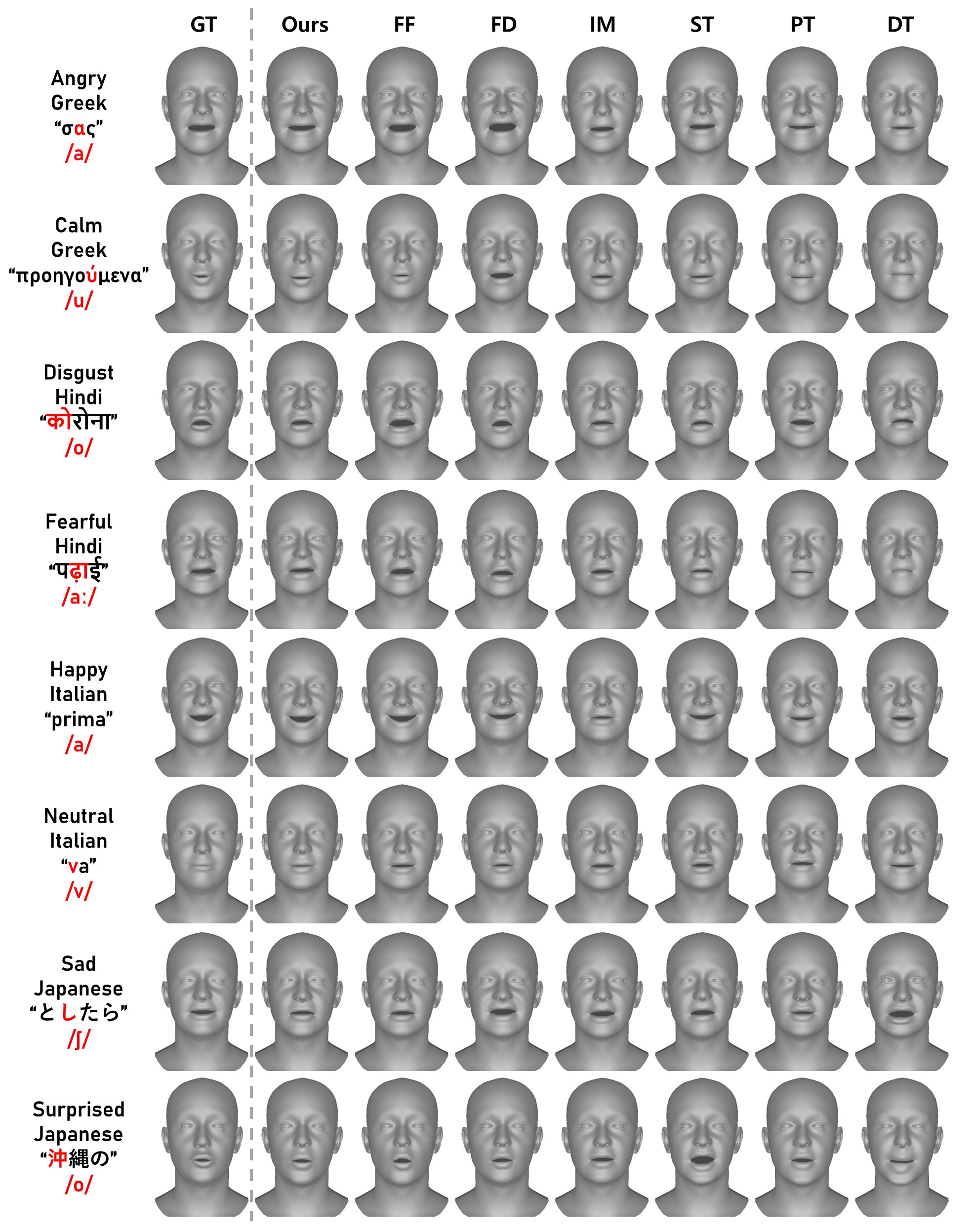}
    \caption{
    Qualitative comparison on MLED.
    }
    \label{fig:mled_qualitative_3}
\end{figure*}

\begin{figure*}[p]
    \centering
    \includegraphics[width=\textwidth]{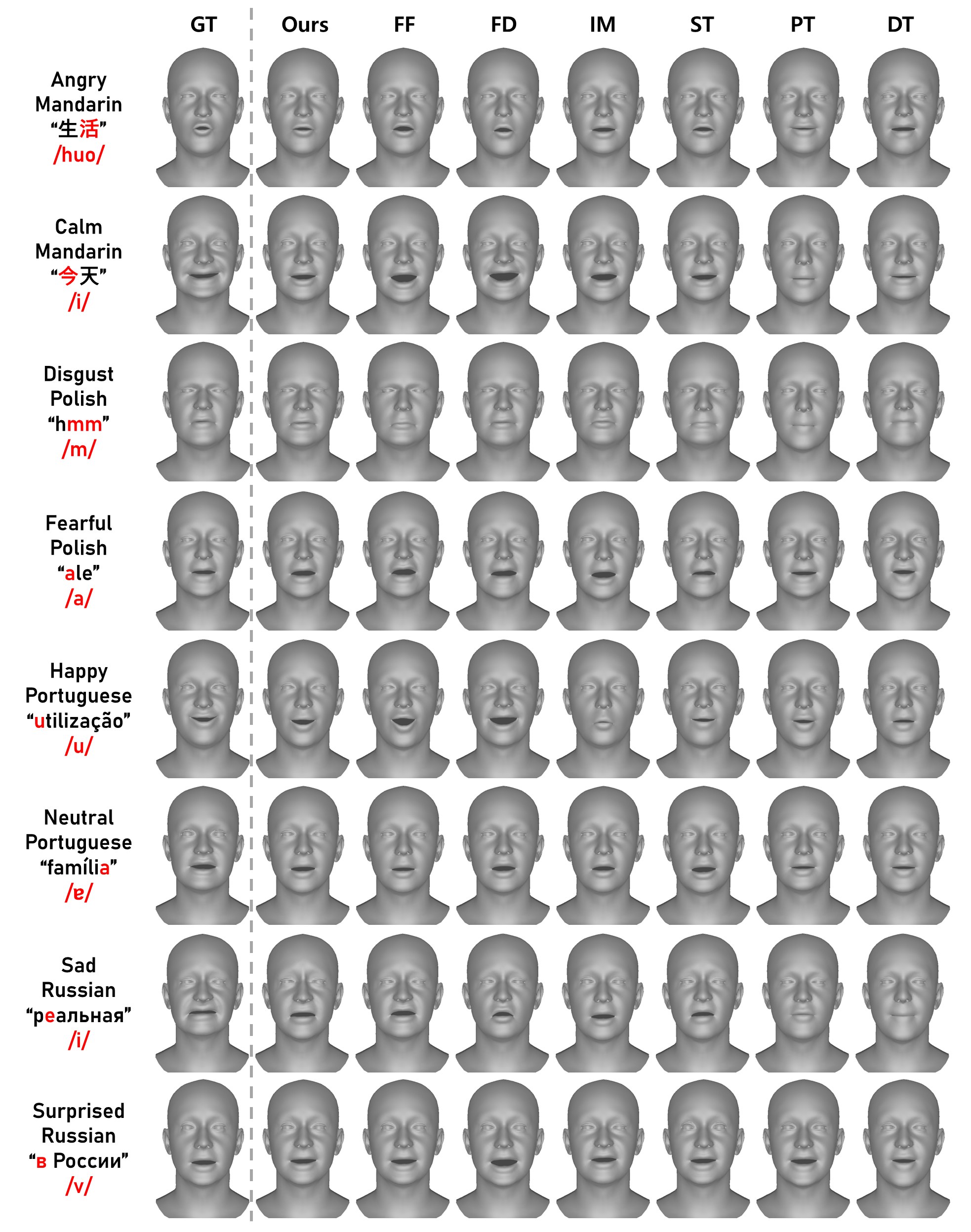}
    \caption{
    Qualitative comparison on MLED.
    }
    \label{fig:mled_qualitative_4}
\end{figure*}

\begin{figure*}[p]
    \centering
    \includegraphics[width=\textwidth]{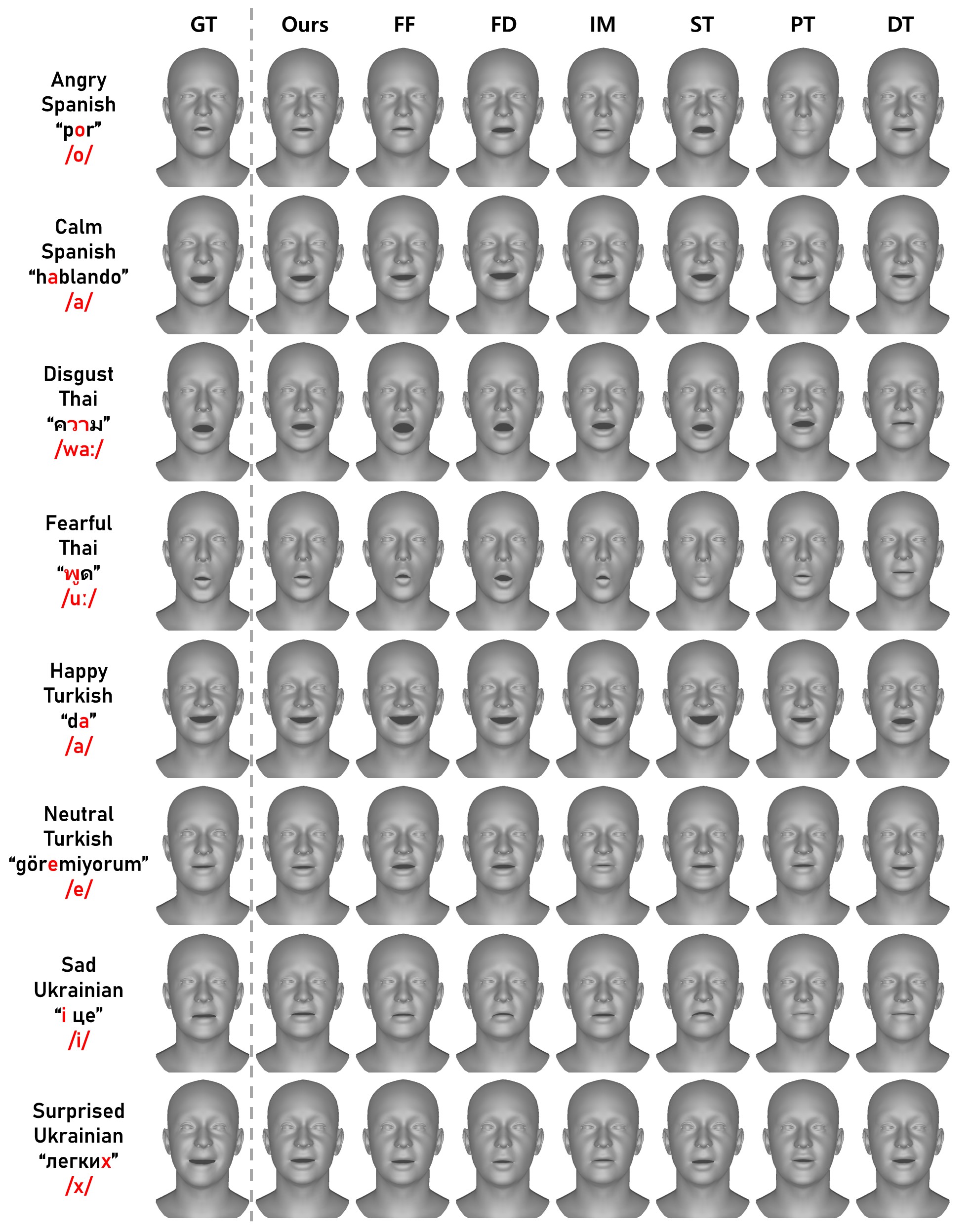}
    \caption{
    Qualitative comparison on MLED.
    }
    \label{fig:mled_qualitative_5}
\end{figure*}

\begin{figure*}[p]
    \centering
    \includegraphics[width=\textwidth]{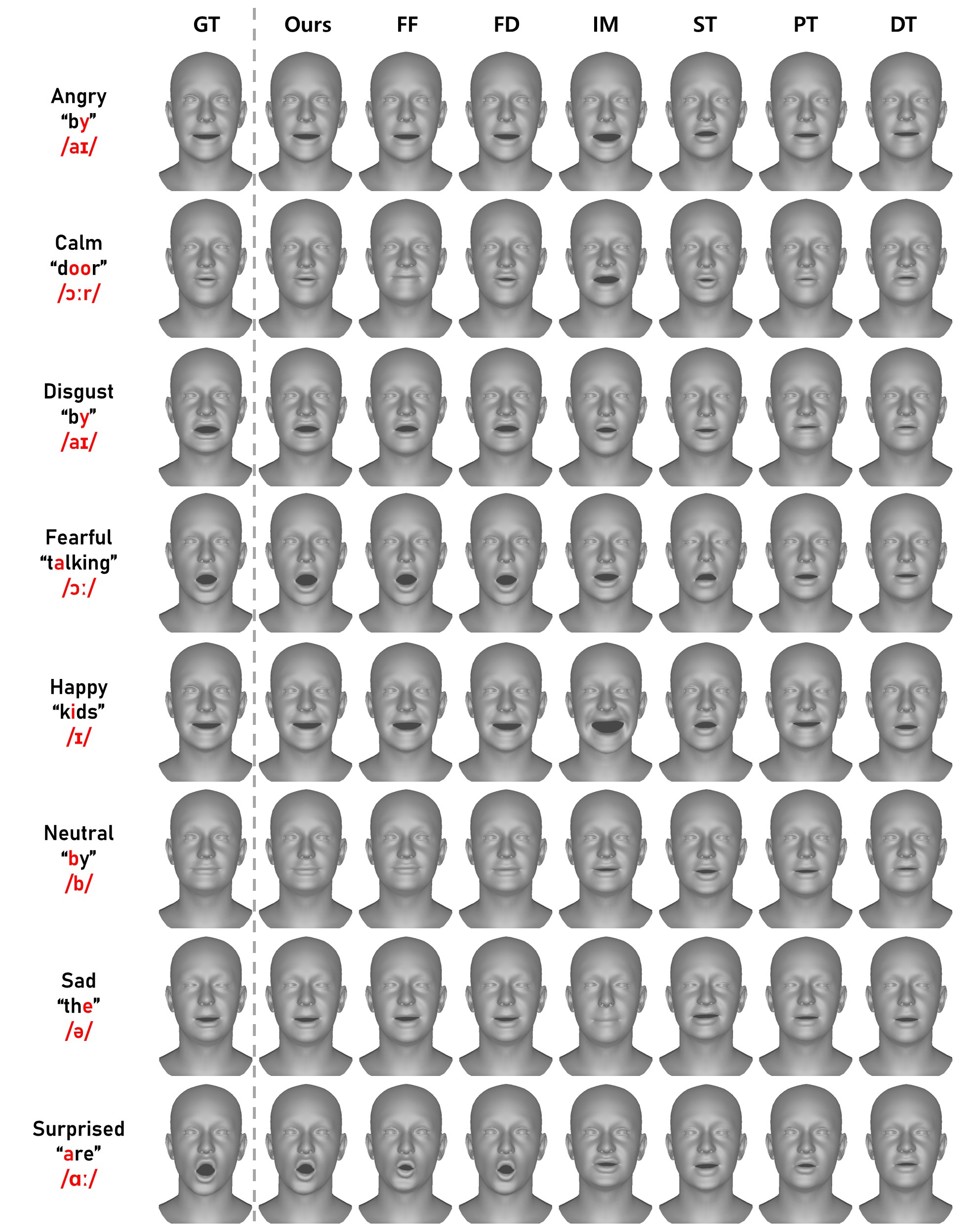}
    \caption{
    Qualitative comparison on RAVDESS.
    Each row highlights a target phoneme, shown with its grapheme and IPA symbol on the left.
    }
    \label{fig:ravdess_qualitative}
\end{figure*}

\begin{figure*}[p]
    \centering
    \includegraphics[width=\textwidth]{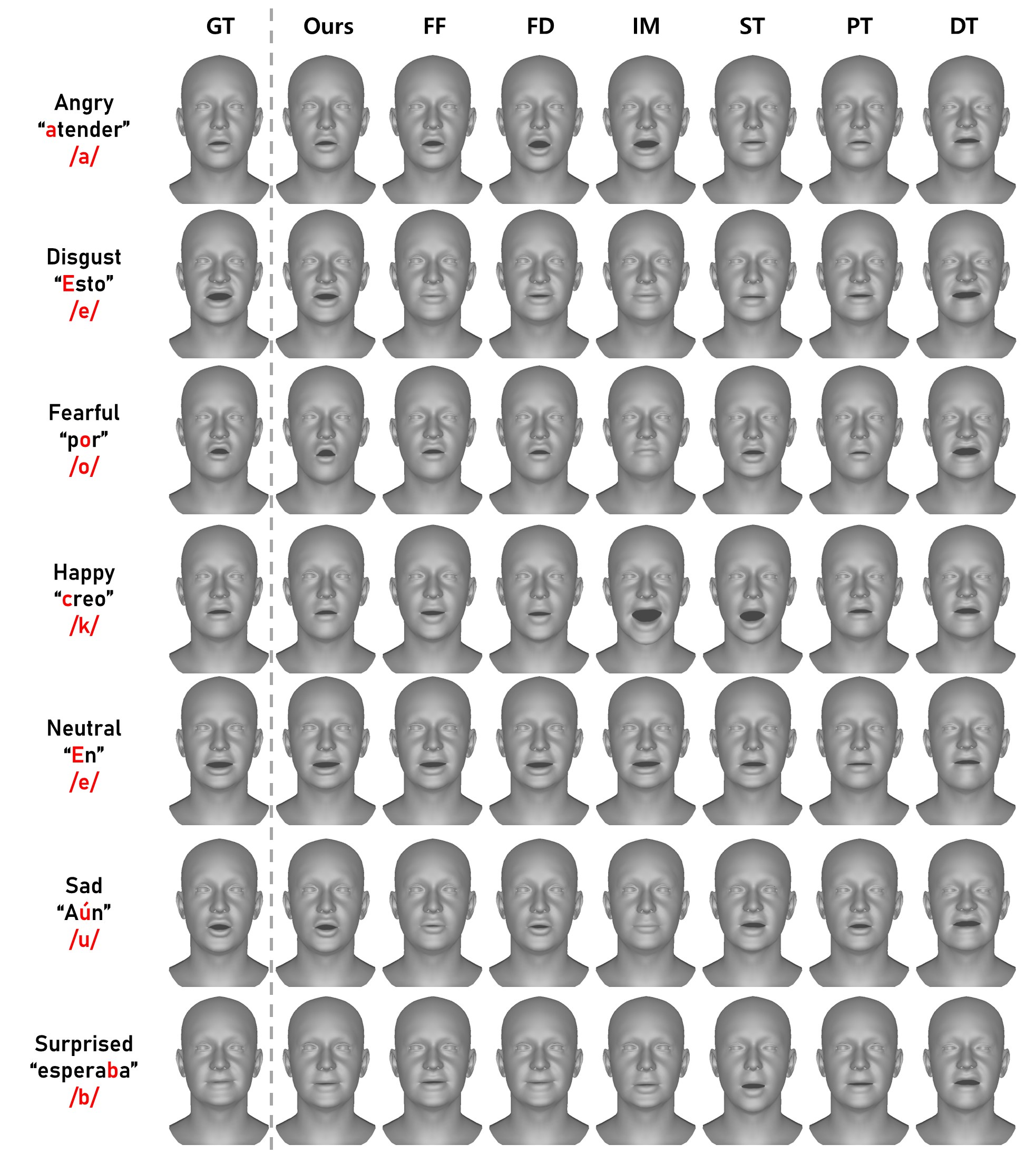}
    \caption{
    Qualitative comparison on UTeMo.
    }
    \label{fig:utemo_qualitative}
\end{figure*}

\begin{figure*}[p]
    \centering
    \includegraphics[width=\textwidth]{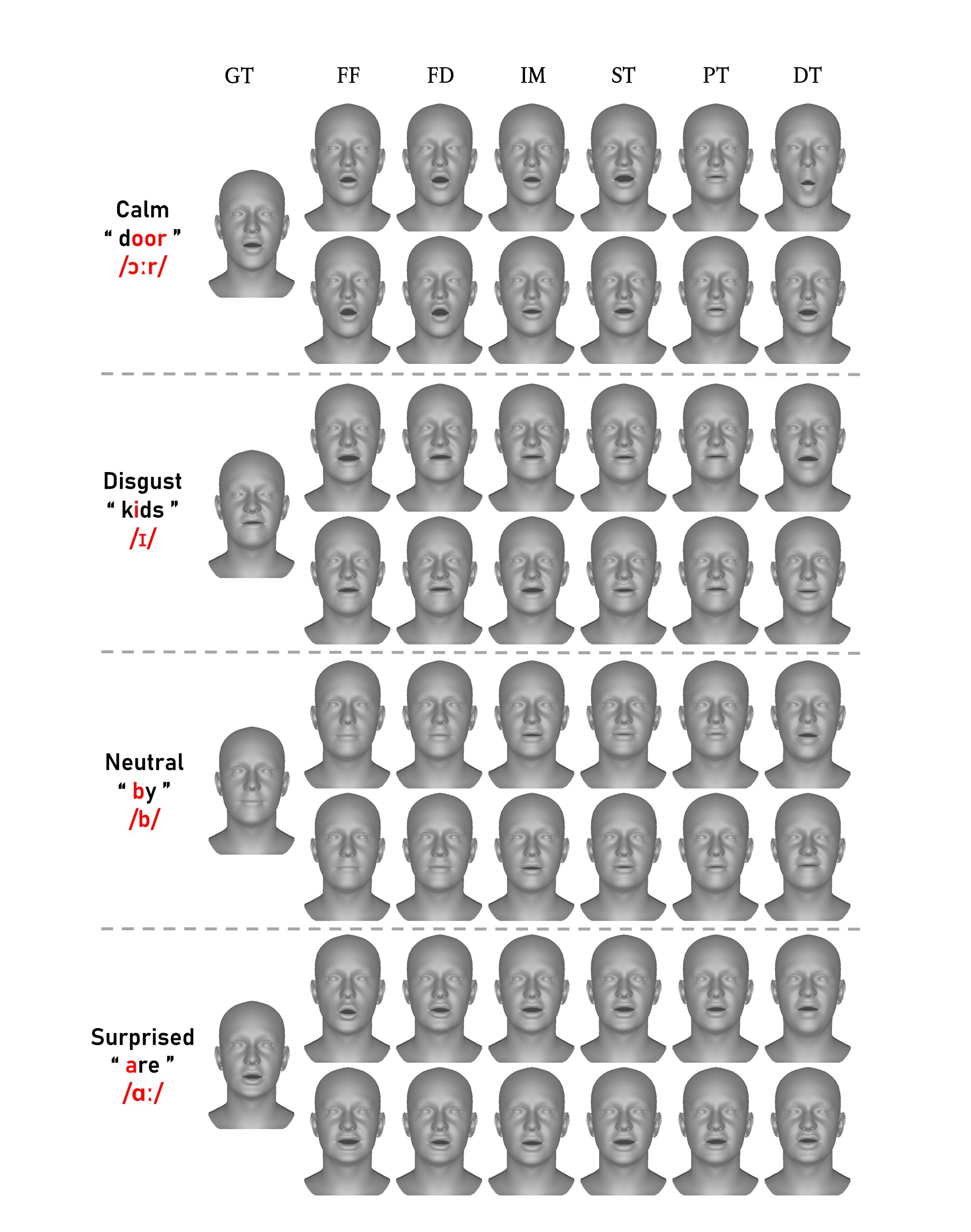}
    \caption{
    Effect of MLED pre-training on RAVDESS.
    For each baseline, the top row shows results pre-trained on its original dataset, and the bottom row shows results pre-trained on MLED.
    }
    \label{fig:ravdess_finetuning}
\end{figure*}

\begin{figure*}[p]
    \centering
    \includegraphics[width=\textwidth]{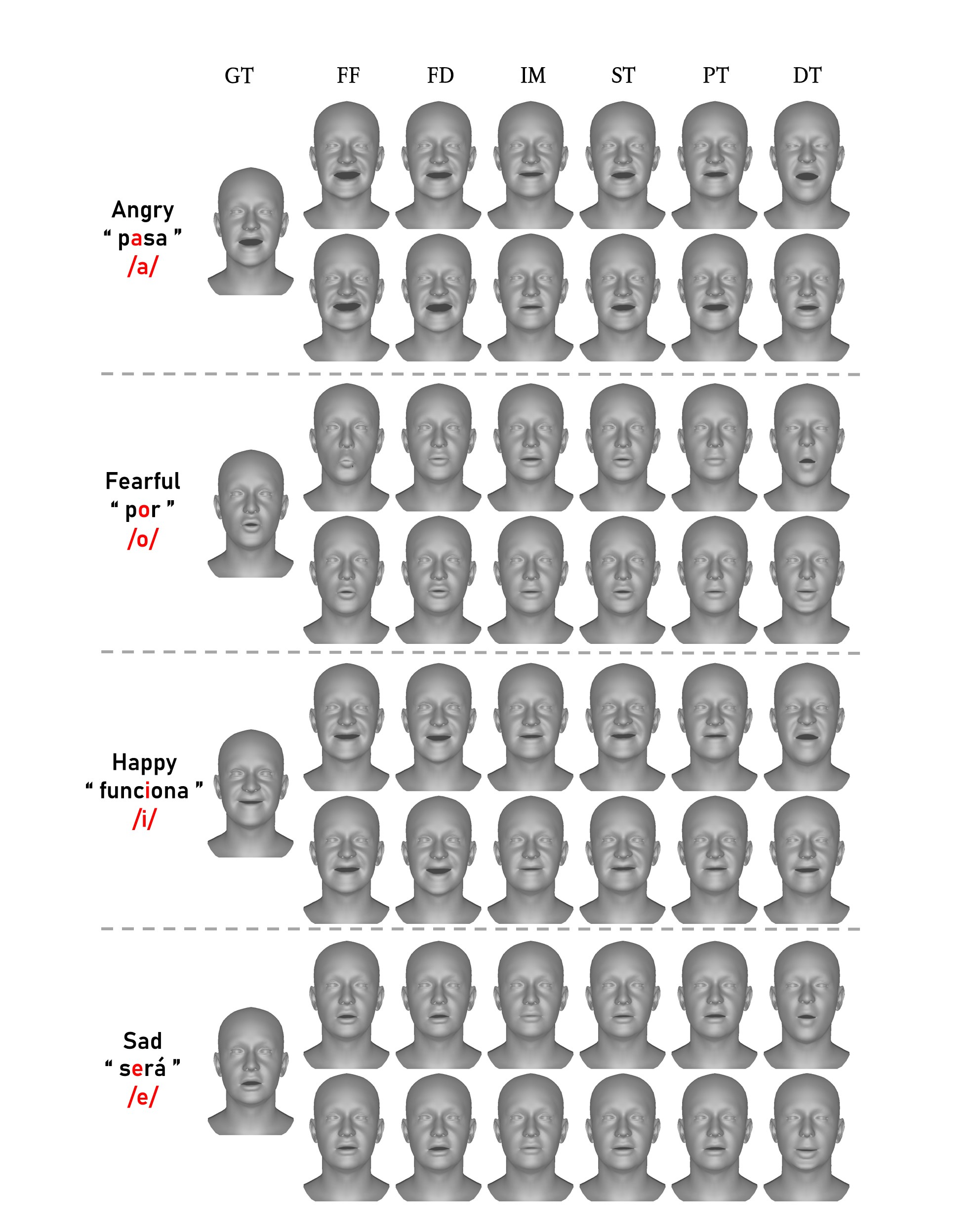}
    \caption{
    Effect of MLED pre-training on UTeMo.
    }
    \label{fig:utemo_finetuning}
\end{figure*}

Figure~\ref{fig:mled_samples} presents representative 3D facial meshes from MLED across diverse language--emotion combinations, demonstrating the broad linguistic and emotional coverage of the dataset.
Figures~\ref{fig:mled_qualitative_1}--\ref{fig:mled_qualitative_5} provide qualitative comparisons on MLED at articulation-critical phonemes across all languages and emotions, where our method more closely matches the ground truth in both lip articulation and facial expression.
Figures~\ref{fig:ravdess_qualitative} and~\ref{fig:utemo_qualitative} further compare the methods on RAVDESS and UTeMo, showing that our method maintains accurate articulation and expressive motion on real emotional data.
Figures~\ref{fig:ravdess_finetuning} and~\ref{fig:utemo_finetuning} show the effect of MLED pre-training on RAVDESS and UTeMo: models pre-trained on MLED generally produce motions closer to the ground truth than those pre-trained on their original data, confirming that MLED provides an effective initialization for emotional adaptation.



\end{document}